\documentclass[11pt]{article}
\usepackage[margin=1in]{geometry}
\usepackage{amsmath,amssymb,amsthm,mathtools,microtype,xcolor,array,placeins}
\usepackage[colorlinks=true,linkcolor=blue!50!black,citecolor=blue!50!black,urlcolor=blue!50!black]{hyperref}
\newtheorem{proposition}{Proposition}
\newtheorem{theorem}[proposition]{Theorem}
\newtheorem{corollary}[proposition]{Corollary}
\newcommand{\dd}{\mathrm d}
\newcommand{\E}{\mathcal E}
\newcommand{\ket}[1]{|#1\rangle}
\newcommand{\bra}[1]{\langle#1|}
\newcommand{\avg}[1]{\langle #1\rangle}
\title{Gravity, Decoherence, and the Linearity of Quantum Mechanics}
\author{Stephen D.H. Hsu\\
\normalsize Department of Physics and Astronomy, Michigan State University}
\date{}
\begin{document}
\maketitle
\begin{abstract}
The standard faster-than-light signaling argument against deterministic nonlinear quantum evolution relies on the von Neumann projection postulate. Without collapse, what constrains the evolution within a decohered history?

In ordinary quantum mechanics, the Born weight of a dynamically isolated history determines its probability but not the evolution of its normalized state. We call this property amplitude independence. For two fixed orthogonal record sectors with separately conserved norms, we show that amplitude independence over the full range of weights implies autonomous linear evolution within a history. We assume phase symmetry and require the evolution law to be differentiable when the amplitude of that history vanishes and continuous when the amplitude of the other vanishes.

With weight-dependent dynamics, a history can exert far less influence than it receives. For a sufficiently smooth law with independent phase symmetry, a small Born weight suppresses a history's intrinsic nonlinear corrections and its influence on histories of substantial weight. The influence it receives can nevertheless be large. Macroscopic outcomes comprising many such histories can still communicate.

Under conventional scattering assumptions, two histories either couple identically to the massless spin-2 fields or exchange no massless gravitons. Histories with identical nonzero couplings form a gravitational group. All histories in a group experience the same field, sourced by the Born-weighted sum of their stress tensors. With the usual gravitational charges, each group separately conserves its asymptotic four-momentum. If these momenta generate independent spatial translations throughout the evolution, locality or spatial clustering excludes interactions between the groups' semiclassical variables at fixed weights. Gravity may strongly constrain nonlinear interactions between decohered histories.
\end{abstract}

\section{Introduction}
Why is quantum mechanics linear? A well-known argument against deterministic nonlinear quantum evolution is that it can permit faster-than-light signaling when combined with the von Neumann projection postulate \nocite{WeinbergNL,Gisin,polchinski}[\hyperlink{cite.WeinbergNL}{1}--\hyperlink{cite.polchinski}{3}]. Consider two spatially separated observers sharing an entangled state. By choosing different measurement bases, one observer can prepare different ensembles of pure states for the other. According to the projection postulate, the distant system collapses into one of these states, which subsequently evolves according to the dynamical law. Although the ensembles differ, they correspond to the same reduced density matrix. Linear evolution preserves their physical equivalence, whereas nonlinear evolution of the projected states generally does not. The choice of measurement basis can then have observable consequences at a spacelike separation.

The projection-based argument does not directly apply if the wave function never collapses. In the Everett (many-worlds) interpretation, all measurement outcomes remain in the universal wave function. The nonlinear evolution law acts on the complete entangled state, including the measuring apparatus and the records of all outcomes. Relativistic causality must be investigated using this full evolution law, including its description of measurement. Other no-signaling arguments may impose constraints through additional assumptions about statistical mixtures and subsystem dynamics. However, as discussed in Sec.~\ref{sec:ordinarysignalling}, no-signaling between spatially separated laboratories does not exclude communication between histories.

In ordinary quantum mechanics, decoherence suppresses observable interference between components of the wave function corresponding to different measurement outcomes \cite{Zurek}. When the associated records are preserved, linearity ensures that these components evolve independently. Polchinski noted that a nonlinear law could permit communication between these components (the Everett phone) \cite{polchinski}. Kaplan and Rajendran (KR) have proposed nonlinear quantum models that permit communication between histories using retarded interactions designed to preserve causality on a fixed spacetime \cite{KR}. The compatibility of nonlinear evolution with relativistic covariance has also been investigated using the Tomonaga--Schwinger formulation \cite{Hsu}. These investigations motivate our search for other physical principles that constrain nonlinear quantum mechanics without collapse. More generally, we ask which familiar properties of quantum mechanics and gravity can be retained when the assumption of linearity is relaxed.

We distinguish two properties of ordinary quantum mechanics, \emph{linear evolution within a decohered history} and \emph{dynamical independence of different histories}. In ordinary quantum mechanics, both follow from the linear evolution of the full wave function, provided the record sectors are preserved. In a nonlinear theory they become distinct questions. The equation of motion within a history can be linear in its own state while its Hamiltonian depends on the state of another history. Such a dependence could permit communication between histories.

We pursue two complementary lines of argument. First, we ask whether the apparent independence of physics within a history from its Born weight can help explain quantum linearity. Second, we ask whether the gauge symmetry of gravity and the associated conservation laws restrict interactions between decohered histories.

\subsection{Two limits of the universal wave function}\label{sec:twolimits}
In ordinary quantum mechanics, the Born weight of a dynamically isolated history determines its probability but does not affect the evolution of its normalized state. An experimenter in such a history would observe the same physics whether that history had a large or a very small amplitude in the universal wave function. Can this separation of probability from dynamics itself explain why quantum mechanics is linear?

Consider two decohered histories, $A$ and $B$, corresponding, for example, to different recorded outcomes of a measurement. Write the universal wave function as
\begin{equation}\label{eq:smallhistory}
 \Psi=\sqrt{1-p}\,u\oplus\sqrt p\,v,
 \qquad \|u\|=\|v\|=1.
\end{equation}
Here $u$ and $v$ are the normalized states of histories $A$ and $B$, respectively. The direct sum $\oplus$ indicates orthogonal components of the same wave function, as distinct from two tensor factors. According to the Born rule, $p$ is the probability of history $B$, whereas $v$ describes the physical state conditional on that outcome. We consider a period during which the measurement records persist and interference between the two histories is negligible. We represent the records by fixed orthogonal subspaces and assume that the norm of each component is separately conserved. Thus $p$ remains constant during the evolution.

Suppose the universal wave function obeys a deterministic equation of motion $\dot\Psi=F(\Psi)$, where $F$ assigns a time derivative to each normalized full state and need not be linear. We ask two questions. With the state of history $A$ held fixed, is the equation of motion for $v$ linear in $v$? Can changing the state $u$ of history $A$ affect the evolution in history $B$?

\paragraph{Linearity within a history.} Compare possible full states with fixed $u,v$ and arbitrarily small $p$. We are comparing a family of initial states, each of which retains its own value of $p$ during time evolution. As $p\to0$, the universal wave function approaches $u\oplus0$, regardless of $v$. Thus we can perturb the same full state by adding an arbitrarily small component in sector $B$ in any normalized state $v$.

Different choices of $v$ correspond to different directions of departure from the \emph{same point} in Hilbert space. Fr\'echet differentiability of $F$ at that point requires a single bounded real-linear map to describe the first-order change in $F$ for all small perturbations. In particular, the first-order response to a sum of perturbations must equal the sum of the individual first-order responses.

Maintaining normalization requires a small change in the amplitude of $A$, but
\[
 \sqrt{1-p}=1-\frac p2+O(p^2).
\]
This change is of order $p$, whereas the added component in $B$ is of order $\sqrt p$. To first order in $\sqrt p$, the perturbation lies entirely in sector $B$.

We want to determine how the component of the wave function in sector $B$ evolves. Its time derivative is $\Pi_B F(\Psi)$, where $\Pi_B$ projects onto sector $B$. Can this derivative be nonzero when the component itself vanishes? Suppose it were. Add a small component in $B$ pointing in the direction of that derivative. By continuity, the projected time derivative would still point approximately in the same direction, increasing the norm of the added component. This contradicts separate norm conservation, so the projected time derivative must vanish when $B$ is absent.

If we now add the small component $\sqrt p\,v$, differentiability implies that the leading change in this time derivative is a linear function of the added component,
\[
 \frac{\dd}{\dd t}(\sqrt p\,v)=\sqrt p\,Lv+o(\sqrt p).
\]
Here $L$ is a bounded real-linear operator acting on the entire subspace corresponding to sector $B$. It describes the first-order response for all perturbations in that sector, although it can depend on the state $u$ about which we are perturbing. The remainder $o(\sqrt p)$ has norm negligible compared with $\sqrt p$ as $p\to0$. Since $p$ is constant during time evolution, the left-hand side is $\sqrt p\,\dot v$. Dividing by $\sqrt p$ gives
\[
 \dot v=Lv+o(1).
\]
Thus the normalized equation of motion approaches a real-linear equation as $p\to0$.

The derivative $L$ is linear over real coefficients because differentiability is taken with respect to the real and imaginary parts of the state. This does not guarantee linearity over complex coefficients. Complex conjugation, for example, is real linear but takes $iv$ to $-iv^*$.

To obtain a Schr\"odinger equation we need an additional condition. Suppose that multiplying $v$ by a constant phase factor $e^{i\theta}$, with $u$ held fixed, also multiplies its time derivative by $e^{i\theta}$. This phase covariance gives $L(iv)=iLv$. For real $a,b$, real linearity then gives
\[
 L((a+ib)v)=aLv+bL(iv)=(a+ib)Lv.
\]
Thus $L$ is complex linear. Norm conservation requires
\[
 \operatorname{Re}\langle v,Lv\rangle=0
\]
for every normalized $v$, which makes $L$ anti-Hermitian. Defining $H_B(u)=i\hbar L$, we obtain the limiting Schr\"odinger equation
\[
 i\hbar\dot v\longrightarrow H_B(u)v\qquad (p\to0),
 \qquad H_B(u)^\dagger=H_B(u).
\]
The possible dependence on $u$ reflects the fact that the derivative is evaluated at $u\oplus0$.

So far, linearity has been obtained only in the limit of vanishing amplitude. Now suppose changing $p$ at fixed $u,v$ does not change the equation of motion for $v$. We call this property \emph{amplitude independence}. Starting from any $0<p<1$, we can then compare states with smaller and smaller $p$ without changing $\dot v$. Its value must equal the limiting value, so
\[
 i\hbar\dot v=H_B(u)v
\]
holds also at finite amplitude. The Hamiltonian can still depend on $u$. An operation in $A$ that changes $u$ could therefore change the evolution in $B$. \emph{Linearity within a history does not guarantee its dynamical independence from other histories.}

\paragraph{Dynamical independence of histories.} To investigate whether the evolution in $B$ can depend on the state of $A$, consider the opposite limit, $p\to1$. Compare two choices of the normalized state $u$ of history $A$, holding $v$ fixed. Both full states approach $0\oplus v$ as the amplitude of $A$ tends to zero. By continuity, the time derivatives of the two wave functions must also approach the same value. Since $\sqrt p$ approaches one, the time derivatives of the normalized states in $B$ must agree in the limit. The effect of changing the state of $A$ on the evolution in $B$ must therefore tend to zero.

Amplitude independence now gives a stronger conclusion. For either choice of $u$, the equation of motion for $v$ is independent of $p$. The difference between the two equations is therefore also independent of $p$. Since this difference vanishes as $p\to1$, it must vanish at every intermediate amplitude. The Hamiltonian in $B$ cannot depend on $u$.

\paragraph{Autonomous linear evolution.} Differentiability at $u\oplus0$, with phase covariance and norm conservation, gives linear evolution in $B$ as its own amplitude tends to zero. Continuity at $0\oplus v$ eliminates the dependence of that evolution on the state of $A$ as the amplitude of $A$ tends to zero. Amplitude independence throughout the two-history family extends both results to finite amplitudes, yielding autonomous evolution,
\[
 i\hbar\dot v=H_Bv,
\]
where $H_B$ depends neither on $u$ nor on $p$.

The converse is familiar. Multiplying a state obeying an autonomous linear Schr\"odinger equation by a constant amplitude does not change its normalized evolution. Under the stated regularity and symmetry assumptions, amplitude independence and autonomous linear evolution are therefore equivalent. We can reverse the usual direction of explanation. The dynamical irrelevance of Born weights, ordinarily derived from quantum linearity, can itself serve as a starting point for explaining linearity without collapse.

Theorem~\ref{thm:twoendpoint} states the precise hypotheses. The differentiability assumption yields a bounded Hamiltonian $H_B$. Theorem~\ref{thm:finitequantum} avoids this restriction by applying the same argument to finite-time evolution. Its group and continuity assumptions give a unitary group even for an unbounded Hamiltonian. The corresponding results for physical states impose amplitude independence and phase invariance on the evolution of the pure-state density matrix $|v\rangle\langle v|$. The instantaneous Schr\"odinger evolution then holds up to an overall phase term, which has no effect on observables within the history (Sec.~\ref{sec:smooth}).

\paragraph{Physical motivation.} Imagine an experiment in a history of weight $p$. A distant, unrelated quantum coin toss produces two decohered copies of the experiment with weights $p\eta$ and $p(1-\eta)$, where $\eta$ is the probability of one coin outcome. Changing the preparation of the coin can change these weights without changing the initial physical state of the experiment. Why should this affect its subsequent evolution?

If the experiment's reduced state remains pure and unaffected by the coin toss, both conditional copies must have that same state (Sec.~\ref{sec:spectator}). This motivates amplitude independence for autonomous copies of the same experiment.

Full amplitude independence makes a stronger demand. Consider the nonlinear model of Eq.~\eqref{eq:weightedexpect}, in which the Hamiltonian depends on
\[
 p_Ao_A+p_Bo_B,
\]
where $o_A,o_B$ are expectation values of an experimental observable in the two histories. Splitting a history into two copies with identical expectation values leaves this sum unchanged. For histories with $o_A\ne o_B$, however, redistributing weight between them changes the sum.

Theorem~\ref{thm:twoendpoint} assumes amplitude independence even when the histories contain different physical states, over the entire interval $0<p<1$. Together with continuity, this assumption already excludes an influence of $u$ on the evolution of $v$. Differentiability enters when we ask whether that evolution can be intrinsically nonlinear.

\paragraph{Approximate linearity and interhistory influence.} What if amplitude independence is not exact? Phase covariance requires the time derivative of a component to reverse sign when the component changes sign. Its Taylor expansion about zero therefore has no quadratic term. With a bounded third derivative, the correction to the linear term is bounded by a constant times $(\sqrt p)^3$. Dividing by $\sqrt p$ to obtain the normalized equation of motion gives a correction of order $p$ (Sec.~\ref{sec:suppression_intro_anchor}).

This estimate assumes preserved records. A small leakage of amplitude into $B$ can have a large effect because the component describing that history has norm $\sqrt p$. Normalizing the component amplifies changes perpendicular to its state by a factor $1/\sqrt p$. Even a small absolute leakage can therefore dominate the intrinsic nonlinear correction (Sec.~\ref{sec:approxrecord}).

A related argument applies to the influence of a history $A$ of small amplitude on another history $B$. If rephasing the component in $A$ leaves the equation of motion in $B$ unchanged, that equation is an even function of the component in $A$. Its first-order change vanishes, and bounded second derivatives give a correction of order the squared amplitude of $A$, provided the amplitude of $B$ stays bounded away from zero.

These results exhibit an important asymmetry. The small weight of a history suppresses its intrinsic nonlinear corrections and the influence it exerts on a history of substantial weight. The small history can nevertheless receive a substantial influence, since its leading linear generator $L$ can depend strongly on the states of other histories.

A macroscopic measurement outcome may itself comprise many finer decohered histories. For example, an outcome of total probability $1/2$ could contain $N$ equal-weight histories, each of squared amplitude $1/(2N)$. In a model where their influences are proportional to the individual weights and add together, their combined influence is proportional to $1/2$, however large $N$ becomes. Nearly linear evolution within individual histories is thus compatible with communication between macroscopic outcomes.

Macroscopically different distributions of matter would ordinarily produce different gravitational fields and hence different spacetime geometries. Can the corresponding histories interact while each retains its own gravitational dynamics?

\subsection{Why investigate gravity?}
Much of the work on quantum gravity investigates the constraints that quantum mechanics places on gravitational dynamics. Here we ask the converse question. To what extent does the structure of gravity constrain the laws of quantum mechanics?

Macroscopic superpositions need not be deliberately prepared. Buniy and Hsu \cite{BuniyHsu} argued that ordinary quantum evolution of an isolated system, such as a box containing a ball and gas, can produce superpositions of macroscopically different configurations. Consider two such histories in which the ball occupies different positions. The two mass distributions give rise to different gravitational fields if each history obeys ordinary gravity. In the Page--Geilker experiment \cite{PageGeilker}, a quantum measurement determined the arrangement of macroscopic source masses. The observed gravitational field agreed with the recorded arrangement, in disagreement with the field predicted from the average mass distribution across outcomes. This result constrains gravity at laboratory distances. Whether different histories have independent massless gravitational fields remains an open question.

A nonlinear density-dependent potential (Sec.~\ref{sec:ball}) could make the two otherwise decohered configurations of the ball exert forces on one another, exchanging momentum between histories while conserving their combined momentum. Why should gravity restrict such an interaction?

Conservation of energy and momentum is required by the gauge structure of massless spin-2 gravity. If each history has its own gravitational field, the usual gravitational charge assumptions require separate conservation of energy and momentum within each history, including contributions from matter, interactions and the gravitational field itself. Equal and opposite forces acting in different histories would conserve the combined momentum while leaving the recoil within each history unexplained.

Could each history experience primarily its own gravity, with a small contribution from other histories? Imagine the two ball packets passing one another. If gravity deflects them, each receives an impulse. Equal and opposite impulses cancel in the total momentum. They fail to cancel in a gravitational charge that weights the packets differently. When the packets alone exchange momentum, each massless gravitational field must therefore couple equally to both.

The two packets represent alternative configurations of one ball. Their classical deflection can be calculated directly from the effective force law, and the resulting impulses can be tested against the gravitational conservation laws. This argument requires no quantum scattering amplitude between alternative histories. Treating them as particles in a common quantum scattering process requires a further assumption. In that setting Weinberg's soft-graviton argument \cite{Weinberg} gives the same restriction even in cases where another force cancels the static gravitational attraction.

Under conventional scattering assumptions, two histories either couple identically to the massless spin-2 fields or exchange no massless gravitons. Histories with identical nonzero couplings form a gravitational group. All histories within a group experience the same field, sourced by the Born-weighted sum of their stress tensors. A group may consist of a single history, in which case its gravitational field is sourced entirely within that history.

Consider again the ball in two different positions. If the two histories form a single group, the gravitational field experienced in either history is sourced by both mass distributions, weighted by their respective Born probabilities. If the histories gravitate independently, each field is sourced only by the mass distribution in its own history. A small admixture of one history's massless gravitational field into the other is excluded by the assumptions of our argument. Massive gravitational modes remain a separate possibility (Sec.~\ref{sec:massive}).

With the conventional identification of gravitational charges with total energy-momentum, independently gravitating groups must separately conserve their total incoming and outgoing four-momenta. This constrains the exchange of momentum between histories. But can histories communicate without transferring net momentum?

A stronger result follows if the separately conserved momenta generate independent spatial translations throughout the evolution. Imagine translating all the matter, fields and apparatus in one gravitational group while leaving another unchanged. Independent translation symmetry requires that the interaction be unaffected. Suppose a localized change in the first group influences an observable in the second. If this influence dies away when the first group is translated arbitrarily far from the second, translation symmetry requires it to vanish at the original separation as well.

This comparison requires a physical way to identify positions across histories. An interaction defined by the readings of clocks and rulers in each history can evade the argument. For example, translating a ball and its reference body together leaves their relative position unchanged. An interaction depending on such relative positions in two histories can survive an arbitrary translation of either complete history (Sec.~\ref{sec:gauge}).

The gravitational argument concerns the semiclassical variables of independently gravitating groups at fixed weights. Applying it to quantum measurement would require a further result establishing the independence of the quantum states conditional on different measurement records.

Different spacetime geometries also raise a question of causality. Kaplan and Rajendran described a signal that leaves one history, propagates through a second geometry and returns outside the causal future of its emission event in the first \cite[Sec.~III~C~2]{KR}. Appendix~\ref{app:causal} asks what happens if each history's own metric sets an exact causal limit for its observers. This requirement is stronger than the existence of a common causal ordering for the coupled system.

Sections~\ref{sec:smooth} and \ref{sec:physical} establish the quantum-mechanical results, examine their physical motivation and investigate explicit nonlinear models. Sections~\ref{sec:background}--\ref{sec:gauge} develop the gravitational analysis, beginning with the ball example and proceeding to the classification of massless gravitational responses, observational tests of common and relative gravitational modes, and the consequences of conservation laws, locality and translation symmetry. We also examine global and relational interactions that can evade the decoupling argument.

The appendices give additional proofs, examine causal constraints and multigraviton theories, and investigate the consequences of well-posedness. Appendix~\ref{app:wellposed} shows how dynamical independence and no-signaling can lead to quantum linearity without assuming that the evolution law is differentiable.

\section{Quantum linearity from amplitude independence}\label{sec:smooth}
We now formulate the amplitude-independence argument precisely. We consider deterministic norm-preserving evolution in fixed orthogonal record sectors, with separate conservation of their norms. This is an idealization of persistent decoherence, not a description of the formation of records or of restored interference. The results in this section do not use gravity.

\subsection{Histories and amplitude independence}
Return to the full state in Eq.~\eqref{eq:smallhistory}. Write $\mathcal H_A$ and $\mathcal H_B$ for the fixed orthogonal record subspaces containing $u$ and $v$, respectively. A history is the component of $\Psi$ in its record sector. Let $\Pi_B$ be the orthogonal projector onto $\mathcal H_B$; it extracts the component of the universal wave function associated with record $B$. The normalized state $v$ describes the physics conditional on the record in $B$. The squared amplitude $p$ of the component determines the probability of that record according to the Born rule. We take the usual quantum observables and conditional probabilities as given.

In linear quantum mechanics that preserves these sectors, the evolution in $B$ is independent of both $p$ and the state $u$. For example, changing the amplitude or the state of another history does not change the spectrum measured by an isolated experiment in $B$. A nonlinear law can instead make the normalized evolution depend on either quantity. Write the equation of motion for the full wave function as $\dot\Psi=F(\Psi)$, where $F$ assigns a time derivative to each normalized state $\Psi$. Since $p$ is conserved, dividing the time derivative of the component in $B$ by $\sqrt p$ gives $\dot v$. Define
\begin{equation}\label{eq:normalizedrate}
\begin{aligned}
 \dot v=\mathcal V_B[\Psi]&=\frac{\Pi_B F(\Psi)}{\|\Pi_B\Psi\|},\\
 \mathcal V_B(p;u,v)&=\mathcal V_B[\sqrt{1-p}\,u\oplus\sqrt p\,v].
\end{aligned}
\end{equation}
Define $\mathcal V_\alpha[\Psi]$ analogously for any other sector $\alpha$ with nonzero amplitude. The pure-state density matrix is $\rho_v=|v\rangle\langle v|$, with time derivative $\dot\rho_v=|\mathcal V_B\rangle\langle v|+|v\rangle\langle\mathcal V_B|$. We distinguish assumptions on $\dot v$ from those on $\dot\rho_v$. The latter describes physical evolution without tracking the overall phase of $v$.

An influence on the vector can have no observable effect within $B$. For example, adding $a(u,p)I_B$ with real $a$ to the Hamiltonian changes $\dot v$ only by a phase term, which drops out of $\dot\rho_v$. An Everett phone requires a controllable choice in $A$ and a measurement in $B$ whose outcome statistics distinguish those choices.

By \emph{intrinsic nonlinearity} we mean physical evolution within a history that cannot be generated for all its normalized states by a single linear self-adjoint Hamiltonian, with the states of the other histories and the amplitudes held fixed. The two limiting states are $u\oplus0$ (the $p=0$ endpoint), where history $B$ is absent, and $0\oplus v$ (the $p=1$ endpoint), where history $A$ is absent. We use the following assumptions:
\begin{description}
\item[(Amp)] Amplitude independence in Eq.~\eqref{eq:smallhistory}: $\dot v$ is independent of $p$ at fixed $u,v$ throughout $0<p<1$, unless a smaller interval is specified.
\item[(Aut-S)] State autonomy: at fixed amplitudes, the normalized evolution is independent of the normalized states of other histories.
\item[(Aut-F)] Full autonomy: the normalized evolution depends only on the history's own normalized state, not on other histories or any amplitudes.
\begin{samepage}\item[(Diff)] $F$ is differentiable at $u\oplus0$ as a function of normalized states.\footnote{Precisely, real Fr\'echet differentiability on the unit sphere in a smooth local chart.} We write $DF_\Phi$ for the derivative of $F$ at a state $\Phi$. It is a bounded real-linear map on the real tangent space: it gives a single linear approximation to the change in $F$ with an error negligible compared with the perturbation norm. In particular, for a small component $w$ in $\mathcal H_B$, along the parametrization $\Psi(w)=\sqrt{1-\|w\|^2}u\oplus w$,
\[
 F(\Psi(w))=F(u\oplus0)+DF_{u\oplus0}(0\oplus w)+o(\|w\|).
\]
\end{samepage}\item[(Cont)] Continuity at $0\oplus v$ for each unit $v$ under consideration.
\item[(Norm)] Separate conservation of the sector norms.
\item[(Ph)] Phase covariance of the state-vector evolution: changing $v$ to $e^{i\theta}v$ multiplies $\dot v$ by $e^{i\theta}$.
\item[(Ph-$\rho$)] Phase invariance: $\dot\rho_v$ is unchanged by this phase change.
\end{description}
We state the main arguments for state vectors. For physical states alone, the amplitude and autonomy conditions are imposed on $\dot\rho_v$ instead of $\dot v$, and (Ph-$\rho$) replaces (Ph). Theorem~\ref{thm:ray}, Corollary~\ref{cor:finiteray} and Appendix~\ref{app:quantumproofs} give the corresponding results. These allow a state-dependent overall phase in the instantaneous evolution and, for a single finite-time map, a conjugate-linear isometry; the latter is excluded for continuous reversible time evolution.

In Eq.~\eqref{eq:smallhistory}, changing $p$ changes both amplitudes. We first use differentiability at $u\oplus0$ to constrain intrinsic nonlinearity and then continuity at $0\oplus v$ to constrain the influence of $A$ on $B$. Full (Amp) connects the two limits. In the finite-time version the corresponding assumptions concern the evolution map rather than the vector field.

Homogeneity and separability of nonlinear evolution have been studied by Weinberg \cite{WeinbergNL} and Goldin and Svetlichny \cite{GoldinSvetlichny}. Tensor-product separability is distinct from amplitude independence of orthogonal direct-sum components. The results below assume neither preservation of transition probabilities nor equivalent evolution of all ensembles representing a given reduced density matrix.

\subsection{Exact linearity from differentiability}
The mathematical observation behind the $p\to0$ argument is simple. A positively homogeneous map satisfies $f(rw)=rf(w)$ for $r>0$. This scaling property alone does not imply linearity. Homogeneity gives $f(0)=f(2\cdot0)=2f(0)$, so $f(0)=0$. If the map is also differentiable at the origin, then for fixed $w$,
\[
 f(rw)=rDf_0(w)+o(r).
\]
Dividing by $r$ and taking $r\to0$ gives $f(w)=Df_0(w)$. The entire function must agree with its real-linear approximation at the origin. In the quantum argument, the origin corresponds to zero amplitude for history $B$, while the wave function in $A$ remains normalized.

A simple example is $f(x,y)=x^3/(x^2+y^2)$, with $f(0,0)=0$. It scales linearly under positive rescaling and is continuous at the origin, but $f(1,0)+f(0,1)=1\ne f(1,1)=1/2$. It is therefore not differentiable there. The quantum analog is the sector evolution $i\hbar\dot w=\lambda\langle w,Ow\rangle Ow/\|w\|^2$, with the right-hand side defined to be zero at $w=0$, $O$ bounded and Hermitian, and $\lambda$ a real coupling. For $w=\sqrt p\,v$ it gives $i\hbar\dot v=\lambda\langle v,Ov\rangle Ov$, independent of $p$ but generically nonlinear. For this nonlinearity to persist at arbitrarily small amplitude, the evolution law must fail to be differentiable at zero amplitude. Section~\ref{sec:models} discusses this model further.

\begin{theorem}[Linear evolution within a history]\label{thm:ownlinear}
Assume (Norm) and fix a unit $u\in\mathcal H_A$ such that (Diff) holds at $u\oplus0$. Assume (Amp) at fixed $u$ on $0<p<p_0$ with $0<p_0\le1$, and state-vector phase covariance (Ph). That is,
\begin{equation}\label{eq:amplitudeind}
 \begin{aligned}
 \mathcal V_B(p;u,v)&\text{ is independent of }p,\\
 \mathcal V_B(p;u,e^{i\theta}v)&=e^{i\theta}\mathcal V_B(p;u,v),
 \end{aligned}
\end{equation}
for all unit $v$, real $\theta$, and $0<p<p_0$. Then $\mathcal V_B(p;u,v)=L(u)v$, where $L(u)$ is a bounded complex-linear anti-Hermitian operator.
\end{theorem}
\begin{proof}
For $w\ne0$, separate norm conservation gives $\operatorname{Re}\langle w/\|w\|,\Pi_B F(\Psi(w))\rangle=0$. Letting $w\to0$ along any direction $\hat w$, continuity at $u\oplus0$ (implied by (Diff)) gives $\operatorname{Re}\langle\hat w,\Pi_BF(u\oplus0)\rangle=0$ for every unit $\hat w\in\mathcal H_B$, so $\Pi_B F(u\oplus0)=0$. Applying (Diff) with $w=\sqrt p\,v$ gives
\begin{equation}\label{eq:emptyderiv}
 \sqrt p\,\mathcal V_B(p;u,v)=\sqrt p\,\Pi_B DF_{u\oplus0}(0\oplus v)+o(\sqrt p).
\end{equation}
Dividing by $\sqrt p$ and taking $p\to0$ gives the limiting normalized evolution. Amplitude independence then gives $\mathcal V_B(p;u,v)=L(u)v$ throughout the interval, with $L(u)v=\Pi_B DF_{u\oplus0}(0\oplus v)$. The derivative is real linear. Phase covariance gives $L(u)(iv)=iL(u)v$, so it is complex linear. Writing $L=L(u)$, conservation of the norm gives $\operatorname{Re}\langle v,Lv\rangle=0$ for all $v$. Equivalently, the Hermitian part of $L$ has zero expectation in every state; hence $L^\dagger=-L$.
\end{proof}
Writing $H_B(u)=i\hbar L(u)$, we obtain
\begin{equation}\label{eq:linearhistory}
 \boxed{i\hbar\dot v=H_B(u)v,\qquad H_B(u)^\dagger=H_B(u).}
\end{equation}
For this argument to hold for arbitrary $u$, differentiability is required at the corresponding states $u\oplus0$.

At fixed $u$, a real-linear derivative need not commute with multiplication by $i$. The phase condition in Theorem~\ref{thm:ownlinear} ensures that it does.

\subsubsection*{Density-matrix formulation}
An overall phase of $v$ is unobservable within an isolated sector. It is therefore natural to ask for amplitude independence of its pure-state density matrix (equivalently, its ray) rather than its state vector. The following version gives the same physical conclusion without requiring the phase covariance of Eq.~\eqref{eq:amplitudeind}.

\begin{theorem}[Linear density-matrix evolution]\label{thm:ray}
Retain the separate norm conservation and differentiability assumptions of Theorem~\ref{thm:ownlinear}. Assume instead that the time derivative of the pure-state density matrix $\rho_v=|v\rangle\langle v|$ is amplitude independent at fixed $u$ on the same interval as in Theorem~\ref{thm:ownlinear}, and independent of the phase chosen for $v$ (Ph-$\rho$). Then there is a bounded self-adjoint operator $H_B(u)$ such that
\begin{equation}\label{eq:raylinear}
 \dot\rho_v=-\frac{i}{\hbar}[H_B(u),\rho_v]
\end{equation}
for every unit $v$ and $p$ in that interval.
\end{theorem}
This says that measurements within the history evolve according to an ordinary Hamiltonian, even if the vector carries a nonlinear overall phase. The proof is in Appendix~\ref{app:quantumproofs}.
\paragraph{Remark (phase terms).} The theorem allows an additional real phase term $a(u,v,p)v$ in $i\hbar\dot v$. Differentiability requires $a\to0$ as $p\to0$, after any state-independent limiting term has been absorbed into $H_B(u)$. For example, $a(u,v,p)=p\lambda\langle v,Ov\rangle$ for bounded Hermitian $O$ and real $\lambda$ is compatible with this requirement. Such nonlinear phase terms do not affect measurements confined to the history, but relative phases may matter if the sectors subsequently interfere.

There is also freedom in the overall phase of the \emph{full} state. Adding $i f(\Psi)\Psi$ to a vector field, with $f$ real and invariant under overall rephasing, leaves its evolution on rays unchanged. For instance $f(\Psi)=\omega\|\Pi_B\Psi\|$, with $\omega$ a fixed frequency, can spoil differentiability of the vector field at an empty $B$ sector. For the result on rays it suffices that the evolution of the full quantum state up to an overall phase admit a local choice of vector field satisfying the stated differentiability assumption.

\subsection{Influence of a history of vanishing amplitude}\label{sec:endpoint}
Suppose two different states $u_1,u_2$ of history $A$ produce different physical effects in history $B$ at the same amplitudes and with the state $v$ of history $B$ held fixed. As $p\to1$, the amplitude of $A$ tends to zero and both full states approach the same state containing only $B$. A continuous evolution law cannot retain information about the state of a history that is no longer present. The difference between the two time derivatives of $v$ must vanish as the amplitude of $A$ tends to zero.

\begin{proposition}[Influence of a history of vanishing amplitude]\label{prop:source}
If $F$ is continuous at the state $0\oplus v$ containing only history $B$, then, without assuming amplitude independence,
\begin{equation}\label{eq:sourcevanish}
 \lim_{p\to1}\big[\mathcal V_B(p;u_1,v)-\mathcal V_B(p;u_2,v)\big]=0.
\end{equation}
The same statement holds for finite-time maps that preserve the sector norms and are continuous at $0\oplus v$, with the normalized final states replacing the time derivatives.
\end{proposition}
\begin{proof}
Both full states tend to $0\oplus v$. The normalization factor $\sqrt p$ tends to one, so the two derivatives of the normalized states tend to the same vector $\Pi_B F(0\oplus v)$. The finite-time proof replaces $F$ by the evolution map.
\end{proof}
The difference in Eq.~\eqref{eq:sourcevanish} tests whether changing the state of $A$ can change the dynamics in $B$. Continuity forces this difference to vanish but does not specify how rapidly. 

For example, let $H_B$ be a fixed Hermitian Hamiltonian, $O_A,O_B$ bounded Hermitian observables in the respective sectors, and $\lambda$ a real coupling. The law $i\hbar\dot v=[H_B+\lambda\langle u,O_Au\rangle O_B]v$ is linear in $v$ and independent of $p$, but changing $u$ changes the Hamiltonian in $B$. For generic Hermitian observables the influence remains finite even when $A$ disappears, so the vector field $F$ cannot be continuous at $0\oplus v$. Multiplying the interaction by $1-p$ makes the influence vanish continuously, but sacrifices full amplitude independence. These models are developed in Sec.~\ref{sec:models}.

\subsection{Separating the two amplitude dependences}\label{sec:ampsplit}
Changing the weight of $B$ and changing the weight of a history that acts on $B$ test different properties of the dynamics. A coupling proportional to the weight of $A$, for instance, can affect $B$ with a strength independent of $B$'s own weight.

With two histories, decreasing the amplitude of one necessarily increases that of the other. To vary the amplitude of $B$ independently of that of $A$, let $p_A,p_B$ denote the independently variable squared amplitudes of $A,B$. Introduce a third record sector $\mathcal H_D$ with normalized state $z$ whose amplitude adjusts to maintain normalization:
\begin{equation}\label{eq:threehist}
 \Psi=\sqrt{p_A}\,u\oplus\sqrt{p_B}\,v\oplus\sqrt{1-p_A-p_B}\,z.
\end{equation}
Write $\mathcal V_B^{(3)}(p_A,p_B;u,v,z)=\mathcal V_B[\Psi]$. To test dependence on $p_B$, hold $p_A$ fixed and transfer weight between $B$ and $D$. To test the influence of $A$, hold $p_B$ fixed and transfer weight between $A$ and $D$. Both comparisons specify paths through the space of states. Interpreting the first as an experimental change of $B$'s weight alone requires an inert auxiliary sector or independent control of its influence on $B$.
\begin{description}
\item[(Amp-R)] Independence from the amplitude of $B$: $\mathcal V_B^{(3)}(p_A,p_B;u,v,z)$ is independent of $p_B$ at fixed $p_A,u,v,z$ along Eq.~\eqref{eq:threehist}, with $0<p_B<1-p_A$ (or a specified subinterval).
\item[(Amp-S)] Amplitude independence of interhistory influence: the effect on $B$ of changing the state of $A$ is independent of the amplitude of $A$. More precisely, at fixed $0<p_B<1$ and $u_1,u_2,v,z$, the difference
\[
 \mathcal V_B^{(3)}(p_A,p_B;u_1,v,z)-\mathcal V_B^{(3)}(p_A,p_B;u_2,v,z)
\]
is independent of $p_A$ for $0<p_A<1-p_B$ along Eq.~\eqref{eq:threehist} (or on a specified subinterval extending to $p_A=0$). This concerns the effect of changing the state of $A$, not all dependence on $p_A$.
\end{description}
The two assumptions are logically distinct. A history's evolution may be independent of its own amplitude while the influence of another history's state depends on that history's amplitude. Alternatively, a history may evolve independently of the states of all other histories while its dynamics depends on its own amplitude. Section~\ref{sec:models} gives both examples. As the amplitude of $A$ tends to zero, both full states approach the same state, with history $B$ still present. The continuity argument of Proposition~\ref{prop:source} therefore applies to this family.

\begin{corollary}[Amplitude independence of interhistory influence]\label{cor:ampsource}
If $F$ is continuous at the limiting state with $p_A=0$, (Amp-S) excludes any dependence of the evolution in $B$ on the state of $A$ throughout the specified amplitude interval.
\end{corollary}
\begin{proof}
The difference in the definition of (Amp-S) is constant and tends to zero as $p_A$ tends to zero.
\end{proof}

\begin{corollary}[Linearity from (Amp-R)]\label{cor:ampreceive}
At fixed $0<p_A<1$ and $u,z$ in Eq.~\eqref{eq:threehist}, assume (Norm), (Amp-R) for all unit $v$ on an interval extending to $p_B=0$, phase covariance (Ph), and differentiability at $\sqrt{p_A}u\oplus0\oplus\sqrt{1-p_A}z$. Then the evolution of $v$ is linear throughout that interval. The generator may depend on $p_A,u,z$; the result need not extend to other amplitude variations.
\end{corollary}
\begin{proof}
The $D$ component changes by $O(p_B)$ while $B$ gains $\sqrt{p_B}\,v$. Thus differentiability at zero amplitude of $B$ constrains all first-order variations in that history. Applying the argument of Theorem~\ref{thm:ownlinear}, with the normalized states $u,z$ held fixed, gives the result.
\end{proof}

\subsection{Autonomous linear evolution}
We now combine the differentiability and continuity results at the two limiting states to establish autonomous linear evolution.
\begin{corollary}[Autonomy from continuity]\label{cor:endpoint}
In the setting of Eq.~\eqref{eq:smallhistory}, suppose $\dot v$ is independent of $p$ at fixed $u,v$ for all unit $u,v$ and $0<p<1$. Suppose $F$ is continuous at $0\oplus v$ for every unit $v$. Then the corresponding evolution in $B$ satisfies full autonomy (Aut-F). Its value agrees with the evolution in the state $0\oplus v$.
\end{corollary}
\begin{proof}
(Amp) allows us to evaluate $\dot v$ at any amplitude by taking the limit $p\to1$. Continuity then gives
\[
 \mathcal V_B(p;u,v)=\lim_{p^{\prime}\to1}\mathcal V_B(p^{\prime};u,v)=\Pi_B F(0\oplus v).
\]
The last expression contains no $u$.
\end{proof}

\begin{theorem}[Autonomous linear evolution (main theorem)]\label{thm:twoendpoint}
Assume (Norm), full (Amp) for every unit $u,v$ throughout $0<p<1$, (Diff) at $u_0\oplus0$ and state-vector phase covariance (Ph) at $u=u_0$ on an interval extending to $p=0$, for one fixed unit $u_0$, and (Cont) at $0\oplus v$ for every unit $v$. Then
\begin{equation}\label{eq:autonomouslinear}
 \boxed{i\hbar\dot v=H_Bv,\qquad H_B^\dagger=H_B},
\end{equation}
where $H_B$ is bounded and independent of $u,p$.
\end{theorem}
\begin{proof}
Corollary~\ref{cor:endpoint} makes $\dot v$ independent of $u,p$. This is why differentiability and phase covariance need only be imposed at the indicated endpoint and fixed $u_0$, respectively. At $u=u_0$, Theorem~\ref{thm:ownlinear} gives the stated equation of motion. Hence the same law holds for every $u,p$.
\end{proof}
The result also applies to one history in a state with many preserved sectors: treat the orthogonal complement of that sector as $\mathcal H_A$. Vary the amplitude of the history under consideration while rescaling all the other histories by the same factor, keeping their relative amplitudes and normalized states fixed.

\paragraph{When global phase symmetry suffices.} In Theorem~\ref{thm:twoendpoint}, one can replace (Ph) by the requirement that multiplying the full wave function by an overall phase multiplies its time derivative by the same phase, $F(e^{i\theta}\Psi)=e^{i\theta}F(\Psi)$. To see why, consider the state in which only $B$ is present. Changing the phase of $v$ now changes the overall phase of the full state. By Corollary~\ref{cor:endpoint},
\[
 \mathcal V_B(p;u,e^{i\theta}v)
 =\Pi_B F(0\oplus e^{i\theta}v)
 =e^{i\theta}\Pi_B F(0\oplus v)
 =e^{i\theta}\mathcal V_B(p;u,v).
\]
For a finite-time map $\Phi_t$, the same argument applies with $\Phi_t$ in place of $F$ whenever the normalized final state is autonomous. For the small-weight estimates in Sec.~\ref{sec:suppression_intro_anchor}, rephasing one component while leaving the others fixed remains a separate physical assumption.

\subsection{Finite-time evolution and unbounded Hamiltonians}\label{sec:finitequantum}
The results for the differential equation give bounded generators because the derivative of the vector field is bounded. This is too restrictive for ordinary field theory, where Hamiltonians are generally unbounded and their instantaneous action is defined only on a dense domain. There is a simple alternative: apply the same argument to the map from initial to final states, rather than to its time derivative. Even if the self-adjoint Hamiltonian $H$ is unbounded, the evolution operator $U_t=e^{-iHt/\hbar}$ is bounded and unitary. A linear map that preserves norms is an isometry; in infinite dimension it need not be unitary unless its range is the entire Hilbert space. Reversibility supplies this last condition.

\begin{theorem}[Finite-time linearity]\label{thm:finitequantum}
Let $\Phi_t$ be a map on the unit sphere preserving both sector norms. For a fixed $t$, define $V_t(u,v)$ by (Amp) wherever amplitude independence holds. At a fixed unit $u$, assume differentiability of the map at $u\oplus0$, amplitude independence and phase covariance of the normalized final component on $0<p<p_0$, with $0<p_0\le1$. Thus for every unit $v$, real $\theta$ and $0<p<p_0$:
\begin{equation}\label{eq:finiteamp}
\begin{aligned}
 \Pi_B\Phi_t(\sqrt{1-p}\,u\oplus\sqrt p\,v)&=\sqrt p\,V_t(u,v),\\
 V_t(u,e^{i\theta}v)&=e^{i\theta}V_t(u,v).
\end{aligned}
\end{equation}
Then the following hold.
\begin{enumerate}
\item At fixed $t,u$, $V_t(u,v)=U_B(t;u)v$, where $U_B(t;u)$ is a complex-linear isometry.
\item If amplitude independence holds for all unit $u,v$ throughout $0<p<1$ and $\Phi_t$ is continuous at $0\oplus v$ for all unit $v$, the normalized map is autonomous. Differentiability and phase covariance as in part 1 are then needed only at one fixed choice $u=u_0$. The common map is a complex-linear isometry $U_B(t)$.
\item If the assumptions of part 2 hold for every $t\in\mathbb R$ and the evolution maps for the full state form a strongly continuous one-parameter group (reversible time evolution, continuous in norm for each initial state), the autonomous maps form a strongly continuous unitary group. There exists a self-adjoint, possibly unbounded $H_B$ with $U_B(t)=\exp(-iH_Bt/\hbar)$ \cite{Stone}.
\end{enumerate}
\end{theorem}
The same small-component argument can therefore constrain the full evolution operator, without requiring a bounded Hamiltonian. The proof is in Appendix~\ref{app:quantumproofs}.

The finite-time formulation does not require differentiability in time on the entire unit sphere; the Schr\"odinger equation holds on the domain of the generator. Its amplitude-independence condition concerns the final normalized state rather than its instantaneous derivative. The distinction matters when histories interact, since feedback through another history can introduce amplitude dependence into the subsequent evolution even when the instantaneous condition holds.

\begin{corollary}[Finite-time evolution of physical states]\label{cor:finiteray}
Retain the separate norm preservation, differentiability and amplitude-independence assumptions of Theorem~\ref{thm:finitequantum}, but require phase invariance and amplitude independence only of the final pure-state density matrix, not of the final vector. \begin{enumerate}\item At fixed $t,u$, on the interval $0<p<p_0$ of part 1 of Theorem~\ref{thm:finitequantum}, the map on physical states is induced by a complex-linear or conjugate-linear isometry. \item With continuity at $0\oplus v$ for all unit $v$ and full (Amp) on density matrices for all unit $u,v$ throughout $0<p<1$, the map on physical states is autonomous. The differentiability and phase-invariance assumptions of part 1 need hold only for one fixed choice $u=u_0$. \item For a strongly continuous reversible one-parameter group of evolution maps for the full state satisfying these conditions on a separable Hilbert space, the evolution of the physical state is induced by a strongly continuous unitary group \cite{Bargmann} with a possibly unbounded self-adjoint generator \cite{Stone}.\end{enumerate}
\end{corollary}
For continuous reversible time evolution the physical-state dynamics is ordinary unitary evolution; an isolated map need not be complex linear. The proof is in Appendix~\ref{app:quantumproofs}.

\section{Physical implications and nonlinear models}\label{sec:physical}
\subsection{Nonlinear evolution without ordinary signaling}\label{sec:ordinarysignalling}
To see why ordinary no-signaling does not imply dynamical independence of histories, consider two noninteracting laboratories (1 and 2) with joint quantum state $\Psi$. Unlike the record sectors of Sec.~\ref{sec:smooth}, the two laboratories are tensor factors. Take a well-posed nonlinear evolution law of the form
\begin{equation}
 i\hbar\dot\Psi=[H_1(\rho_1)\otimes I+I\otimes H_2(\rho_2)]\Psi,
 \qquad \rho_1=\operatorname{Tr}_2\ket\Psi\bra\Psi,
\end{equation}
where $\rho_{12}=|\Psi\rangle\langle\Psi|$ is the joint density matrix, and $\rho_1$ and $\rho_2=\operatorname{Tr}_1\rho_{12}$ are its reduced density matrices ($\operatorname{Tr}_j$ traces out laboratory $j$). The Hermitian Hamiltonian of each laboratory depends only on its own reduced state. The term acting only on laboratory 2 drops out of the partial trace because $\operatorname{Tr}_2[I\otimes H_2,\rho_{12}]=0$. Thus $i\hbar\dot\rho_1=[H_1(\rho_1),\rho_1]$, and an analogous equation for laboratory 2. Each reduced state obeys a closed equation, so its initial value determines its evolution independently of the other laboratory. If the measuring apparatuses are included and their record probabilities follow the Born rule, operations in laboratory 2 that leave the initial reduced state in laboratory 1 unchanged cannot change its subsequent statistics.

The projection-based argument does not apply to this full-state evolution. In linear quantum mechanics, projecting first and evolving the selected states gives the same local statistics as evolving the complete entangled state and then conditioning on the record. This equivalence need not survive nonlinear evolution.

Ordinary no-signaling concerns spatially separated laboratories, not different decohered outcomes within a laboratory. The reduced state of laboratory 1 can evolve independently of operations in the distant laboratory that leave its initial reduced state unchanged, while $H_1(\rho_1)$ can still depend on the mixture of its own decohered outcomes. Ordinary no-signaling between laboratories is therefore compatible with an Everett phone.

For a concrete example, let laboratory 1 contain a measured qubit $S$ with preserved measurement records and a probe qubit $P$ initially in $|0\rangle$. Take the nonlinear Hamiltonian $H_1(\rho_1)=\lambda\langle Z_S\rangle X_P$, where $Z_S,X_P$ are Pauli operators acting on the respective qubits, $\langle Z_S\rangle$ is its expectation in the full laboratory state, and $\lambda$ sets the interaction energy. After an equal-weight measurement of $Z_S$, the full expectation $\langle Z_S\rangle$ is initially zero. An operation conditional on the record $Z_S=-1$ that flips $S$ to $|0\rangle$ (without erasing the record) changes that expectation to one. The probability of finding the probe in $|1\rangle$ after an interval $t$ with fixed $\langle Z_S\rangle$ is $\sin^2(\lambda\langle Z_S\rangle t/\hbar)$, changing from zero to a generically nonzero value. The probe thus responds even in the other outcome, while operations in laboratory 2 that preserve the reduced state of laboratory 1 still cannot signal to it.

The next subsection uses a more restricted no-signaling principle to motivate amplitude independence for autonomous copies.

\subsection{Amplitude independence and unrelated measurements}\label{sec:spectator}
Suppose an experiment is performed while a distant, noninteracting laboratory carries out a quantum coin toss. The branching associated with the coin toss changes the amplitudes assigned to copies of the first experiment in the universal wave function. Should this change the physics experienced by the experimenter?

Let $\psi$ be the normalized initial state of the first experiment and $\eta$ the squared amplitude of the first spectator outcome. The second system, the spectator, produces two orthogonal environmental records $R_1,R_2$. Immediately after this process the joint state is
\begin{equation}\label{eq:spectator}
 \Psi=\psi\otimes(\sqrt \eta\,R_1+\sqrt{1-\eta}\,R_2),\qquad 0<\eta<1.
\end{equation}
The experiment has exactly the same initial state in each record sector. Only the squared amplitudes associated with the spectator records differ. If the experiment subsequently evolves differently in the two sectors because of these amplitudes, unrelated branching affects its physics.

A pure state cannot be a mixture of physically distinct states. Spectator independence requires that changing the preparation or subsequent evolution of an initially uncorrelated, noninteracting spectator leave the reduced physical state of the experiment unchanged. If the unbranched experiment remains pure, every conditional copy must therefore have that same physical state.
\begin{proposition}[Spectator independence]\label{prop:spectator}
\begin{enumerate}
\item Suppose the experiment without spectator branching remains pure and the spectator records and their weights are preserved. Spectator independence implies that both conditional physical states agree with the state without spectator branching, even if the conditional states are initially allowed to be mixed.
\item If the evolution of each copy depends only on its own physical state and squared amplitude, through the same law for all copies and for the experiment without spectator branching, varying the spectator branching amplitudes establishes amplitude independence over the accessible weights.
\end{enumerate}
\end{proposition}
\begin{proof}
Write $\psi_0(t)$ for the pure state of the experiment without spectator branching and $\rho_{R_j}(t)$ for the conditional density matrices. Spectator independence requires
\begin{equation}\label{eq:spectatormix}
 \eta\rho_{R_1}(t)+(1-\eta)\rho_{R_2}(t)=\rho_0(t),\qquad
 \rho_0=|\psi_0\rangle\langle\psi_0|.
\end{equation}
The right side is a rank-one projector. A pure state cannot be a statistical mixture of physically distinct states: take its expectation in any vector perpendicular to $\psi_0$. Both terms on the left are nonnegative with positive coefficients, so each must vanish. By positivity both conditional density matrices have support only on the ray of $\psi_0$; their unit trace then gives $\rho_{R_1}=\rho_{R_2}=\rho_0$.

Under the assumption of part 2, the evolution of each copy and of the unbranched experiment is given by the same function of its initial physical state and its own squared amplitude. Varying $\eta$ then establishes equality with the evolution without spectator branching at every realized amplitude. Splitting an existing history of squared amplitude $p_0$ yields $p_0\eta$ and $p_0(1-\eta)$, provided spectator independence also holds for the conditional experiment within that history. This extends the argument to successive branching.
\end{proof}

The spectator argument requires neither entanglement nor collapse. It compares copies of the same experiment. Equation~\eqref{eq:weightedexpect} below illustrates how a law can pass this test yet respond to a redistribution of weight between physically different histories.

\subsection{Intrinsic nonlinearity and interhistory influence}\label{sec:models}
There are two ways in which the evolution within a history can depart from ordinary linear, autonomous quantum mechanics. Its Hamiltonian may depend on its own state, producing intrinsic nonlinearity, or on states in other histories. Such dependence can permit communication when an observer can control a change that another observer can detect. The following examples illustrate these possibilities and their relation to amplitude independence and differentiability.

Consider two record sectors with $w_\alpha=\sqrt{p_\alpha}v_\alpha$, where $v_\alpha$ is normalized ($v_A=u$ and $v_B=v$ in the notation of Sec.~\ref{sec:smooth}). In the examples $O_\alpha$ and $H_\alpha$ are bounded Hermitian operators, and $\lambda$ is a real coupling chosen so that the nonlinear term has units of energy. These are models of quantum evolution; we do not assume that they have consistent gravitational completions.

\paragraph{Global expectation-value coupling.} A useful model of the two different kinds of nonlinearity is an expectation-value interaction, of the type used in Refs.~\cite{polchinski,KR}. Its Hamiltonian depends on an expectation value in the full state:
\begin{equation}\label{eq:globalexpect}
 i\hbar\dot\Psi=(H_0+\lambda\langle\Psi,O\Psi\rangle O)\Psi,
 \qquad O=O_A\oplus O_B,
\end{equation}
with $H_0=H_A\oplus H_B$. The sectors do not mix. Define $o_\alpha=\langle v_\alpha,O_\alpha v_\alpha\rangle$. The equation of motion for $v$ is
\begin{equation}\label{eq:weightedexpect}
 i\hbar\dot v=\left[H_B+\lambda(p_Ao_A+p_Bo_B)O_B\right]v.
\end{equation}
The term involving $A$ is linear in $v$ at fixed $u,p_A$. It remains finite as $p_B\to0$ and can allow communication between histories. The term involving $B$ is nonlinear in $v$ but proportional to $p_B$. The model is smooth and generally fails (Amp-R) and (Amp-S). The interhistory coupling proportional to $p_A$ below isolates the contribution from $A$; the cubic self-interaction isolates the intrinsic nonlinear term.

Despite this amplitude dependence, the model can pass the spectator test when $O$ acts nontrivially only on the experimental degrees of freedom. Identical copies then give identical expectation values; the full expectation is unchanged. This does not test dependence on other histories with different states.

\paragraph{Unsuppressed interhistory coupling.} To obtain an amplitude-independent coupling without intrinsic nonlinearity, retain only the expectation value in the normalized state of $A$ and let $A$ evolve linearly:
\begin{equation}\label{eq:oneway}
 i\hbar\dot v=[H_B+\lambda o_A O_B]v.
\end{equation}
At fixed initial state in $A$, evolution in $B$ is linear but can carry a signal from $A$. The vector field is smooth when the amplitude of $B$ vanishes while $A$ remains present. But as the amplitude of $A$ tends to zero with $B$ still present, the Hamiltonian in $B$ continues to depend on $u$. If the influence persists, different approaches to the same full state give different time derivatives, so the evolution law is discontinuous there (Proposition~\ref{prop:source}).

\paragraph{Interhistory coupling proportional to squared amplitude.} Multiplying the interaction term in Eq.~\eqref{eq:oneway} by $p_A$ makes it vanish as the amplitude of $A$ tends to zero. This gives a smooth example in which the dynamics within a history is independent of its own amplitude but not of the state of another history:
\begin{equation}\label{eq:threephone}
 i\hbar\dot w_B=\big[H_B+\lambda\langle w_A,O_Aw_A\rangle O_B\big]w_B,
\end{equation}
with the same notation and bounded Hermitian operators. Let $A$ and the auxiliary sector $D$ evolve linearly. This one-way example defines a deterministic evolution law; we do not assume that it derives from a reciprocal Hamiltonian energy functional. The norms are separately conserved and the function $F$ is smooth. The equation for the normalized state is
\[
 i\hbar\dot v=\big[H_B+\lambda p_A o_A O_B\big]v.
\]
At fixed $p_A$, varying $p_B$ changes the auxiliary amplitude but leaves the Hamiltonian in $B$ unchanged. Changing the state $u$ of $A$ or its squared amplitude $p_A$ can, however, change this Hamiltonian. For example, take $H_A=H_B=0$ and prepare $B$ in a superposition of two eigenstates of $O_B$ with different eigenvalues. If an observer in $A$ can select two values of $o_A$, the relative phase in $B$ accumulates at two different rates. An interference measurement within $B$ can distinguish the preparations even though its evolution is linear at each fixed $o_A$. This is not a counterexample to Corollary~\ref{cor:endpoint}, which assumes full (Amp), including varying the amplitude of $A$.

In the following examples the equation in each sector is independent of the states of the other sectors. Write $w$ for the unnormalized state in a sector, $p=\|w\|^2$ and $v=w/\sqrt p$. Let $O$ be a bounded Hermitian observable and $H_0$ the ordinary Hamiltonian of that sector.

\paragraph{Cubic self-interaction.} A smooth model uses a matrix element evaluated in the unnormalized component:
\begin{equation}\label{eq:smoothmodel}
 i\hbar\dot w=\big(H_0+\lambda\langle w,Ow\rangle O\big)w.
\end{equation}
This equation has a smooth cubic nonlinearity. It follows from adding $\lambda\langle w,Ow\rangle^2/2$ to the energy, since
\[
 \frac{\delta}{\delta w^*}\left[\frac{\lambda}{2}\langle w,Ow\rangle^2\right]
 =\lambda\langle w,Ow\rangle Ow.
\] The equation for the normalized state is now
\[
 i\hbar\dot v=\big(H_0+p\lambda\langle v,Ov\rangle O\big)v.
\]
The effective nonlinear coupling is $p\lambda$. If $p$ is very small, so is the nonlinear correction, even if the underlying $\lambda$ is not especially small.\footnote{For a homogeneous extension away from the unit sphere, divide the expectation in Eq.~\eqref{eq:smoothmodel} by the squared norm of the full wave function. This remains smooth near normalized full states.} Normalizing instead by the squared norm of the small component leads to the next example.

\paragraph{Amplitude-independent self-interaction.} One can normalize the nonlinear expectation within the individual sector:
\begin{equation}\label{eq:nonsmooth}
 i\hbar\dot w=\left(H_0+\lambda\frac{\langle w,Ow\rangle}{\|w\|^2}O\right)w,
 \qquad w\ne0.
\end{equation}
At $w=0$ the vector field is defined to be zero. Substituting $w=\sqrt p\,v$ gives $i\hbar\dot v=(H_0+\lambda\langle v,Ov\rangle O)v$, independent of $p$. For example, let $O$ be the Pauli matrix $Z$ and take $H_0=0$. The relative phase between the two basis states advances at a rate proportional to their population difference. This is not a fixed linear Hamiltonian.

The bounded-operator model is Lipschitz, even at zero, so solutions exist and are unique with continuous dependence on initial data. It is nevertheless generically not differentiable at zero.\footnote{Writing $o(w)=\langle w,Ow\rangle/\|w\|^2$, the variance bound gives $\|Do_w\|\le 2\|O\|/\|w\|$ for $w\ne0$, where the norm of the derivative is its operator norm. The product rule and $|o(w)|\le\|O\|$ bound the derivative of $-i\lambda o(w)Ow/\hbar$ by $3|\lambda|\|O\|^2/\hbar$; continuity at zero extends the Lipschitz bound there. Positive rescaling rescales the vector field by the same factor, so a derivative at zero would have to agree with the whole nonlinear map.} Ordinary well-posedness is weaker than the differentiability required by our linearity theorems. Under the separate norm conservation and physical-state phase conditions of Theorem~\ref{thm:ray}, amplitude-independent intrinsic nonlinearity persisting down to zero amplitude requires failure of state-vector differentiability there. Whether a fundamental theory permits such behavior is a separate physical question.

\paragraph{Logarithmic nonlinearity in disjoint sectors.} The logarithmic Schr\"odinger equation of Bia\l ynicki-Birula and Mycielski \cite{BBM} is another instructive case. Write its nonlinear potential as $b\ln(|\psi(x)|^2/n_*)$, where $b$ is real and $n_*$ is a fixed reference density. The equation is $i\hbar\dot\psi=H_0\psi+b\ln(|\psi|^2/n_*)\psi$. Rescaling $\psi$ by a constant $c$ adds the spatially constant potential $b\ln|c|^2$. Relative phases and normalized probabilities are unchanged by this extra potential; it generates only an overall phase.

In an idealization with disjoint, preserved configuration-space sectors and no kinetic leakage, the logarithmic term acts autonomously on each sector. For $w=rv$, with $r=\sqrt p$, its nonlinear contribution to the vector field is
\[
 F_{\log}(rv)=-\frac{ib}{\hbar}rv\big[\ln r^2+\ln(|v|^2/n_*)\big].
\]
Here $|v|^2$ denotes the pointwise density $|v(x)|^2$. The quotient $F_{\log}(rv)/r$ diverges as $r\to0$ for $b\ne0$ (take a nonzero $v$ for which the logarithmic term is defined). Removing the divergent overall phase leaves nonlinear dynamics of the physical state. Theorem~\ref{thm:ray} then shows that no differentiable evolution law for the state vector reproduces that autonomous amplitude-independent nonlinear law for the physical state. 

Unlike the amplitude-independent self-interaction, the logarithmic equation is defined directly in a configuration representation. It illustrates that the required differentiability can fail without an explicit decomposition into histories.

Table~\ref{tab:models} summarizes the properties of the examples.
\begin{table}[!htbp]
\centering
\caption{Generic properties of representative nonlinear quantum evolution laws.}\label{tab:models}
\small\renewcommand{\arraystretch}{1.15}
\setlength{\tabcolsep}{3pt}
\begin{tabular}{@{}>{\raggedright\arraybackslash}p{.23\linewidth}>{\raggedright\arraybackslash}p{.17\linewidth}*{3}{>{\raggedright\arraybackslash}p{.105\linewidth}}>{\raggedright\arraybackslash}p{.21\linewidth}@{}}
\textbf{Model} & \textbf{Intrinsic nonlinearity} & \textbf{Influence} & \textbf{Amp-R} & \textbf{Amp-S} & \textbf{Regularity} \\ \hline
Linear & No & No & Yes & Automatic & Smooth\\
Global expectation & Yes, $O(p)$ & Yes & No & No & Smooth\\
Cubic self-interaction & Yes, $O(p)$ & No & No & Automatic & Smooth\\
Amplitude-independent self-interaction & Yes & No & Yes & Automatic & Not differentiable\\
Logarithmic (disjoint sectors) & Yes & No & Yes (density matrices) & Automatic & Not differentiable\\
Suppressed interhistory coupling & No & Yes & Yes & No & Smooth\\
Unsuppressed interhistory coupling & No & Yes & Yes & Yes & Discontinuous at $p_A=0$\\ \hline
\end{tabular}
\par\smallskip\raggedright\noindent Intrinsic nonlinearity refers to the equation of motion with other histories held fixed, not feedback. ``Automatic'' means (Amp-S) holds because the evolution is independent of the states of other histories. Amp-R and Amp-S use the auxiliary-sector variations of Sec.~\ref{sec:ampsplit}. Regularity refers to the smoothness of $F$, including empty sectors, for generic nontrivial choices of the observables. Linear parts are bounded except in the logarithmic example on its stated domain.
\end{table}

\FloatBarrier
\subsection{Suppression of nonlinear effects}\label{sec:suppression_intro_anchor}
Suppose amplitude independence is not exact. Could the observed linearity of quantum mechanics nevertheless be related to our inhabiting a history of very small amplitude?

Assume that changing the overall phase of any component multiplies its own projected time derivative by the same phase factor and leaves the time derivatives in the other histories unchanged. We call this independent phase symmetry: it combines the state-vector phase covariance of (Ph) in the rephased sector with invariance of the derivatives in the other sectors. Covariance of a component's own projected derivative, together with bounded third derivatives, limits its intrinsic nonlinear corrections to order its squared amplitude. Invariance of the other sectors' derivatives, together with bounded second derivatives, gives a bound of the same order on its influence on another history whose amplitude remains bounded away from zero.

The cubic self-interaction in Eq.~\eqref{eq:smoothmodel} illustrates the mechanism: a cubic term in the unnormalized component $w=\sqrt p\,v$ becomes an $O(p)$ correction after division by $\sqrt p$. More generally, if the projected evolution is real analytic, phase covariance requires a term containing $m$ factors of $w$ and $n$ factors of its complex conjugate to have $m-n=1$. Its total degree is odd, so the cubic, quintic and higher terms contribute $p,p^2,\ldots$ to the normalized evolution. Analyticity is not needed for the bounds below.

\paragraph{Intrinsic nonlinear corrections.}
Let $w$ denote the unnormalized component in $B$, and write the state as $\sqrt{1-\|w\|^2}u\oplus w$. Fix a unit $u$ and set
\[
 G_u(w)=\Pi_B F(\sqrt{1-\|w\|^2}u\oplus w).
\]
$G_u(w)$ gives the time derivative of the component $w$. Separate norm conservation and continuity at zero give $G_u(0)=0$, as in the proof of Theorem~\ref{thm:ownlinear}. For nonzero $w=\sqrt p\,v$, the time derivative of the normalized state is $\mathcal V_B(p;u,v)=G_u(w)/\sqrt p$. The following theorem uses only the covariance of this projected derivative under rephasing its own component.

\begin{theorem}[Suppression of nonlinear corrections]\label{thm:suppression}
Assume $G_u$ is three times Fr\'echet differentiable near zero with bounded third derivative, $G_u(e^{i\theta}w)=e^{i\theta}G_u(w)$, and the sector norm is separately conserved. Let $p=\|w\|^2>0$ and $v=w/\sqrt p$. Then
\begin{equation}\label{eq:suppress}
 G_u(\sqrt p\,v)=\sqrt p\,L(u)v+O(p^{3/2}),\qquad
 \boxed{\dot v=L(u)v+O(p).}
\end{equation}
Here $L(u)=D(G_u)_0$ is complex linear and anti-Hermitian. If state autonomy (Aut-S) holds, the leading operator is independent of $u$. The error bound is uniform over the states and times for which the third derivative bound is uniform.
\end{theorem}
\begin{proof}
Taylor's formula at zero gives $G_u(w)=L(u)w+R_u^{(3)}(w)$ with $\|R_u^{(3)}(w)\|\le c_{\rm der}\|w\|^3/6$ if $c_{\rm der}$ bounds the third derivative along the segment. Phase covariance gives $G_u(-w)=-G_u(w)$, so the constant and quadratic terms vanish. Differentiating the covariance identity at zero gives $L(u)(iw)=iL(u)w$, making the real-linear derivative complex linear. Separate norm conservation gives $\operatorname{Re}\langle w,G_u(w)\rangle=0$. Substituting $w=\sqrt p\,v$, dividing by $p$ and letting $p\to0$ gives $\operatorname{Re}\langle v,L(u)v\rangle=0$. Since $p$ is constant along the evolution, divide by $\sqrt p$ to obtain Eq.~\eqref{eq:suppress}. If the normalized law is independent of $u$, so is its limit at $p=0$.
\end{proof}
The leading evolution in $B$ is linear when the state $u$ of $A$ is held fixed, but $L(u)$ can depend on other histories without any small factor of $p$. The estimate constrains intrinsic nonlinearity, not the size of an influence from another history.

Without phase covariance, a bounded second derivative still gives $G_u(rv)=rL(u)v+O(r^2)$ for $r=\sqrt p$, since $G_u(0)=0$. With a bounded third derivative the expansion is
\[
 \dot v=L(u)v+\frac{\sqrt p}{2}D^2(G_u)_0[v,v]+O(p).
\]
Thus smoothness alone suppresses the higher-order correction by $O(\sqrt p)$; sign symmetry eliminates the quadratic term in $G_u$ and strengthens the suppression to $O(p)$ under the third derivative bound. Without a suitable phase condition the leading real-linear operator $L(u)$ need not be complex linear, so this is not necessarily an estimate of the deviation from an ordinary Schr\"odinger equation.

For autonomous dynamics the estimate also bounds the difference from linear evolution over a finite time. Suppose $\dot v=Lv+p\mathcal R(v,p)$ and $\|\mathcal R\|\le c_{\rm rem}$ along the trajectory. With the same initial state and the linear solution $v_0(t)=e^{Lt}v(0)$, the variation-of-constants formula gives
\[
 v(t)-v_0(t)=p\int_0^t e^{L(t-\tau)}\mathcal R(v(\tau),p)\,\dd\tau.
\]
Taking norms yields
\begin{equation}\label{eq:timebound}
 \|v(t)-v_0(t)\|\le pc_{\rm rem}|t|.
\end{equation}
This follows because the anti-Hermitian generator $L$ gives a norm-preserving propagator. For a bounded observable $O$, the difference between its two expectation values is at most $2\|O\|pc_{\rm rem}|t|$. The same bound holds for a time-dependent linear generator $L(t)$, using its unitary propagator in the variation-of-constants formula. If the normalized remainder is bounded by an energy scale $E_{\rm NL}$ divided by $\hbar$, the deviation is bounded by $pE_{\rm NL}|t|/\hbar$. Even a large nonlinear energy scale can give a small correction at sufficiently small squared amplitude and fixed duration. The bound is for a finite duration, not a guarantee of small deviations at arbitrarily late times.

We next estimate how a small amplitude of $A$ limits its influence on $B$, whose amplitude is held fixed and nonzero. The auxiliary sector absorbs the change in normalization as in Eq.~\eqref{eq:threehist}.

\begin{proposition}[Suppression of influence from small-amplitude histories]\label{prop:sourcebound}
Fix $0<p_B<1$ and $v,z$. Parametrize the full state by the component in $A$,
\[
 \Psi(w_A)=w_A\oplus\sqrt{p_B}v\oplus\sqrt{1-p_B-\|w_A\|^2}\,z.
\]
Assume the function $w_A\mapsto\mathcal V_B[\Psi(w_A)]$ has bounded second derivatives in $w_A$ near zero and is invariant under independent phase changes of $w_A$. If $c_{\rm src}$ bounds half the second derivative norm along the segments used in the Taylor expansion, then for unit $u_1,u_2$,
\begin{equation}\label{eq:sourcebound}
 \|\mathcal V_B[\Psi(\sqrt{p_A}u_1)]-\mathcal V_B[\Psi(\sqrt{p_A}u_2)]\|
 \le 2c_{\rm src}p_A .
\end{equation}
The difference between the density-matrix derivatives in trace norm is at most $4c_{\rm src}p_A$.
\end{proposition}
\begin{proof}
The symmetry under $w_A\to-w_A$ forces the first derivative at zero to vanish. Taylor's formula bounds each difference from the value of $\mathcal V_B$ at $w_A=0$ by $c_{\rm src}p_A$; the factor of two comes from adding these two remainders. The trace norm bound follows from the two rank-one terms in the density-matrix derivative.
\end{proof}
Appendix~\ref{app:quantumproofs} gives the density-matrix version. With phase symmetry but only differentiability, the error is $o(\sqrt{p_A})$, but not necessarily $O(p_A)$. Without phase invariance a bounded first derivative gives an $O(\sqrt{p_A})$ bound: the linear term in $w_A$ need not vanish.

With two histories, taking $p_A$ to zero leaves $p_B$ close to one. With three or more histories both weights can be small. The constant in Eq.~\eqref{eq:sourcebound} was obtained at fixed $p_B$ and may grow as $p_B$ decreases. The following example shows what continuity alone permits. Take bounded Hermitian observables $O_A,O_B$, a real coupling $\lambda$, and $w_A=\sqrt{p_A}u$, $w_B=\sqrt{p_B}v$. Add the following term to the equation in $B$: 
\[
 i\hbar\,\Delta\dot w_B=\lambda\frac{\langle w_A,O_Aw_A\rangle}{p_A+p_B}O_Bw_B,
\]
with the right-hand side defined to be zero when both components vanish. This contribution is continuous across both zero-amplitude sets. For $p_A,p_B>0$, dividing by the amplitude of $B$ gives
\[
 i\hbar\,\Delta\dot v=\lambda\frac{p_A}{p_A+p_B}\langle u,O_Au\rangle O_Bv.
\]
At fixed $p_B>0$ the expression vanishes as $p_A\to0$, but along $p_A=p_B\to0$ it approaches $\lambda\langle u,O_Au\rangle O_Bv/2$ for fixed $u,v$. Continuity alone does not ensure suppression of the normalized influence when the amplitude of $B$ also vanishes.

\paragraph{When both histories have small weight.} A bound on a mixed third derivative gives a uniform estimate even as $p_B$ tends to zero. In the three-sector family fix the unit state $z$ of $D$, write $a=w_A$, $b=w_B$, and define the unnormalized derivative in $B$ by
\[
 G(a,b)=\Pi_B F\big(a\oplus b\oplus\sqrt{1-\|a\|^2-\|b\|^2}\,z\big).
\]
Assume the empty $B$ sector is preserved, $G(-a,b)=G(a,b)$, and $G$ is twice continuously differentiable in $a$ near $(0,0)$. Suppose $D_a^2G$ is continuously differentiable in $b$ with $\|D_bD_a^2G\|\le M$ there. Here $D_a$ and $D_b$ denote partial derivatives in the two component vectors. Since $G(a,0)=0$ for every $a$, also $D_a^2G(a,0)=0$. Integrating in $b$ gives $\|D_a^2G(a,b)\|\le M\|b\|$. Evenness in $a$ gives $D_aG(0,b)=0$, so Taylor expansion in $a$ yields
\[
 \|G(a,b)-G(0,b)\|\le \tfrac12 M\|a\|^2\|b\|.
\]
For $b\ne0$, division by $\|b\|$ bounds the change in the normalized velocity by $Mp_A/2$. Comparing two states of $A$ at the same weight gives a bound $Mp_A$, uniform down to arbitrarily small positive $p_B$. In the preceding example, the required bound on the mixed third derivative fails as both amplitudes approach zero.

\paragraph{Feedback through other histories.}
Linearity at fixed $u$ need not imply finite-time linearity, since history $B$ may influence history $A$, which in turn changes the Hamiltonian in $B$. Independent phase symmetry eliminates the first-order response in $A$ to the small component in $B$. With differentiability, the resulting correction is $o(\sqrt p)$; bounded second derivatives give $O(p)$. The size of the feedback depends on how strongly $B$ perturbs $A$, how rapidly those perturbations grow, and how sensitively the Hamiltonian in $B$ depends on $A$. To quantify these effects, write the normalized evolution in $A$ as
\[
 \mathcal V_A(u,w)=\mathcal V_A[\sqrt{1-\|w\|^2}\,u\oplus w],\qquad w=\sqrt p\,v.
\]
\begin{proposition}[Suppression of nonlinear feedback]\label{prop:feedback}
Assume the following conditions, uniformly over the relevant states on a fixed finite time interval:
\begin{itemize}
\item (Norm), $\mathcal V_A(u,e^{i\theta}w)=\mathcal V_A(u,w)$, and bounded second derivatives in $w$ near zero, with $c_{\rm Tay}$ bounding half the second derivative norm.
\item $\mathcal V_A(\cdot,0)$ is Lipschitz with constant $c_{\rm rate}$.
\item $\dot v=L(u)v+p\mathcal R(u,v,p)$, with $\|\mathcal R\|\le c_{\rm rem}$ and $L(u)$ anti-Hermitian and Lipschitz in operator norm: $\|L(u)-L(u_0)\|_{\rm op}\le c_{\rm ham}\|u-u_0\|$ for any two relevant states.
\end{itemize}
Compare with the solutions obtained by neglecting feedback and the intrinsic nonlinear correction, $\dot u_0=\mathcal V_A(u_0,0)$ and $\dot v_0=L(u_0(t))v_0$ with the same initial states. For $t\ge0$ on this interval,
\begin{align*}
 \|u(t)-u_0(t)\|&\le c_{\rm Tay}p\int_0^t e^{c_{\rm rate}(t-\tau)}\dd\tau,\\
 \|v(t)-v_0(t)\|&\le pc_{\rm rem}t+c_{\rm ham}\int_0^t\|u(\tau)-u_0(\tau)\|\dd\tau=O(p).
\end{align*}
\end{proposition}
\begin{proof}
The first derivative at zero vanishes by symmetry under $w\to-w$, so $\|\mathcal V_A(u,w)-\mathcal V_A(u,0)\|\le c_{\rm Tay}p$. Gr\"onwall's inequality gives the first bound. Integrating the difference in the $B$ equations using the unitary propagator for $L(u_0(t))$ gives the second. If the hypotheses of Theorem~\ref{thm:ownlinear} hold along the trajectory, there is no intrinsic nonlinear correction.
\end{proof}
There is an asymmetry between the influence a small history experiences and the influence it exerts. Under the stated derivative and phase conditions, its intrinsic nonlinear corrections and its effect on a history whose amplitude is bounded away from zero are suppressed, but it can still experience a substantial influence from that history. Its evolution may therefore be nearly linear in its own state without being autonomous. The finite-time corrections also depend on the derivative bounds and the duration of the experiment.

If the equation of motion depends only weakly on amplitude, to what extent does it depart from linear, autonomous evolution? The following proposition bounds these departures when the amplitude dependence is uniformly small near the appropriate limits.
\begin{proposition}[Consequences of approximate amplitude independence]\label{prop:stability}
Suppose $\mathcal V_B(p;u,v)$ differs from a function $f(u,v)$ independent of the relative amplitudes by at most $\delta$ for all sufficiently small positive $p$. Under (Diff), (Norm) and state-vector phase covariance (Ph),
\[
 \|f(u,v)-L(u)v\|\le\delta,
\]
where $L(u)$ is the bounded complex-linear anti-Hermitian derivative evaluated at $u\oplus0$. If the same amplitude-independence error bound holds near $p=1$ and (Cont) holds there, then $\|f(u_1,v)-f(u_2,v)\|\le2\delta$. 
\end{proposition}
\begin{proof}
Take the limit $p\to0$ to obtain the first bound. As $p\to1$, the two derivatives of the normalized state have the same limit, so two applications of the error bound give the second.
\end{proof}

These are bounds on the comparison function $f$. To bound the actual evolution at intermediate weights, one also needs control of its difference from $f$ there. For example, on any interval where $\|\mathcal V_B(p;u,v)-f(u,v)\|\le\delta$, the first bound gives $\|\mathcal V_B(p;u,v)-L(u)v\|\le2\delta$. Endpoint control alone allows a nonlinear term supported entirely inside the interval.

\subsection{Nonlinear interactions between macroscopic outcomes}\label{sec:macrooutcomes}
A macroscopic measurement outcome can correspond to an enormous number of finer histories. Even if each has a negligible squared amplitude, their combined squared amplitude can be substantial. Does subdividing an outcome into increasingly many histories necessarily suppress its nonlinear influence?

Let $\mathcal S$ be the set of record labels associated with a specified outcome. The corresponding subspace is $\mathcal H_{\mathcal S}=\bigoplus_{\alpha\in\mathcal S}\mathcal H_\alpha$, with orthogonal projector $\Pi_{\mathcal S}$ and total squared amplitude
\[
 p_{\mathcal S}=\|\Pi_{\mathcal S}\Psi\|^2=\sum_{\alpha\in\mathcal S}p_\alpha.
\]
A measurement outcome can be manipulated collectively, rather than one microscopic record at a time. Treating its whole subspace as a single record sector, the continuity argument of Proposition~\ref{prop:source}, applied to the family of Eq.~\eqref{eq:threehist}, requires its influence on another history to vanish as its amplitude tends to zero, provided the amplitude of the other history remains fixed and nonzero. With the additional derivative and phase conditions of Proposition~\ref{prop:sourcebound}, the bound is $O(p_{\mathcal S})$. This bounds the change in the equation of motion in another history due to changing the normalized state of the whole outcome, not the entire Hamiltonian in that history. Arbitrary nonlinear influences need not add over individual histories.

For example, take $\ket\Psi=\sum_{\alpha=1}^{N_{\rm rec}}\sqrt{p_\alpha}\ket{\psi_\alpha}$ with orthogonal normalized record states and positive squared amplitudes summing to one. For the global expectation law of Eq.~\eqref{eq:globalexpect}, if $O$ does not mix the environmental records (or its off-diagonal record matrix elements are negligible), $\langle O\rangle_\Psi\simeq\sum_\alpha p_\alpha\langle O_\alpha\rangle_\alpha$. If an outcome of total squared amplitude $1/2$ comprises $M$ equal records with expectation $o$, its contribution remains $\sum_{j=1}^{M}o/(2M)=o/2$. An operation conditioned on the macroscopic outcome can change the expectation in all its finer histories and therefore produce a finite signal even when each individual contribution is tiny. The contributions from identical copies also compensate for the reduction of the intrinsic nonlinear term when a history is subdivided. In this model the total squared amplitude, not the number of histories, controls the collective influence.

Subdivision also matters for intrinsic nonlinearity. Suppose an unrelated measurement splits a history of weight $p$ into $N$ equal copies of an experiment. If the cubic law in Eq.~\eqref{eq:smoothmodel} acts separately on each copy, the coefficient $p\lambda$ becomes $p\lambda/N$. In the global expectation model, all the copies contribute to the same expectation value and the original coefficient is recovered. A prediction based on a small Born weight thus requires a physical reason for choosing the sectors to which the law applies.

Could repeated spectator branching itself enforce linearity? If autonomous copies reproduce the original experiment, a bound of order $p/N$ on each copy might constrain the original experiment for arbitrarily large $N$. This would require a common identification of the experimental states across successive splittings and a bound uniform in $N$. The fixed-sector estimates above do not establish these conditions.

\subsection{Scope and limitations}\label{sec:approxrecord}
Decoherence need not make record sectors exactly invariant. Amplitude leaking into a history may be negligible compared with the universal wave function but large compared with that history's own amplitude. Normalizing the state within the history amplifies this leakage. For example, let $f_B$ denote the time derivative of the normalized state in the absence of leakage and $\xi_{\rm leak}$ an additional contribution from leakage into the sector. If $\dot w_B=\sqrt p\, f_B+\xi_{\rm leak}$, the component of the derivative of the normalized state perpendicular to $v$ receives a correction $\Pi_{v^\perp}\xi_{\rm leak}/\sqrt p$, where $\Pi_{v^\perp}=I-|v\rangle\langle v|$. Its norm can be as large as $\|\xi_{\rm leak}\|/\sqrt p$. If the sectors themselves move, derivatives of their projectors contribute to the leakage as well. Uniform control relative to $\sqrt p$, not merely small absolute leakage, is required. 

To retain the $O(p)$ intrinsic suppression estimate for the physical state in the presence of leakage, a sufficient instantaneous bound is $\|\Pi_{v^\perp}\xi_{\rm leak}\|=O(p^{3/2})$. The parallel component can change the sector norm or the overall phase without directly changing the physical state. This is a stronger requirement than small absolute leakage; uniform finite-time control also requires dynamical stability and bounds on changes in the sector norms. 

The argument also assumes that a history can have arbitrarily small nonzero amplitude for any normalized state under consideration. Suppose the smallest physically accessible nonzero weight is $p_{\min}>0$. In the model of Eq.~\eqref{eq:nonsmooth}, replace $1/p$ by a smooth function $h(p)$ that equals $1/p$ for $p\ge p_{\min}$ and is bounded near zero. The resulting vector field is smooth at the empty sector and can exhibit exactly amplitude-independent nonlinear evolution at every accessible nonzero weight. Extending an inference about linearity below a physical resolution scale thus requires additional information about the evolution law there.

Applying these results to real measurements requires a physical choice of record sectors, access to the weights used in the comparison, and control of the derivative bounds as the records are refined. Fixed, exactly preserved sectors idealize persistent decoherence. Their validity during branching or recoherence requires separate study. The finite-time argument accommodates unbounded Hamiltonians, but the existence of suitable sectors and uniform suppression bounds in quantum field theory remains open. Appendix~\ref{app:wellposed} examines well-posedness and a route to linearity based on no-signaling.

As the example of collective influence demonstrates, a macroscopic outcome may retain substantial collective influence even when intrinsic nonlinear effects within individual histories are very small. We now examine the restrictions gravity places on those interactions.

\section{Interacting semiclassical histories}\label{sec:background}
\subsection{A simple example: a force between two histories}\label{sec:ball}
A \emph{semiclassical history} is a history in which matter and spacetime geometry have approximately definite classical configurations. Consider a massive ball in two decohered histories with different positions. The environment retains the records, and each ball is described by a narrow wave packet. A nonlinear Schr\"odinger equation can couple the packets even when they no longer interfere. First neglect gravity, to isolate the force generated by nonlinear quantum evolution.

For simplicity, consider motion along one spatial dimension. The state of the ball and its environmental record is
\[
 \ket\Psi=\frac{1}{\sqrt{2}}\left(\ket{\psi_A}\ket{E_A}
                         +\ket{\psi_B}\ket{E_B}\right),
 \qquad \langle E_A|E_B\rangle=0.
\]
The orthogonal states $E_A,E_B$ represent environmental records. The normalized wave packets $\psi_A(x)$ and $\psi_B(x)$ are centered at $X_A$ and $X_B$. We treat the corresponding record sectors as fixed. Write $p_A=p_B=1/2$ for the squared amplitudes of the two components. The probability density of the ball in the full state, after summing over the environmental records, is
\[
 n(x)=\frac12|\psi_A(x)|^2+\frac12|\psi_B(x)|^2.
\]
Orthogonality of the environmental records removes the interference term. For a ball of mass $m$, the corresponding mass density is $mn(x)$. Here the probability density is used to construct a hypothetical nonlinear potential, not necessarily a gravitational interaction. In linear quantum mechanics the two packets then evolve independently under an ordinary external potential. Instead suppose that the potential itself is sourced by the density of the full state:
\begin{align*}
 i\hbar\partial_t\Psi(x)&=\left[-\frac{\hbar^2}{2m}\partial_x^2
                                   +U_\Psi(x)\right]\Psi(x),\\
 U_\Psi(x)&=\int\dd y\,V(x-y)n(y).
\end{align*}
Here $V(r)$ is a smooth, even interaction energy that tends to zero at large separation $|r|$. For example, $V(r)=-V_0\exp[-r^2/(2\ell^2)]$ with $V_0>0$ describes an attractive interaction of range $\ell$. The equation acts on the ball coordinate within each record sector, with the environmental records treated as fixed. The equation is nonlinear because the potential depends on the state on which it acts. This equation follows from a nonlinear Hamiltonian energy functional: add the energy $\frac12\int\dd x\,\dd y\,n(x)V(x-y)n(y)$ to the usual kinetic energy and vary with respect to the complex conjugate of the state. Density-dependent nonlinear equations of this type include the gravitational self-interaction proposed by Di\'osi \cite{Diosi1984}. We use a smooth short-range potential only to illustrate how nonlinear evolution produces forces, not as a relativistic theory of gravity.

Because the records are orthogonal and the Hamiltonian does not mix them, the equation for the packet in history $A$ is
\[
 i\hbar\partial_t\psi_A(x)=\left[-\frac{\hbar^2}{2m}\partial_x^2
 +\frac12\int\dd y\,V(x-y)|\psi_A(y)|^2
 +\frac12\int\dd y\,V(x-y)|\psi_B(y)|^2\right]\psi_A(x).
\]
The factors $1/2$ are the squared amplitudes $p_A,p_B$. There is a corresponding equation for $B$. The last term is the important one: the potential experienced by the ball in history $A$ depends on where the ball is in history $B$. Moving the ball in $B$ changes this potential even though the two records never interfere. If an observer in $B$ can control the position of the ball, this dependence gives a mechanism for an Everett phone: the observer can change the motion of the ball in $A$. It results directly from the nonlinear evolution of the full quantum state, rather than from any physical collapse of that state.

To find the force measured by an observer in each history, apply Ehrenfest's theorem to the corresponding normalized packet. Although $U_\Psi$ depends on the state, it acts as a real multiplicative potential at each instant, so the usual commutator gives the force. Let $k_A=\langle\psi_A|\hat k|\psi_A\rangle$ and $k_B=\langle\psi_B|\hat k|\psi_B\rangle$ be the mean momenta of the balls as experienced in the respective histories, where $\hat k=-i\hbar\partial_x$. Then
\[
 \frac{\dd k_A}{\dd t}=-\int\dd x\,|\psi_A(x)|^2\partial_x U_\Psi(x).
\]
The contribution from the density of packet $A$ to its own net force is zero: exchanging the two integration variables changes the sign of $V'(x-y)$ because $V$ is even. The remaining term gives
\[
 \frac{\dd k_A}{\dd t}=-\frac12\int\dd x\,\dd y\,
          |\psi_A(x)|^2|\psi_B(y)|^2 V'(x-y),
 \qquad \frac{\dd k_B}{\dd t}=-\frac{\dd k_A}{\dd t}.
\]
For packets much narrower than the scale over which $V$ varies, this reduces to the familiar equations for two interacting classical objects:
\begin{equation}\label{eq:ballforces}
 \boxed{\quad
 \dot k_A\simeq-\frac12 V'(X_A-X_B),\qquad
 \dot k_B\simeq+\frac12 V'(X_A-X_B).
 \quad}
\end{equation}
With the attractive example above, if $X_A<X_B$, the ball in $A$ accelerates to the right and the ball in $B$ accelerates to the left. An observer in $A$ would see the ball accelerate toward a location where no other ball is present in that history, without restoring interference with $B$. The force is produced by an alternative configuration of the \emph{same} quantum system, not by a second ball in the same spacetime.

The combined momentum $\frac12(k_A+k_B)$ is conserved, but the momentum of either ball can change. The factors of one-half express the contribution of each component to the total canonical momentum, not a change in the mass measured within a history. With unequal squared amplitudes $p_A,p_B$, the force on $A$ is proportional to $p_B$, and that on $B$ to $p_A$. The conserved momentum is then $p_A k_A+p_B k_B$. Thus the total Born-weighted canonical momentum is conserved, but not the momentum of each history separately. Section~\ref{sec:reduction} derives this weighting from the effective symplectic structure. Unless the interaction supplies an additional momentum carrier within a history, an observer there would see an apparent violation of momentum conservation. We use equal squared amplitudes here simply to keep the example transparent.

\subsection{Why gravity makes this interaction problematic}
Restore gravity. In the conventional semiclassical picture the two histories have different gravitational fields, each responding to the position of its own ball. The issue is not the strength of the hypothetical nonlinear force, but the conservation laws required by these gravitational fields.

In weak-field general relativity (GR), the linearized Einstein tensor $\mathcal G^{(1)}_{\mu\nu}$ has identically vanishing divergence, $\partial^\mu\mathcal G^{(1)}_{\mu\nu}\equiv0$ (the linearized Bianchi identity). The Einstein equation therefore requires conservation of the complete stress tensor $T^{\mu\nu}$ sourcing a conventional massless spin-2 field at the order considered. For a localized source with no unaccounted boundary flux this gives $\dd P_{\rm src}^\nu/\dd t=0$, where $P_{\rm src}^\nu=\int\dd^3x\,T^{0\nu}$. Section~\ref{sec:response} derives the corresponding identity for multiple gravitational fields.

In an ordinary two-body interaction, equal and opposite forces are consistent with conservation of the complete gravitational source because both bodies and the interaction contribute to that source. Independently gravitating histories instead have separate sources.

Make two simplifying assumptions in the ball model. First, the nonlinear potential exerts a force but carries no momentum of its own. Second, the momentum that gravity conserves in each history is the ordinary momentum of that history's ball and gravitational field, to the relevant order. The force above changes those momenta without supplying a compensating momentum carrier in the same history. In this leading mechanical description, gravity would instead require
\[
 \dot k_A=\dot k_B=0.
\]
Together with the force equations, this implies $V'(X_A-X_B)=0$ in the narrow-packet limit. Since the ball positions can be independently varied, $V$ must be constant. A constant potential produces no force; with the assumed decay at large separation the constant is zero. Thus the proposed nonlinear force cannot be added to two otherwise conventional, independent gravitational systems.

This example is deliberately simple. In a more general theory the nonlinear interaction might itself carry momentum, or modify the gravitational charges. Gravitational charges are the conserved quantities associated with the gravitational symmetries, here the total energy and momentum combinations measured by the gravitational fields. Ward identities express the constraints imposed by gauge symmetry on the equations or amplitudes. For this reason one cannot infer separate conservation of the bare matter momenta from the spin-2 conservation identity alone. The complete sources must be considered. Later we also consider the weaker requirement of separate conservation of total incoming and outgoing momenta, which allows the charges to take a different form during the interaction.

The potential $V(x-y)$ assumes a spatial identification of points between histories and a common time. A relational interaction instead uses physical clocks and rulers; Sec.~\ref{sec:gauge} explains how this changes the argument.

\subsection{The semiclassical Hamiltonian}\label{sec:reduction}
To generalize the ball example, we need a Hamiltonian description of interacting semiclassical histories. In the semiclassical reduction, the uncoupled action of each history carries its squared amplitude $p_\alpha$. In particular, the generator of a translation of that history is its ordinary momentum multiplied by $p_\alpha$. The following calculation derives these factors from the quantum variational principle. Consider Hamiltonian nonlinear QM, in which a real energy functional $\E[\Psi]$ determines the evolution. The variational action is
\begin{equation}
 S=\int\dd t\left[\frac{i\hbar}{2}(\langle\Psi|\dot\Psi\rangle-\langle\dot\Psi|\Psi\rangle)-\E[\Psi]\right].
\end{equation}
Choose $N$ fixed, mutually orthogonal record sectors labeled by $\alpha$. Within each sector use a normalized semiclassical wave packet $\psi_\alpha(z_\alpha)$. The variables $z_\alpha=(q_\alpha,\pi_\alpha)$ specify its classical matter and gravitational configuration in local canonical coordinates, including all canonical pairs. Let $p_\alpha>0$ be its squared amplitude, with $\sum_\alpha p_\alpha=1$, and $\theta_\alpha$ its overall phase. Write the full state as $\Psi=\sum_\alpha\sqrt{p_\alpha}e^{i\theta_\alpha}\psi_\alpha(z_\alpha)$. Orthogonality makes the term in the action containing the time derivative of the state (the Berry term) separate into a sum\footnote{The unsymmetrized Berry term contains $i\hbar\sum_\alpha\dot p_\alpha/2=0$ by normalization; in the symmetrized action it cancels directly.}:
\begin{equation}
 i\hbar\avg{\Psi|\dot\Psi}=\sum_\alpha p_\alpha i\hbar\avg{\psi_\alpha|\dot\psi_\alpha}
 -\hbar\sum_\alpha p_\alpha\dot\theta_\alpha.
\end{equation}
The phase $\theta_\alpha$ is canonically conjugate to $-\hbar p_\alpha$. Its Euler--Lagrange equation is $\hbar\dot p_\alpha=\partial\E/\partial\theta_\alpha$. Thus, for Hamiltonian evolution, conservation of each weight for all initial data is equivalent to invariance of the energy under independent rephasing. The corresponding Hamiltonian vector field then has the independent phase symmetry used in Sec.~\ref{sec:suppression_intro_anchor}. At fixed squared amplitudes, the symplectic form (which determines the Poisson brackets) is the sum of the symplectic forms associated with the individual wave packets, each multiplied by $p_\alpha$. The Poisson tensor is the inverse of the symplectic form, so each factor $p_\alpha$ becomes $p_\alpha^{-1}$ in the bracket. Let $H_\alpha$ denote the ordinary single-history Hamiltonian, $W$ the nonlinear interaction energy evaluated on this family of states, and $\{f,g\}_\alpha$ the ordinary canonical Poisson bracket of functions $f,g$ with respect to the variables of history $\alpha$ alone. The effective action, Hamiltonian and Poisson bracket in the canonical semiclassical variables are
\begin{align}
 S_{\rm eff}&=\int\dd t\left[\sum_\alpha p_\alpha\int\dd^3x\,\pi_\alpha\dot q_\alpha-H_{\rm eff}\right],\\
 H_{\rm eff}&=\sum_\alpha p_\alpha H_\alpha+W(z_1,\dots,z_N),\\
 \{f,g\}_{\rm eff}&=\sum_\alpha p_\alpha^{-1}\{f,g\}_\alpha.
\end{align}
Here the spatial integral includes a sum over canonical pairs, including those of gravity when appropriate; for particles replace the field kinetic term by $\sum_j\mathbf k_j\cdot\dot{\mathbf X}_j$ (within each history); $W$ includes its coupling constant. These variables are classical coordinates on a family of quantum states, not new quantum degrees of freedom. An observer following the ball in history $\alpha$ measures its mechanical momentum $k_\alpha$. The generator that translates the same packet in the weighted action is $P_\alpha=p_\alpha k_\alpha$. For narrow packets the interaction energy is $W\simeq p_Ap_B V(X_A-X_B)$, apart from self-energies that are independent of the packet centers, so $\dot P_A=-\partial_{X_A}W$ with $P_A=p_Ak_A$, in agreement with Eq.~\eqref{eq:ballforces}.

The variational argument tells us which momentum translates a packet. How does gravity measure that momentum? In the next section we specify which combinations of the canonical momenta source the gravitational fields and enter their conserved charges. A nonlinear theory could change those identifications.

The reduction assumes that the semiclassical packets describe the evolution over the interval of interest. It leaves open whether the full quantum evolution preserves this family of states and whether the effective dynamics respects locality and the usual gravitational gauge symmetries. We study already decohered histories with fixed records and weights.

\section{Massless gravity and momentum conservation}\label{sec:response}
\subsection{Assumptions and notation for the gravitational argument}
In ordinary linear quantum mechanics, persistently decohered histories evolve effectively independently. A nonlinear theory need not have this property. However, if each history has its own conventional gravitational field, an interaction between histories must respect the conservation laws associated with those fields. The massless spin-2 character of gravity makes these laws particularly restrictive. We investigate whether they can provide an independent reason for the dynamical isolation of decohered histories, even when the underlying quantum evolution is not assumed to be linear.

What matter distribution sources each gravitational field? Which combinations of energy and momentum does each field conserve? When can two histories exchange momentum? We list the assumptions used to answer these questions and then specify the additional conditions needed to exclude interactions.
\begin{description}
\item[] \textbf{Massless spin-2 response and charges.}
\item[(G1)] Conventional positive-energy massless spin-2 response with conserved complete sources (all carriers of energy and momentum): each gravitational field requires conservation of its source, as in linearized GR.
\item[(G2)] Gravitational charges are linear combinations of the total four-momenta of the individual histories, with the same coefficients in the regimes compared. Thus gravity measures specified weighted sums of the history momenta. In Proposition~\ref{prop:rank}, these are the asymptotic initial and final states.
\item[(G3)] Matter in two different histories admits a common effective elastic scattering amplitude. Its external momenta carry the translations of the corresponding histories, and its soft-graviton couplings are the same as those of the effective sources below. The usual soft-graviton gauge identity and factorization at a massless spin-2 pole hold. Other exchanges do not cancel that pole at generic scattering kinematics (Proposition~\ref{prop:blocks}).
\item[] \textbf{Hamiltonian decoupling.}
\item[(Ham)] Hamiltonian evolution on a product of history phase spaces (each history has its own canonical variables) with the Poisson brackets in Sec.~\ref{sec:reduction}. The variables form a product domain. Additional assumptions about independent local variations of the fields are stated in Theorem~\ref{thm:local}.
\item[(Tr)] The exact separately conserved spatial momenta generate independent translations throughout the evolution: each history's momentum translates only that history (Theorem~\ref{thm:local}). The domain is invariant under these independent translations for arbitrary spatial displacements.
\item[(Cl)] Spatial clustering across histories: interactions between localized changes die away with separation. Precisely, the part of an interaction that depends on localized changes in both histories tends to zero when one complete history and its variation are translated far away (Sec.~\ref{sec:spatialclustering}).
\item[] \textbf{Scattering factorization.}
\item[(Sc)] The classical scattering map is a symplectomorphism between the complete incoming and outgoing scattering domains in the product phase spaces. Both domains admit the independent spatial translations. The map preserves each asymptotic momentum generator and obeys scattering clustering on the domain in question (Theorem~\ref{thm:scatter}).
\end{description}
The charge constraint uses (G1) and (G2). With the Newtonian response derived below, these assumptions also constrain the deflection of classical packets. The scattering-amplitude argument uses (G1) and (G3). Both arguments concern incoming and outgoing momenta. Whether the conserved charges generate independent translations during an encounter is the separate question addressed by (Tr).

We use $\alpha,\beta,\gamma$ for histories and $a,b$ for gravitational modes, except for a mode explicitly associated with a history in the metric-mixing example. The squared amplitude of history $\alpha$ is $p_\alpha$, the physical mechanical momentum is $k_\alpha$, and the canonical four-momentum is $P_\alpha^\mu$. For the ball, the same weight that appears in its translation generator $P_\alpha=p_\alpha k_\alpha$ multiplies its ordinary stress tensor $T_\alpha$ in the effective source $\tau_\alpha=p_\alpha T_\alpha$. For a whole history, $P_\alpha^\mu$ includes all carriers of energy and momentum. In the gravity sections $C$ is the coupling matrix, $\mathbf c_\alpha$ the column specifying the couplings of history $\alpha$, $\Gamma$ the massless exchange matrix, and $\mathsf G$ the physical Newtonian response. Other symbols are defined locally.

\subsection{Massless spin-2 gravity}
We work in units $c=1$ and expand about flat (Minkowski) spacetime. We assume that each geometry approaches flat spacetime at spatial infinity. To describe interactions between different geometries, we initially assume a fixed identification of spacetime events across histories, so their fields can be expressed using common coordinates. This identification is a physical assumption about the interaction, not merely a coordinate convention. Section~\ref{sec:gauge} considers the alternative of identifying events using physical clocks and rulers. Let $h^a_{\mu\nu}$, $a=1,\ldots,n_g$, denote the massless spin-2 fields that describe the weak gravitational response of the collection of histories. The free action is a sum of Pauli--Fierz actions (the quadratic actions of linearized GR), with a positive-definite matrix $K_{ab}$ multiplying the kinetic terms. Assume that their leading couplings to matter take the conventional stress-tensor form
\begin{equation}
 \mathcal L_{\rm int}=\frac12\sum_{a,\alpha} C_{a\alpha}h^a_{\mu\nu}\tau_\alpha^{\mu\nu}.
 \label{eq:couple}
\end{equation}
For a fixed physical configuration, $\tau_\alpha=p_\alpha T_\alpha$, where $T_\alpha$ is the ordinary stress tensor in history $\alpha$. The constant matrix $C$ specifies the couplings of each mode to each history about the Minkowski background. The same couplings determine both the sourcing of the gravitational fields and their action on matter, so the response is reciprocal. This reciprocity and the positive kinetic matrix are essential to the Gram-matrix representation below; an arbitrary phenomenological response matrix need not admit it.

Two limiting examples make $C$ concrete.

\paragraph{Independent gravity.} There is one gravitational field per history, with
\[
 K=I,\qquad C_{a\alpha}=\frac{\kappa}{\sqrt{p_\alpha}}\delta_{a\alpha},
\]
where $\kappa^2=32\pi G$ and $G$ is Newton's constant. Here $\delta_{a\alpha}$ is one when the field belongs to history $\alpha$ and zero otherwise. The factor $1/\sqrt{p_\alpha}$ is a normalization, not a larger physical Newton constant: the kinetic term of the original field $h_\alpha$ carries $p_\alpha$, so the canonically normalized field is $h_{\alpha,c}=\sqrt{p_\alpha}h_\alpha$. The ordinary interaction $\kappa p_\alpha h_\alpha T_\alpha/2$ then has coefficient $\kappa/\sqrt{p_\alpha}$ when written with $h_{\alpha,c}$ and $\tau_\alpha=p_\alpha T_\alpha$ (tensor contractions understood). Each history feels only its own gravity.  

This change of variables becomes singular when a history's amplitude vanishes. Although the Newtonian acceleration remains finite, a calculation at fixed positive weights cannot establish whether the evolution law is differentiable at zero amplitude. To answer that question we must use variables that remain well defined there.

\paragraph{Gravity sourced by the Born-weighted stress tensor.} At the opposite extreme,
\[
 \mathbf c_\alpha=\mathbf c\qquad\text{for every }\alpha.
\]
Every history couples with the same strength to the same linear combination of gravitational fields. The resulting field is sourced by the Born-weighted sum of the individual stress tensors,
\[
 T_{\rm eff}^{\mu\nu}=\sum_\alpha p_\alpha T_\alpha^{\mu\nu}.
\]
Matter in every history experiences the gravitational field generated by this same source.

We initially allow arbitrary $n_g$. These gravitational modes may be effective degrees of freedom associated with components of the universal wave function rather than additional fundamental particle species. We do not derive the emergence of independent gravitational responses and their associated conservation laws during branching, or assume that each new history requires a new fundamental graviton species. Independent massless gravitational fields for $N$ histories require at least $N$ independent combinations of fields that couple to matter. The assumed coupling structure and usual spin-2 gauge symmetries are stronger conditions than the observation of two tensor polarizations in gravitational waves.

To see physically why the source must be conserved, consider a single field $h_{\mu\nu}$ coupled to a symmetric stress tensor $T^{\mu\nu}$ with strength $\kappa$. For the leading interaction $S_{\rm int}=(\kappa/2)\int\dd^4x\,h_{\mu\nu}T^{\mu\nu}$, the gauge transformation $\delta h_{\mu\nu}=\partial_\mu\xi_\nu+\partial_\nu\xi_\mu$ with arbitrary gauge parameter $\xi_\mu$ changes the coupling, up to a boundary term, by
\[
 \delta S_{\rm int}=-\kappa\int\dd^4x\,\xi_\nu\partial_\mu T^{\mu\nu}.
\]
Gauge invariance for arbitrary compactly supported $\xi_\nu$ requires conservation of the source at this order. Independent spin-2 gauge transformations require separate source conservation identities. This is a constraint on the complete sources, not on bare matter alone.

Equivalently, write the linearized equations as $K_{ab}\mathcal G^{(1)}_{\mu\nu}[h^b]=J_{a\mu\nu}/4$, where $\mathcal G^{(1)}$ is the linearized Einstein tensor, defined by $G_{\mu\nu}[\eta+\kappa h]=\kappa\mathcal G^{(1)}_{\mu\nu}[h]+O(\kappa^2)$, and $J_a$ is the complete source of mode $a$; at leading order $J_a^{\mu\nu}=\sum_\alpha C_{a\alpha}\tau_\alpha^{\mu\nu}$. The linearized Bianchi identity, $\partial^\mu\mathcal G^{(1)}_{\mu\nu}\equiv0$, implies
\begin{equation}
 \partial_\mu J_a^{\mu\nu}=0.
 \label{eq:conservation}
\end{equation}
An arbitrary nonconserved source cannot be added to the linearized Einstein equation. In a nonlinear weak-field expansion, the complete effective source must include the contributions of interactions and of gravity itself. We assume that the resulting conserved charges exist, and include all radiation and other carriers of these charges in the incoming and outgoing data. The existence and form of these charges must be checked in any proposed nonlinear theory. They do not follow from the free-field identity alone.

\subsection{Separate asymptotic momenta}
The physical question is whether conservation of the gravitational charges permits momentum to be transferred from one history to another, even if the total momentum is unchanged. Consider a process with asymptotic initial and final states in which the gravitational charges have their ordinary forms. Let $P_\alpha^\nu$ be the total canonical four-momentum in history $\alpha$. Assume that the conserved charge of gravitational mode $a$ is $\mathcal Q_a^\nu=\sum_\alpha C_{a\alpha}P_\alpha^\nu$ in both regimes. Let $\Delta P_\alpha^\nu$ denote the outgoing minus incoming four-momentum. Integrating Eq.~\eqref{eq:conservation} and accounting for all boundary fluxes gives
\begin{equation}
 C\Delta\mathbf P^\nu=0,
 \qquad \Delta\mathbf P^\nu=(\Delta P_1^\nu,\dots,\Delta P_N^\nu)^T.
 \label{eq:rank}
\end{equation}
For two histories that exchange four-momentum $Q^\nu$, the changes are $Q^\nu$ and $-Q^\nu$. Hence $(C_{a1}-C_{a2})Q^\nu=0$ for every $a$. If the two columns of $C$ differ, the exchange must vanish. For more than two histories, it is possible that several changes cancel in the sum. Distinct columns alone are then not enough. Allowed momentum exchanges are those invisible to every gravitational charge: they lie in the null space of $C$. If the charges determine all history momenta independently, there can be no net exchange.

\begin{proposition}[Gravitational momentum constraint]\label{prop:rank}
Under (G1) and (G2) in the asymptotic initial and final states, the allowed changes in the history momenta lie in $\ker C$. If $C$ has full column rank, every history conserves its total asymptotic momentum separately. If ordinary total momentum is also conserved, it is enough that the matrix obtained by appending the row $(1,\dots,1)$ to $C$ have full column rank.
\end{proposition}
The proposition follows from linear algebra once the gravitational conservation laws have been established. It is exact if the charges and their decomposition are exact. If only the linearized Ward identity holds, it gives a leading-order constraint instead. No quantum scattering matrix for the fundamental nonlinear theory is needed.

For comparison, Weinberg's soft-graviton argument \cite{Weinberg} gives the same type of condition in an ordinary relativistic scattering theory. In this argument one considers adding a graviton of very small momentum $k$ to a scattering process. Its emission gives a leading factor proportional to $\sum_i\sigma_i c_{ai}\ell_i^\mu \ell_i^\nu\epsilon_{\mu\nu}/(\ell_i\cdot k)$ multiplying the amplitude $\mathcal M$. Here $\mathcal M$ is the scattering amplitude without the soft graviton, $\ell_i$ are the four-momenta of the external scattering states, $\sigma_i=+1$ for outgoing and $-1$ for incoming particles, $c_{ai}$ are their graviton couplings, and $\epsilon_{\mu\nu}$ is the graviton polarization tensor. Requiring the unphysical gauge polarizations to decouple gives $\sum_i\sigma_i c_{ai}\ell_i^\nu\mathcal M=0$. We refer to this condition as the soft-graviton gauge identity. It is the scattering-theory counterpart of Eq.~\eqref{eq:rank}. Together with ordinary momentum conservation, it explains why a massless spin-2 field must couple universally to particles that can exchange generic momentum. Proposition~\ref{prop:rank} is the classical charge argument. To classify massless responses by their exchange poles, we will additionally assume that matter in different histories can enter the same elastic scattering process with the usual soft-graviton gauge identity, as specified in (G3).

\subsection{Independent gravitational fields and the coupling matrix}
The rank of $C$ counts the independent linear constraints on changes of the history momenta arising from the gravitational charges. To connect this algebraic condition to physics, consider the long-range gravitational response. The exchange of a massless field produces a pole in momentum space at zero invariant momentum squared. The coefficient of this pole determines the long-range force. Let $\Gamma_{\alpha\beta}$ denote the massless exchange coefficient between histories $\alpha$ and $\beta$, with the common tensor structure and normalization factored out. For the spin-2 couplings above,
\begin{equation}
 \Gamma=C^TK^{-1}C,\qquad \operatorname{rank}\Gamma=\operatorname{rank}C.
 \label{eq:gamma}
\end{equation}
For conserved sources, with the canonical Pauli--Fierz propagator and the factor $1/2$ at each vertex in Eq.~\eqref{eq:couple}, the exchange amplitude contains the following factor (up to the propagator sign and conventional factors of $i$):
\[
 \frac{\Gamma_{\alpha\beta}}{4Q^2}\left(\tau_{\alpha}^{\mu\nu}\tau_{\beta\mu\nu}
 -\frac12\tau_\alpha\tau_\beta\right),
\]
where $\tau_\alpha$ without indices denotes the trace and $Q$ the exchanged four-momentum. The common tensor structure leaves $\Gamma_{\alpha\beta}$ as the coefficient that distinguishes which histories can exchange a massless graviton. The equality of ranks follows because $K$ is positive definite: $\mathbf y^T\Gamma\mathbf y=\|K^{-1/2}C\mathbf y\|^2$ for any real vector $\mathbf y$.

With $\kappa^2=32\pi G$, nonrelativistic sources of physical masses $m_\alpha,m_\beta$ have canonical masses $M_\alpha=p_\alpha m_\alpha$ and $M_\beta=p_\beta m_\beta$. Their canonical exchange potential is $-\Gamma_{\alpha\beta}M_\alpha M_\beta/(32\pi R)$ at separation $R$. Dividing the force by $M_\alpha$ to obtain the acceleration in history $\alpha$ leaves the source factor $p_\beta$. The Newtonian response matrix $\mathsf G$, which specifies the strength of the gravitational acceleration in history $\alpha$ due to an ordinary source in history $\beta$, is therefore
\begin{equation}
 \mathsf G_{\alpha\beta}=\frac{p_\beta}{32\pi}\Gamma_{\alpha\beta}.
\end{equation}
Because every retained squared amplitude is positive, $\mathsf G$ and $C$ have the same rank.

For the independent GR example above, $\mathsf G=GI$. Each history responds only to its own sources. By contrast, if all histories have the same coupling vector $\mathbf c$, then $\Gamma_{\alpha\beta}=\mathbf c^TK^{-1}\mathbf c$ is independent of both indices. Every history experiences the same Newtonian potential, sourced by the Born-weighted mass density
\[
 \bar\rho(\mathbf x)=\sum_\beta p_\beta\rho_\beta(\mathbf x).
\]
The rank of the long-range response thus distinguishes the two cases. Full rank requires at least $N$ independent massless spin-2 field combinations coupled to matter. These describe the effective dynamics of the histories, not necessarily $N$ fundamental particle species.

The Page--Geilker experiment \cite{PageGeilker} found that a macroscopic gravitational field follows the recorded source configuration, rather than the expectation-value average of alternative configurations in the simplest semiclassical Einstein equation. In an Everett interpretation this motivates history-dependent gravitational response. It does not establish full rank at the exact massless pole, which is a stronger, infrared assumption. The full response at finite distances could include additional massive modes. Nor do observations in our history measure the entire response matrix. A gravitational source common to the histories can probe only a collective mode even when the relative modes have quite different dynamics, as discussed in Sec.~\ref{sec:massive}.

\subsection{Gravitational groups and their sources}\label{sec:blocks}
Can the mass distribution in one history contribute to the gravitational field experienced in another? If so, how large can that contribution be? Under conventional scattering assumptions, two histories either couple identically to the massless spin-2 fields or exchange no massless gravitons. There is no intermediate possibility. We give two arguments for this restriction. The first follows the motion of classical packets. The second uses the pole in a scattering amplitude.

\paragraph{Classical packet scattering.} Consider two localized packets in a weak, unbound encounter. Work in a common asymptotic frame and assume (G1), (G2) and the reciprocal Newtonian response of Sec.~\ref{sec:response}. For canonical masses $M_A,M_B$, the spin-2 exchange potential is $V(R)=-a/R$ with $a=\Gamma_{AB}M_AM_B/(32\pi)$. At impact parameter $b>0$ and relative speed $v_{\rm rel}$, integration along the unperturbed straight paths gives the leading transverse impulse from this potential,
\[
 |Q_{\perp}^{\rm grav}|=
 |a|\int_{-\infty}^{\infty}\frac{b\,\dd t}{(b^2+v_{\rm rel}^2t^2)^{3/2}}
 =\frac{2|a|}{b v_{\rm rel}}.
\]
If $\Gamma_{AB}\ne0$ and this impulse is uncancelled, the packets exchange nonzero momentum. Suppose all other carriers, including radiation, take no net momentum or gravitational charge at this order, so the two packets have opposite transfers $Q$ and $-Q$. Equation~\eqref{eq:rank} then gives $(\mathbf c_A-\mathbf c_B)Q^i=0$ for each spatial component $i$. A nonzero transfer therefore requires $\mathbf c_A=\mathbf c_B$. If every pair with nonzero $\Gamma_{AB}$ admits such an encounter, any two coupling vectors are either identical or orthogonal in the kinetic metric. This argument requires a nonzero net impulse. What if another force cancels the Newtonian deflection?

\paragraph{The soft-graviton argument.} The ball packets represent alternatives in a single wave function. Assumption (G3) allows us to treat matter in both histories as external states of a common elastic scattering process. It also identifies the momenta and couplings of those states with the ones in the packet description. A cancellation of static forces can leave a spin-2 pole at other velocities.

Consider one massless mode $a$ with couplings $c_{aA},c_{aB}$. In elastic scattering let the changes in the canonical four-momenta of the two packets be $Q^\nu$ and $-Q^\nu$, and denote the scattering amplitude by $\mathcal M_{AB}$. The ordinary momentum conservation law is satisfied, but the soft-graviton gauge identity requires
\[
 (c_{aA}-c_{aB})Q^\nu\mathcal M_{AB}=0.
\]
A nonzero scattering amplitude at generic nonzero momentum transfer therefore requires $c_{aA}=c_{aB}$. With several massless fields the same condition holds for every field. If the coupling vectors differ, a nonzero massless exchange pole between the histories would contradict this condition. The proposition makes this argument precise.

\begin{proposition}[Massless gravitational sectors]\label{prop:blocks}
Assume (G1) and (G3), with the couplings of (\ref{eq:couple}). In particular, assume no other exchange cancels a spin-2 exchange pole connecting histories at generic scattering kinematics. Then any two histories with distinct coupling vectors $\mathbf c_\alpha,\mathbf c_\beta$ have $\mathbf c_\alpha^TK^{-1}\mathbf c_\beta=0$. The nonzero columns group into sets of identical vectors, orthogonal between sets.
\end{proposition}
\begin{proof}
Consider elastic scattering of matter in histories $\alpha,\beta$, with canonical four-momentum $Q$ transferred from one to the other. A massless spin-2 exchange gives a pole at $Q^2=0$ whose residue is proportional to $\Gamma_{\alpha\beta}$. Writing $\ell_i$ for the external four-momenta specified by (G3), choose the transfer sign so that $\sum_{i\in\alpha}\sigma_i\ell_i^\nu=Q^\nu$ and $\sum_{i\in\beta}\sigma_i\ell_i^\nu=-Q^\nu$. Substituting into the soft-graviton gauge condition gives
\[
 (\mathbf c_\alpha-\mathbf c_\beta)Q^\nu\mathcal M_{\alpha\beta}=0.
\]
If $\mathbf c_\alpha\ne \mathbf c_\beta$, the amplitude must vanish for generic nonzero momentum transfer. It cannot then contain a nonzero spin-2 pole. Hence $\Gamma_{\alpha\beta}=0$. Parallel but unequal nonzero coupling vectors are also excluded: under these assumptions two histories cannot share the same massless gravitational field with different coupling strengths. Equality of the columns defines the groups, and positivity of $K$ ensures that the norm of each nonzero column is positive.
\end{proof}
This classification assumes conventional scattering amplitudes with factorizing massless spin-2 poles; it does not follow from the classical charge constraint alone and need not apply to an arbitrary nonlocal nonlinear evolution law. Only massless exchange can produce a pole at $Q^2=0$; massive exchange cannot cancel it. For conventional massless exchanges the no-cancellation assumption is also natural. For massive scalar particles, the spin-2 exchange residue includes a term quadratic in the inner product of their momenta. Standard scalar and vector exchange residues have different momentum dependence and cannot cancel that term for all kinematics. A cancellation of the static force alone is not sufficient.

\paragraph{Gravitational groups and their momenta.} Place all histories with the same nonzero coupling vector in one group. Ordering the histories by group gives
\begin{equation}\label{eq:blockform}
 \Gamma=\bigoplus_j \gamma_j\mathbf 1_{n_j}\mathbf 1_{n_j}^{T},
 \qquad \gamma_j>0,
\end{equation}
where $\mathbf 1_{n_j}$ is the vector of ones in a group of $n_j$ histories. Histories with zero coupling can be set aside. Each gravitational group $\mathcal B_j$ has its own massless gravitational field. Its source is proportional to
\[
 T_j^{\mu\nu}=\sum_{\alpha\in\mathcal B_j}p_\alpha T_\alpha^{\mu\nu}.
\]
Every history in the group experiences the field generated by this source. Matter in histories outside the group makes no contribution to that field. The simplest possibilities are a single group containing all histories and a separate group for each history.

For nonzero coupling vectors, their normalized inner product in the kinetic metric is either zero or one:
\[
 \frac{\Gamma_{\alpha\beta}}{\sqrt{\Gamma_{\alpha\alpha}\Gamma_{\beta\beta}}}\in\{0,1\}.
\]
For example, for two histories with equal diagonal couplings, compare the following candidate forms of the dimensionless Gram matrix $\Gamma/\Gamma_{AA}$:
\[
 \begin{pmatrix}1&0\\0&1\end{pmatrix},\qquad
 \begin{pmatrix}1&1\\1&1\end{pmatrix},\qquad
 \begin{pmatrix}1&0.01\\0.01&1\end{pmatrix}.
\]
The first describes independent massless gravitational fields. In the second, both histories experience a single field sourced by the Born-weighted sum of their stress tensors. The third, which would describe a small admixture of the other history's massless gravity, is excluded by Proposition~\ref{prop:blocks}. Under these assumptions partial sharing of massless gravity is forbidden, not merely constrained to be small. Full rank requires a diagonal response. Different diagonal Newton constants are not excluded by this test. The rank is the number of distinct nonzero coupling groups. This result agrees with the independent massless sectors of the two-derivative multigraviton theorem \cite{BDGH} discussed in Appendix~\ref{sec:spin2}, but does not restrict the derivative order of the underlying scattering interaction.

Combining Proposition~\ref{prop:blocks} with the charge constraint \eqref{eq:rank} (which uses G2) gives separate group charges. If $\mathcal B_j$ denotes one of the groups, orthogonality of its coupling vector to all the others implies
\[
 \sum_{\alpha\in \mathcal B_j}\Delta P_\alpha^\nu=0.
\]
The total four-momentum in each group is conserved separately between incoming and outgoing states. Exchange within a group is not excluded. When each group contains one history this reduces to Proposition~\ref{prop:rank}: conservation of energy and momentum only in the universal wave function as a whole is not sufficient. This is the central gravitational obstacle to interactions between independently gravitating histories. In the next section the translation argument applies to the separate groups whenever their conserved charges generate independent translations. The Hamiltonian decoupling theorem (Theorem~\ref{thm:local}) needs independent translations and locality or clustering, but not the extra scattering hypotheses of Proposition~\ref{prop:blocks}.

\subsection{Kaplan--Rajendran metric mixing}
As an illustration, consider the metric mixing discussed by KR \cite[Sec.~III C 3, p.~055002-11]{KR}. In their prescription, the metric experienced by matter contains a contribution from the expectation value of the metric. In the semiclassical description this takes the schematic form
\begin{equation}
 \widetilde g_\alpha=\frac{g_\alpha+\epsilon\sum_\beta p_\beta g_\beta}{1+\epsilon},
\end{equation}
where $\epsilon$ measures the admixture of the other histories. The question is whether this prescription can be implemented by conventional massless spin-2 fields with the coupling vectors required by Proposition~\ref{prop:blocks}. Consider a particular completion: keep the independent canonical graviton kinetic terms and couple each scalar matter field minimally to $\widetilde g_\alpha$. We call this the minimal completion only in this sense. Label the graviton basis in this example by the corresponding histories, so that $p_a$ denotes the squared amplitude of the history associated with mode $a$. Write $\eta$ for the Minkowski metric (with components $\eta_{\mu\nu}$). Expand $g_\alpha=\eta+\kappa h_\alpha$ and use the canonical variables $h_{\alpha,c}=\sqrt{p_\alpha}h_\alpha$, as in Appendix~\ref{sec:spin2}. The metric perturbation is then
\[
 \widetilde g_\alpha=\eta+\frac{\kappa}{1+\epsilon}\left(
 \frac{h_{\alpha,c}}{\sqrt{p_\alpha}}+\epsilon\sum_\beta\sqrt{p_\beta}h_{\beta,c}\right).
\]
Reading off the coefficient of canonical mode $a$ in the coupling to the weighted matter source $\tau_\alpha$ gives the matrix in Eq.~\eqref{eq:couple}:
\begin{equation}
 C_{a\alpha}=\frac{\kappa}{1+\epsilon}
 \left(\frac{\delta_{a\alpha}}{\sqrt{p_\alpha}}+\epsilon\sqrt{p_a}\right).
\end{equation}
For distinct histories $\alpha,\beta$, the inner product of the corresponding columns is
\begin{equation}
 (C^TC)_{\alpha\beta}=\kappa^2\frac{2\epsilon+\epsilon^2}{(1+\epsilon)^2}.
\end{equation}
\paragraph{Consistency of the massless gravitational response.} Define $n_\alpha=\sqrt{p_\alpha}$, so $\mathbf n^T\mathbf n=1$, and write
\[
 \mathsf A_\epsilon=\frac{I+\epsilon\mathbf n\mathbf n^T}{1+\epsilon},\qquad
 C=\kappa\mathsf A_\epsilon\operatorname{diag}(p_\alpha^{-1/2}).
\]
The mixing matrix $\mathsf A_\epsilon$ has eigenvalue one along the collective direction $\mathbf n$ and eigenvalue $1/(1+\epsilon)$ along the relative directions orthogonal to $\mathbf n$. The mixing matrix is invertible for every finite $\epsilon\ne-1$ (the prescription is undefined at $-1$). Since the squared amplitudes are positive, the columns of $C$ are linearly independent as well. The columns cannot be identical, so Proposition~\ref{prop:blocks} requires them to be orthogonal. The off-diagonal inner product above then leaves only $\epsilon=0$ or $-2$ in the massless exchange test for this minimal completion. The same orthogonality condition follows in the conventional scalar-matter setting of Boulanger, Damour, Gualtieri and Henneaux (BDGH) \cite{BDGH}; see Appendix~\ref{sec:spin2}.

\paragraph{Exceptional value and alternative kinetic terms.} At $\epsilon=-2$, $\mathsf A_{-2}=2\mathbf n\mathbf n^T-I$ is an orthogonal reflection, so a rotation of the free graviton fields removes the mixing from the linear matter couplings. Equivalence of the full nonlinear theory under that rotation would require transforming the graviton self-interaction vertices and matter couplings together. More generally, choosing $K=\mathsf A_\epsilon^T\mathsf A_\epsilon$ gives $C^TK^{-1}C=\kappa^2\operatorname{diag}(p_\alpha^{-1})$: the mixed response disappears. Independent copies of GR and matter written in the $\widetilde g$ variables realize this possibility without any genuine interhistory interaction. A literal sum of metrics is not covariant under the original independent nonlinear diffeomorphisms. The linear test concerns only the specified minimal completion and does not establish the constraint algebra of the actual KR theory.

KR's later proposal based on unimodular gravity \cite{KR2} changes the role of the gravitational constraints. In particular, different choices of lapse and shift (the variables determining how spatial slices are advanced in time) need not describe equivalent physics. Our results identify aspects of ordinary gravity that a nonlinear theory must modify or circumvent. They do not demonstrate that the KR proposals are internally inconsistent.

\subsection{Common and relative gravitational modes: observational tests}\label{sec:massive}
A simple example illustrates why finite-distance measurements do not establish whether the exact massless gravitational responses of different histories are independent. The collective gravitational mode is sourced by the Born-weighted average of the mass distributions across histories. Relative modes are sourced by departures of the individual mass distributions from this average. Suppose there are two histories of equal squared amplitude with a massless collective mode and a massive relative mode. The matrix determining the potential per unit test mass at separation $R$ is
\[
 \mathsf G_{\rm pot}(R)=G(\mathcal P_++e^{-\mu R}\mathcal P_-),
\]
where $\mu$ is the inverse range of the massive mode and $\mathcal P_\pm$ project onto the collective and relative vectors $(1,\pm1)/\sqrt2$. For distances $R\ll \mu^{-1}$, the response approaches $GI$. At large distances the massive contribution decays, leaving a rank-one massless response. The potential per unit test mass from a physical source mass $m_\beta$ is $-m_\beta(\mathsf G_{\rm pot})_{\alpha\beta}/R$. Differentiating it gives the acceleration response (multiplying the usual inverse-square factor),
\[
 \mathsf G_{\rm force}(R)=G\big[\mathcal P_++(1+\mu R)e^{-\mu R}\mathcal P_-\big].
\]
The acceleration response has the same short- and long-distance limits as the potential coefficients. This example is not a complete relativistic massive-gravity model. A consistent theory must also account for the additional polarizations and the different tensor structure of massive spin-2 exchange.

\paragraph{Which modes does an experiment probe?} The response matrix alone does not specify the observed gravitational field; the distribution of the source across histories is also needed. For equal weights,
\[
 \mathcal P_+=\frac12\begin{pmatrix}1&1\\1&1\end{pmatrix},\qquad
 \mathcal P_-=\frac12\begin{pmatrix}1&-1\\-1&1\end{pmatrix}.
\]
A mass $M$ in history $A$ alone has source vector $(M,0)^T$ and excites both modes. By contrast, a mass $M$ at the same position in both histories has source vector $M\mathbf 1$, where $\mathbf 1=(1,1)^T$. Since $\mathcal P_+\mathbf 1=\mathbf 1$ and $\mathcal P_-\mathbf 1=0$, it excites only the massless mode. The acceleration due to this common source is $GM/R^2$ in either history for any $\mu$.

More generally, for histories with positive weights summing to one, consider the illustrative static model with one collective mode and degenerate relative modes of inverse range $\mu$. Define the weighted mean source and the relative density by
\[
 \bar\rho(\mathbf x)=\sum_\beta p_\beta\rho_\beta(\mathbf x),\qquad
 \delta\rho_\alpha(\mathbf x)=\rho_\alpha(\mathbf x)-\bar\rho(\mathbf x).
\]
Here $\rho_\alpha$ is the mass density measured within a history, not its Born-weighted density. The potential in history $\alpha$ is
\begin{equation}\label{eq:relativepot}
 \Phi_\alpha(\mathbf x)=-G\int\dd^3y\,\frac{\bar\rho(\mathbf y)+e^{-\mu R}\delta\rho_\alpha(\mathbf y)}{R},\qquad R=|\mathbf x-\mathbf y|.
\end{equation}
The projector $\mathbf 1\mathbf p^T$ extracts the Born-weighted mean density, while $I-\mathbf 1\mathbf p^T$ extracts the deviation from this mean in each history, where $\mathbf p$ is the vector of squared amplitudes. These are orthogonal projectors in the inner product weighted by $p_\alpha$. At separations small compared with the range, the sum in the numerator approaches $\rho_\alpha$. At large separations the response to the relative density is attenuated, leaving the weighted average. A common density excites no relative response at any separation. In a relativistic extension with the same mode decomposition, identical complete stress tensors in all histories likewise excite only the collective mode.

\paragraph{Relativistic response and the interpretation of Cassini.} A massive relative mode can reproduce the Newtonian force associated with a particular source over a finite range without reproducing its relativistic effects. For conserved sources $T,T'$, the massless exchange numerator is proportional to $T_{\mu\nu}T'^{\mu\nu}-TT'/2$, where $T$ without indices denotes the trace. The linear massive Fierz--Pauli numerator is instead $T_{\mu\nu}T'^{\mu\nu}-TT'/3$ \cite{deRham}. For nonrelativistic sources the respective coefficients are $1/2$ and $2/3$; for a photon the trace is zero. Thus a massive mode normalized to the same Newtonian force as a massless mode gives only $3/4$ of the GR light deflection. This is the van Dam--Veltman--Zakharov discontinuity \cite{vDV,Zakharov}.

Suppose the massless and massive contributions arise from co-located sources and both produce attractive inverse-square forces over the experimental distances, with the massive contribution unscreened and long ranged. Let $f_m$ denote the fraction of that field supplied by the massive contribution. At fixed dynamical mass, the deflection relative to GR is $(1-f_m)+3f_m/4$. The post-Newtonian spatial-curvature parameter for this source obeys $\theta/\theta_{\rm GR}=(1+\gamma_{\rm PPN})/2$, giving
\begin{equation}\label{eq:ppn}
 \frac{\theta}{\theta_{\rm GR}}=1-\frac{f_m}{4},
 \qquad \gamma_{\rm PPN}=1-\frac{f_m}{2}.
\end{equation}
For a source confined to one of two equal-weight histories, $f_m=1/2$ in this regime, so $\gamma_{\rm PPN}=3/4$. More generally, if a source of mass $M$ at a fixed position is present in histories in a set $\mathcal S$ of total squared amplitude $p_{\mathcal S}$ and absent in the others, the collective density contains $p_{\mathcal S}M$ and the relative density contains $(1-p_{\mathcal S})M$ in a history containing the source. In the same long-range regime, $f_m=1-p_{\mathcal S}$ and $\gamma_{\rm PPN}=(1+p_{\mathcal S})/2$ for that source. The relevant weight is that of the entire set of histories sharing the source, not the weight of an individual observer's history.

Cassini measured $\gamma_{\rm PPN}-1=(2.1\pm2.3)\times10^{-5}$ for the solar field \cite{Cassini}. In the unscreened long-range model above this implies $f_m\lesssim5\times10^{-5}$ using the lower edge of the two-sided $2\sigma$ interval. If the solar source is present in histories of total weight $p_{\mathcal S}$ and absent in the others, the constraint becomes $1-p_{\mathcal S}\lesssim5\times10^{-5}$. A Sun common to all coupled histories has $p_{\mathcal S}=1$ and excites no relative mode, so Cassini places no constraint on the relative response in this case. Interpreting the measurement requires a model of how the solar stress tensor is distributed across the coupled histories; observing the Sun in our history does not determine that distribution.

For more general source distributions, the collective and relative fields can have different spatial profiles and can reinforce or oppose one another. The simple parametrization by $f_m$ need not apply. Nonlinear screening, such as Vainshtein screening \cite{Vainshtein,deRham}, or a finite range comparable to the experimental scale can also change Eq.~\eqref{eq:ppn}.

\paragraph{Tests of relative gravity.} The Page--Geilker experiment is relevant in a different way: the source configuration is determined by a quantum measurement, so the source differs between the recorded histories. Within the toy model, subtracting the potentials of the two equal-weight histories gives
\[
 \Phi_A(\mathbf x)-\Phi_B(\mathbf x)=-G\int\dd^3y\,
 \frac{e^{-\mu R}}{R}\big[\rho_A(\mathbf y)-\rho_B(\mathbf y)\big].
\]
The collective contribution cancels. The force due to the relative mode of a point source contains the attenuation factor $(1+\mu R)e^{-\mu R}$. Agreement with the Newtonian field of the recorded configuration thus tests the relative response at laboratory distances. A quantitative constraint requires the source geometry, weights and experimental uncertainties; it does not by itself establish a massless relative mode.

Cosmological structure may offer a much larger-scale test. If primordial quantum fluctuations generate distinct realizations of structure in different histories, and their weighted mean density is nearly homogeneous on the scales of interest, the gravitational field of an overdensity can be dominated by relative modes. A finite range can then suppress gravitational clustering; an unscreened massive spin-2 response can also modify the relation between gravitational lensing and dynamical mass. These observations motivate further investigation rather than a numerical cosmological bound: Eq.~\eqref{eq:relativepot} is a static weak-field model, and its extension to cosmological perturbations, including the evolution of the background and the distribution of sources across histories, requires a consistent relativistic completion.

Agreement with GR does not by itself establish that different histories gravitate independently. Matter distributions common to all histories test only the collective mode in this model. To test the relative modes, one needs matter distributions that differ between histories. Massive relative modes remain a possibility, although their consistency with relativistic gravity and nonlinear quantum evolution remains to be established.

\section{Momentum conservation and dynamical independence}\label{sec:translation}
The gravitational charge argument constrains the net exchange of momentum between histories. An interaction can nevertheless transfer momentum temporarily and return it before the outgoing state is measured. Nor must every signal carry net mechanical momentum. Stronger restrictions arise when separate momentum conservation holds throughout the evolution and the conserved momenta generate independent spatial translations.

Return to the ball model of Sec.~\ref{sec:ball}. Suppose each ball carries an internal two-state system and the effective interaction energy depends on their internal states and relative positions:
\[
 W=j(X_A-X_B)\sigma_A \sigma_B,
\]
where $\sigma_A,\sigma_B$ describe the internal states (for instance, spin expectation values) and $j$ tends to zero at large separation. The interaction can influence an internal state even at a separation where the force happens to vanish. But for independently variable ball positions it also produces a change of canonical momentum $\dot P_A=-j'(X_A-X_B)\sigma_A \sigma_B$, with $\dot P_B=-\dot P_A$. Separate momentum conservation for arbitrary configurations would require $j'=0$. Spatial decay then requires $j=0$.

The symmetry argument can be understood without reference to gravity. For two localized systems with interaction $W(\mathbf X_A-\mathbf X_B)$, a common translation leaves the separation unchanged and implies conservation of total momentum. If the two momenta are separately conserved and generate independent translations, shifting either history alone must leave the interaction unchanged. This relative translation does not mean that the histories occupy different locations in an external physical space. It means shifting all systems in one history while holding the other fixed, using the identification of spatial points assumed by the interaction. Invariance then requires
\[
 W(\mathbf X_A-\mathbf X_B)=W(\mathbf X_A+\mathbf a-\mathbf X_B)
\]
for arbitrary $\mathbf a$. Thus the interaction is independent of separation. If it vanishes at large separation, it vanishes everywhere.

The following results extend this argument to coordinate-local field interactions (Theorem~\ref{thm:local}) and to interactions satisfying spatial clustering (Sec.~\ref{sec:spatialclustering}).

\subsection{Independent translations and local interactions}
Use the product of the history phase spaces described in Sec.~\ref{sec:reduction}. Let $P_{\alpha i}$ be the $i$th component of momentum in history $\alpha$, including the factor of $p_\alpha$ required by the weighted Poisson bracket. For a canonical field pair, our translation sign convention gives $P_{\alpha i}=-p_\alpha\int\dd^3x\,\pi_\alpha\partial_i q_\alpha$ (sum over pairs when necessary). The factor of $p_\alpha$ cancels the inverse factor in the effective bracket. Its action on any canonical field $q_\beta$ is
\begin{equation}
 \{q_\beta(\mathbf x),P_{\alpha i}\}_{\rm eff}
 =-\delta_{\alpha\beta}\partial_i q_\beta(\mathbf x).
\end{equation}
A translation by $\mathbf a$ takes $q_\alpha(\mathbf x)$ to $q_\alpha(\mathbf x-\mathbf a)$. The center of a localized packet moves from $\mathbf X$ to $\mathbf X+\mathbf a$, in agreement with the particle convention of Sec.~\ref{sec:reduction}. Let $H$ denote the complete semiclassical Hamiltonian, including interactions. Suppose these generators are conserved by $H$, so that $\{P_{\alpha i},H\}_{\rm eff}=0$. This is stronger than the separate conservation of incoming and outgoing momenta in Proposition~\ref{prop:rank}. We are assuming here that the exact conserved momenta generate independent translations even during the interaction. It follows that the Hamiltonian is invariant under the finite independent translations $T_\alpha(\mathbf a)$ by a vector $\mathbf a$.

The following theorem extends the argument to coordinate-local field interactions, including spatial derivatives. As in Sec.~\ref{sec:reduction}, $z_\alpha$ denotes all canonical fields of history $\alpha$, including configuration and momentum fields; functional derivatives are understood componentwise.

\begin{theorem}[Independent translations and locality]\label{thm:local}
Assume (Ham) and (Tr). Let $H$ be a twice differentiable Hamiltonian for fields on $\mathbb R^3$. Assume that the domain is the product of connected configuration domains invariant under arbitrary independent spatial translations, so each history can be varied and translated independently of the others. At fixed boundary data, the allowed compactly supported variations must span the tangent directions of the domain. Assume also that the Hamiltonian is coordinate-local: it is an integral of a density depending on the fields and finitely many of their derivatives at the same spatial point in each history. Then all mixed history functional derivatives vanish. The Hamiltonian separates into a sum of functionals of individual histories, up to constants and boundary terms.
\end{theorem}
\begin{proof}
For two distinct histories $\alpha,\beta$, consider the mixed second functional derivative of the Hamiltonian
\[
 R_{\alpha\beta}(\mathbf x,\mathbf y)=
 \frac{\delta^2 H}{\delta z_\alpha(\mathbf x)\delta z_\beta(\mathbf y)}.
\]
This mixed derivative tells us whether changing the fields near $\mathbf y$ in history $\beta$ affects the equations of motion near $\mathbf x$ in history $\alpha$. Locality requires it to vanish away from the set of coincident spatial points $\mathbf x=\mathbf y$. Derivatives of delta functions, which arise from derivative interactions, are also supported on this diagonal.

With $(T_{\mathbf a}z_\beta)(\mathbf y)=z_\beta(\mathbf y-\mathbf a)$, independent translation invariance implies
\[
 R_{\alpha\beta}[T_\beta(\mathbf a)z](\mathbf x,\mathbf y)
 =R_{\alpha\beta}[z](\mathbf x,\mathbf y-\mathbf a).
\]
Thus translation moves the support of the kernel in one argument while leaving the other fixed. If the kernel had nonzero support on the diagonal, an independent translation would move that support off the diagonal. This contradicts locality at the translated configuration. The kernel must therefore vanish. Integrating the vanishing mixed derivatives along paths in the product domain gives the stated separation of $H$.
\end{proof}
The proof works for any finite derivative order. The ability to vary the configurations independently in localized regions is an explicit assumption. In gravity, the constraints can require a localized matter variation to be accompanied by a change of the gravitational field extending to large distances (gravitational dressing). A Hamiltonian expressed entirely in physical variables need not be coordinate-local. The theorem therefore does not assert that GR has strictly local gauge-invariant observables.

\subsection{Independent translations and spatial clustering}\label{sec:spatialclustering}
Within a single spacetime we can separate two laboratories by moving one of them farther away. What does separation mean when the laboratories belong to different histories? Translating an entire history leaves all distances measured within it unchanged. To compare positions across histories we need a physical identification of points. We first consider interactions that weaken with distance under this identification. Section~\ref{sec:gauge} considers what happens when each laboratory supplies its own clocks and rulers.

Clustering allows an interaction to extend beyond a single point. Let $\delta z_1,\delta z_2$ be localized variations of the fields in histories 1 and 2. The mixed finite difference measures the energy change attributable jointly to both variations. Define it by
\begin{equation}\label{eq:mixeddifference}
\begin{aligned}
 D_{\delta z_1,\delta z_2}H(z_1,z_2)={}&H(z_1+\delta z_1,z_2+\delta z_2)-H(z_1+\delta z_1,z_2)\\
 &-H(z_1,z_2+\delta z_2)+H(z_1,z_2).
\end{aligned}
\end{equation}
Independent translations leave it unchanged if we translate the entire second configuration along with its variation $\delta z_2$. Assumption (Cl) is precisely
\begin{equation}\label{eq:clustering}
 \lim_{|\mathbf a|\to\infty}D_{\delta z_1,T_{\mathbf a}\delta z_2}H(z_1,T_{\mathbf a}z_2)=0.
\end{equation}
The translation moves the entire second history, including its reference apparatus. For example, take a ball and a material reference body, such as the Earth, in each history. Translating the ball and the Earth together leaves their relative position unchanged. An interaction between the two ball--Earth separations can therefore remain unchanged even when one history is translated arbitrarily far from the other. Such an interaction violates the clustering assumption in Eq.~\eqref{eq:clustering}. Clustering here is a physical assumption about localized variations in different histories. Since the difference is unchanged by the translation, it must have been zero initially: $D_{\delta z_1,\delta z_2}H=0$. On a product domain generated by these variations, the Hamiltonian separates. If the phase space contains additional global or boundary labels, the local field dependence separates at fixed values of these labels, but the Hamiltonian may still couple the histories through the labels themselves. No expansion in derivatives is needed.

Throughout this argument the weights $\mathbf p=(p_1,\ldots,p_N)$ are fixed. Even a separated Hamiltonian can have single-group terms $H_j(z_j;\mathbf p)$ whose coefficients depend on those weights.

For example, suppose local observables or source densities $O_1(\mathbf x),O_2(\mathbf y)$ in different histories interact through a spatial kernel $\mathcal K$ that depends on their separation. Consider
\begin{equation}
 W=\int\dd^3x\,\dd^3y\,\mathcal K(\mathbf x-\mathbf y)O_1(\mathbf x)O_2(\mathbf y).
\end{equation}
The kernel $\mathcal K$ specifies how strongly two points interact as a function of their separation. If the test sources $O_1,O_2$ can be independently varied, independent translation invariance requires $\mathcal K$ to be constant. Clustering requires this constant to vanish. Without clustering, a product of the two spatial integrals is allowed. Such a global interaction is a genuine exception to the decoupling result. For example, let $\E_1,\E_2$ be the Born-weighted energies of two autonomous histories, with $\E_\alpha=p_\alpha E_\alpha$. The Hamiltonian $H=\E_1+\E_2+\lambda\E_1\E_2$ preserves the independent momenta but changes the rate of evolution of each history by a factor depending on the other history's energy. Whether this time rescaling is observable depends on the physical clock convention.

The same reasoning applies to evolution laws that do not have a Hamiltonian. Let $U_{1,t}(z_1,z_2)$ describe the state of history 1 at time $t$, starting from configurations $z_1,z_2$. Independent translation covariance means, in particular, that $U_{1,t}(z_1,T_{\mathbf a}z_2)=U_{1,t}(z_1,z_2)$. Now consider the effect of a localized change in $z_2$ on a fixed local observable in history 1. Translating the entire second configuration together with the change leaves this effect unchanged. If the effect tends to zero as the change is translated far away, it must be zero at the original position as well. This version of the argument assumes independent translation covariance of the evolution itself. It requires neither a Hamiltonian nor any particular propagation speed.

\subsection{Separate momentum conservation in scattering}
So far we have assumed that the conserved momentum generates independent translations at every time. In a nonlinear theory of gravity the exact charge might instead be $P_\alpha+\lambda \mathcal D_\alpha$, where $\mathcal D_\alpha$ is an interaction-dependent correction that vanishes in the asymptotic initial and final states but changes how the charge acts on the fields during the interaction. Separate conservation of this modified charge need not imply separate conservation of $P_\alpha$ during the interaction. We can nevertheless obtain a weaker result concerning the initial and final scattering data. Even if histories interact temporarily, independent translation symmetry and scattering clustering prevent the outgoing data of one history from depending on the incoming configuration of another.

\begin{theorem}[Classical scattering factorization]\label{thm:scatter}
Assume (Sc). The classical scattering map $S$ is a symplectomorphism (an invertible smooth map with smooth inverse preserving the symplectic form) between the complete incoming and outgoing scattering domains in the product phase spaces. The domains are invariant under independent spatial translations, and $S$ preserves each canonical asymptotic momentum $P_\alpha$. Assume the following clustering property for every incoming configuration in the domain. Translate any one incoming history arbitrarily far away, holding all others fixed. The outgoing data of the remaining histories must approach their values with the translated history absent from the interaction. Then $S$ factorizes on that domain into the independent history scattering maps.
\end{theorem}
\begin{proof}
Since $S$ is a symplectomorphism and $P_\alpha^{\rm out}\circ S=P_\alpha^{\rm in}$, its derivative sends the incoming Hamiltonian vector field $X_{P_\alpha^{\rm in}}$ to $X_{P_\alpha^{\rm out}}\circ S$. Indeed, preservation of the symplectic form gives the defining Hamiltonian identity against every outgoing tangent vector, since each is the image of an incoming tangent vector. Integrating these translation fields gives
\[
 S\circ T_\alpha^{\rm in}(\mathbf a)=T_\alpha^{\rm out}(\mathbf a)\circ S.
\]
In particular, the outgoing data in history 1 are unchanged when only the incoming data in history 2 are translated. Choose a sequence of large relative translations for which scattering clustering holds. The outgoing data of history 1 approach the result obtained without the other history's interaction. Translation invariance then gives this same result for the original incoming data. For any chosen output, translate each of the other incoming histories in turn. The output is independent of each of them, which proves factorization on the product domain.
\end{proof}

It also suffices to prove the factorization on a dense set of localized data if both the full and the independent scattering maps extend continuously to the domain in question.
The scattering theorem excludes signals that change the final scattering data of another history, even if momentum is exchanged temporarily. It does not exclude transient effects that leave the outgoing data unchanged. An analogous result for independent time translations requires separate asymptotic energy generators and temporal clustering.

Application to gravity requires scattering phase spaces and clustering conditions that account for long-range fields, soft radiation and boundary charges. Histories formed by measurement need not possess independent incoming regimes, making the Hamiltonian decoupling result more directly relevant in that setting. The results based on gravitational boundary charges and scattering require suitable asymptotically flat or weak-field regimes; local gauge identities have broader scope.

\subsection{Interhistory interactions and the gravitational constraints}\label{sec:boundary}
Gravitational energy and momentum can also be defined by boundary charges on a spatial slice, without invoking scattering. In asymptotically flat GR the Hamiltonian for a time translation at spatial infinity is the Arnowitt--Deser--Misner (ADM) energy, a surface integral of the gravitational data, plus bulk terms proportional to the constraints \cite{ReggeTeitelboim}:
\begin{equation}
 H[N,N^i]=E_{\partial\Sigma}[N,N^i]+\int_\Sigma\dd^3x\,(N\mathcal H+N^i\mathcal H_i).
\end{equation}
Here $\Sigma$ is the spatial slice with boundary at infinity $\partial\Sigma$, and $N,N^i$ are the lapse and shift, which specify how the spatial slice is advanced, and $\mathcal H,\mathcal H_i$ are the Hamiltonian and momentum constraints. The boundary term $E_{\partial\Sigma}[N,N^i]$ is the ADM energy for lapse approaching unity and shift vanishing at spatial infinity. The constraint surface is the set of data satisfying $\mathcal H=\mathcal H_i=0$. The reduced phase space is the space of physical data obtained by imposing these constraints and identifying configurations related by gauge transformations. The bulk terms vanish on the constraint surface. Boundary charges can be defined on a spatial slice, without assuming incoming or outgoing scattering regimes.

\paragraph{Independent boundary Hamiltonians.} Suppose each history has its own reduced phase space, with symplectic form $\Omega_\alpha$ and ADM energy $E_\alpha(z_\alpha)$ depending only on its own physical data. If the full reduced phase space is their product with symplectic form $\sum_\alpha p_\alpha\Omega_\alpha$ and physical Hamiltonian $H_{\rm phys}=\sum_\alpha p_\alpha E_\alpha(z_\alpha)$, then $\dot z_\alpha=\{z_\alpha,E_\alpha\}_\alpha$. Decoupling is immediate. A genuine interaction must therefore change this physical Hamiltonian or the underlying reduced phase space. Whether the modified gravitational constraints remain first class (their Poisson brackets close on the constraints), and allow such an interaction with consistent gauge symmetry, is a separate question.

\section{Gauge invariance and relational interactions}\label{sec:gauge}
The Hamiltonian decoupling theorem used independent spatial translations. Ordinary gravity also has a larger gauge symmetry. If two histories have independent spacetime geometries, their coordinate labels can be changed independently. There is no preferred identification of events in the two geometries. For scalar fields $\phi_1,\phi_2$ in metrics $g_1,g_2$, an interaction such as $S_{\rm int}=-\lambda p_1p_2\int\dd^4x\sqrt{-g_1(x)}\,\phi_1(x)\phi_2(x)$ couples events with the same coordinate labels. An independent change of coordinates in history 2 changes which events are coupled, even though it changes nothing physical within that history. The interaction introduces an identification not supplied by the original independent gravitational theories.

More generally, let $q_1,q_2$ stand for all fields in the two histories, with $j^kq$ denoting those fields and their derivatives up to order $k$. A coordinate-local interaction action $S_{\rm int}=\int\dd^4x\,\mathcal L(j^kq_1(x),j^kq_2(x))$ has mixed functional derivatives supported only at coincident events $x=y$. An independent coordinate transformation moves this support in just one argument. As in Theorem~\ref{thm:local}, the mixed derivatives must vanish if independent variations and diffeomorphisms are allowed. The same support argument works for covariant equations of motion. One can instead identify events using physical clocks and rulers. Coordinate locality and relational locality are not equivalent.

The obstruction can also be seen directly in the Einstein equations. Take two Einstein--scalar systems with the single-history actions
\[
 S_\alpha=\int\dd^4x\sqrt{-g_\alpha}\left[\frac{R_\alpha}{16\pi G}
 -\frac12g_\alpha^{\mu\nu}\partial_\mu\phi_\alpha\partial_\nu\phi_\alpha
 -V_\alpha(\phi_\alpha)\right],\qquad \alpha=1,2.
\]
Here $R_\alpha$ is the Ricci scalar and $V_\alpha$ is the scalar potential. For illustration, choose a coordinate-local interaction with the volume element of the first metric. This asymmetric choice suffices to exhibit the obstruction to independent gravitational gauge invariance. Take the total action to be
\[
 S=p_1 S_1+p_2 S_2-\lambda p_1p_2\int\dd^4x\sqrt{-g_1}\,\phi_1\phi_2.
\]
The equation for $\phi_1$ becomes $\nabla_1^2\phi_1-V_1'=\lambda p_2\phi_2$, using $\nabla_1^2=g_1^{\mu\nu}\nabla_\mu\nabla_\nu$. For the uncoupled scalar stress tensor,
\[
 \nabla^{(1)}_\mu T_1^{\mu\nu}=(\nabla_1^2\phi_1-V_1')\nabla_{(1)}^\nu\phi_1
 =\lambda p_2\phi_2\nabla_{(1)}^\nu\phi_1.
\]
Varying $g_1$ adds the interaction stress tensor $-\lambda p_2\phi_1\phi_2g_1^{\mu\nu}$. Its divergence combines with the scalar divergence to give
\begin{equation}
 \nabla^{(1)}_\mu(T_1^{\mu\nu}-\lambda p_2\phi_1\phi_2g_1^{\mu\nu})
 =-\lambda p_2\phi_1\nabla_{(1)}^\nu\phi_2.
\end{equation}
The contracted Bianchi identity requires the divergence of the source of the Einstein equation to vanish. But the right-hand side is generically nonzero when the fields in the two histories can vary independently. A consistent theory must account for the exchange of energy and momentum in its gravitational sources or change the gravitational constraints. This illustrates the separate momentum-conservation problem directly in the field equations.

The obstruction from independent coordinate transformations depends on how events in different histories are identified. A physical system of clocks and rulers provides a different possibility: fields could interact when the physical clocks and rulers in the two histories have matching readings, regardless of their coordinate labels. Suppose each history contains four scalar reference fields $X_\alpha^I(x)$, $I=0,\ldots,3$, that act as physical clocks and rulers. In a region where these fields provide invertible coordinates, define $\Phi_\alpha(X)=\phi_\alpha(X_\alpha^{-1}(X))$. A scalar interaction action can be written as $S_{\rm int}=-\lambda p_1p_2\int\dd^4X\,\Phi_1(X)\Phi_2(X)$. This is invariant under independent changes of the spacetime coordinates in the two histories. But the fields that interact need not have the same original coordinate label. Instead, fields in the two histories interact at events where their physical clocks and rulers have the same readings, $X_1(x)=X_2(y)$. The identification of events is determined by physical fields.

The reference system is physical, not a coordinate convention. Varying $X_1$ at fixed $\phi_1$ gives the action derivative $\lambda p_1p_2 |\det(\partial X_1/\partial x)|\Phi_2\partial_I\Phi_1$. The Jacobian converts the reference volume to the original coordinate volume. Dividing this derivative by $p_1\sqrt{-g_1}$ gives the interaction term per unit proper four-volume in the equation for the reference fields, after removing the overall history weight. If the reference fields have dynamics, their equations enter the conservation laws required by diffeomorphism invariance. Translating a whole history with its reference system need not separate events with matching physical labels. Our spatial clustering assumption must therefore be checked separately in such a theory. Whether the reference systems remain valid and yield consistent evolution for arbitrary quantum geometries is open.

\subsection{Relational forces}
Return to the ball and reference body in each history from Sec.~\ref{sec:spatialclustering}. Let $\mathbf r_\alpha$ be the ball's position relative to its reference body, measured in that body's frame. For example, consider
\[
 W=\lambda p_Ap_B f(\mathbf r_A)g(\mathbf r_B).
\]
Moving the ball relative to its reference body in $B$ can change the force in $A$. Translating the ball and reference body together leaves $W$ unchanged, however far they move. Its force on the ball can be balanced by an opposite force on the reference body in the same history. Thus the total spatial momentum of each history can remain constant. Rotations can be treated in the same way if relative positions are measured in the reference body's frame and all torques on that frame are included. Separate angular momentum and boost conservation do not follow from spatial translation invariance.

Energy conservation is more restrictive if the ordinary uncoupled energies are separately conserved at every instant. This is the finite-time energy analog of assumption (Tr), not a consequence of Proposition~\ref{prop:rank} alone. For a mechanical model of relative motion, write $E_\alpha=\mathbf k_\alpha^2/(2\mu_\alpha)+V_\alpha(\mathbf r_\alpha)$, where $\mu_\alpha$ is the reduced mass of the ball and reference body and $\mathbf k_\alpha$ is the ordinary relative momentum. With fixed squared amplitudes the effective internal Hamiltonian is $H_{\rm eff}=p_AE_A+p_BE_B+W$. The weighted Poisson bracket of Sec.~\ref{sec:reduction} gives, for $\alpha=A,B$,
\[
 \dot E_\alpha=-\frac{1}{p_\alpha}\mathbf v_\alpha\cdot\nabla_\alpha W,
 \qquad \mathbf v_\alpha=\frac{\mathbf k_\alpha}{\mu_\alpha},
 \qquad \dot{\E}_\alpha=-\mathbf v_\alpha\cdot\nabla_\alpha W,
\]
where $\mathbf v_\alpha$ is the relative velocity and $\E_\alpha=p_\alpha E_\alpha$ is the Born-weighted energy. If these energies are separately conserved for arbitrary independent velocities, both gradients must vanish. This excludes such relational forces under the stated energy assumption. For scattering processes in which the asymptotic conserved energy charges reduce to the uncoupled energies (with fixed weights), the weaker constraint is $\Delta\E_A=-\int\dd t\,\mathbf v_A\cdot\nabla_A W=0$, and similarly for $B$. The integral is generally nonzero, but its vanishing does not require the instantaneous force to vanish. Neither argument excludes modified gravitational energies or additional energy carriers.

\subsection{Global couplings and internal-state communication}\label{sec:globalspin}
Internal degrees of freedom can evade this mechanical argument. Consider a reciprocal global coupling, unlike the one-way model of Eq.~\eqref{eq:threephone}. Take two degenerate two-state systems with rotationally scalar operators $Z_A,Z_B$ and eigenstates $Z|0\rangle=|0\rangle$, $Z|1\rangle=-|1\rangle$. At fixed squared amplitudes the nonlinear energy is
\[
 \E_{\rm NL}=\lambda p_Ap_B\langle Z_A\rangle_A\langle Z_B\rangle_B.
\]
The observables $Z_A,Z_B$ commute with the bare internal Hamiltonians and are conserved during this interaction. Unlike the product of energies in Sec.~\ref{sec:translation}, this coupling can produce an observable relative phase, not just a rescaling of time. With the apparatus held fixed, the state in $A$ obeys $i\hbar\dot\psi_A=\lambda p_B\langle Z_B\rangle_B Z_A\psi_A$. If $A$ starts in $(|0\rangle+|1\rangle)/\sqrt2$ and $B$ is in an eigenstate with eigenvalue $b=\pm1$, then, writing $\omega=\lambda p_Bb/\hbar$, the solution is
\[
 |\psi_A(t)\rangle=\frac{e^{-i\omega t}|0\rangle+e^{i\omega t}|1\rangle}{\sqrt2}.
\]
The Pauli observable $Y_A$ has expectation
\[
 \langle Y_A(t)\rangle=b\sin(2\lambda p_Bt/\hbar).
\]
For nonzero $\lambda p_B$, at $2|\lambda|p_Bt/\hbar=\pi/2$ the choices $b=\pm1$ give opposite eigenstates of $Y_A$. An observer in $A$ can distinguish them with certainty even when the bare internal energies and mechanical momenta are unchanged. The coupling evades spatial clustering because it does not weaken under translation of a complete history. This is not a complete relativistic gravitational model: the interaction energy, preparation and readout apparatus, and full gravitational charges (including their transformations under energy and boost generators) must still be accounted for.

Two internal states can have identical stress tensors to semiclassical accuracy. An interference experiment can still reveal a change in their relative phase. A gravitational explanation of quantum independence must account for such observables as well.

Whether global and relational couplings can be incorporated into a consistent gravitational constraint structure remains an open question.

\section{Conclusion}\label{sec:conclusions}

Consider an atom whose spectrum is measured while an unrelated experiment takes place in a distant laboratory. For the same atomic preparation and environment, ordinary quantum mechanics predicts the same spectrum whether the outcome recorded in the distant laboratory had probability one half or one in a million (Sec.~\ref{sec:spectator}). Without collapse, all outcomes remain in the universal wave function. A nonlinear law could make the atom's spectrum depend on the weight of the history it occupies, or even on the outcome recorded in another history.

Our first result starts from this familiar separation of probability from dynamics. Consider a family of universal wave functions in which one history has very small amplitude. Whatever its normalized state, that history represents a small perturbation of the \emph{same} universal wave function in which that history is absent. A differentiable law must respond linearly to these perturbations to first order. With phase symmetry and conservation of the record weights, this gives Schr\"odinger evolution in the limit of small amplitude. Now consider the opposite limit, in which the amplitude of the other history tends to zero. By continuity, the effect of changing its physical state must also tend to zero. If changing the relative weights leaves the normalized evolution unchanged throughout this range, the history must obey its own linear Schr\"odinger equation at every nonzero weight (Theorem~\ref{thm:twoendpoint}). A property usually explained by quantum linearity can thus serve as a starting point for explaining it.

Even when the weights affect the dynamics, the influence a small history exerts can differ greatly from the influence it receives. For a sufficiently smooth law with independent phase symmetry, a history's small Born weight suppresses both its intrinsic nonlinear corrections and its influence on a history of substantial weight (Theorem~\ref{thm:suppression} and Proposition~\ref{prop:sourcebound}). The small history can nevertheless \emph{receive} a substantial influence. This distinction matters for experiment. A macroscopic outcome can comprise many fine-grained histories. Their combined weight can be appreciable even when each individual weight is tiny. In a theory sensitive to that combined weight, an operation conditioned on one macroscopic outcome could therefore produce a detectable signal in histories corresponding to another outcome (Sec.~\ref{sec:macrooutcomes}).

Gravity raises a different question. Imagine a ball that occupies different positions in two histories. A nonlinear force could make the ball in each history accelerate toward its position in the other (Sec.~\ref{sec:ball}). Suppose the interaction transfers momentum between the two histories, with no other system carrying the recoil. The changes in their canonical momenta are equal and opposite. If a gravitational field couples differently to the two histories, these changes fail to cancel in its conserved gravitational charge. Each massless gravitational field must therefore couple equally to the two histories. Under the scattering assumptions studied here, the soft-graviton argument leads to a sharp alternative. Two histories either couple identically to the massless spin-2 fields or exchange no massless gravitons (Sec.~\ref{sec:blocks}, Proposition~\ref{prop:blocks}). Histories with identical nonzero couplings form a gravitational group. Every history in the group experiences the same massless gravitational field, sourced by the Born-weighted sum of their stress tensors. A group can consist of a single history, in which case its gravitational field is sourced entirely within that history.

Each independently gravitating group must account for the energy and momentum carried into and out of it (Sec.~\ref{sec:blocks}). A stronger restriction follows if translating an entire group independently of the others is a symmetry throughout the evolution. Consider an interaction for which there is a physical way to compare positions across groups. Suppose displacing the ball in one group changes the force on the ball in another. Translation symmetry requires that this change in force persist even when the entire first group is moved arbitrarily far away. If the effect vanishes at large separation, it must vanish at the original separation as well. At fixed weights, this excludes local nonlinear interactions between groups and any others that decay with separation (Theorem~\ref{thm:local} and Sec.~\ref{sec:spatialclustering}). Nonlinear dynamics within a group remains possible.

Different geometries also raise a question of causality. If two histories have different spacetime geometries, a signal traveling through one history may take a shortcut between two events in the other. It can then arrive before a light signal confined to the original history, even when the combined system admits no causal loops. Suppose signals can pass freely in both directions throughout a region with arbitrarily small delays and displacements, and can propagate throughout either metric's future cone. Each history can then respect its own causal limit only if the two light cones agree throughout that region (Appendix~\ref{app:causal}, Proposition~\ref{prop:cones}).

Decoherence explains why interference between histories corresponding to different measurement outcomes becomes negligible. Gravity may help explain why these histories evolve independently, even if the underlying quantum dynamics is nonlinear. Two questions remain. Do histories corresponding to different macroscopic measurement outcomes necessarily belong to separate gravitational groups? Even if the semiclassical variables of different groups evolve independently, does the same hold for the quantum states associated with different measurement outcomes? If both answers are yes, the usual assumptions about quantum measurement, together with spectator independence and no-signaling, provide a second route to linear quantum evolution (Theorem~\ref{thm:wpnosignal}). This argument does not require the evolution law to be differentiable.

\begin{table}[!htbp]
\centering\caption{Principal results, their assumptions and physical consequences.}\label{tab:results}
\small\renewcommand{\arraystretch}{0.94}
\begin{tabular}{@{}>{\raggedright\arraybackslash}p{.30\linewidth}>{\raggedright\arraybackslash}p{.33\linewidth}>{\raggedright\arraybackslash}p{.29\linewidth}@{}}
\textbf{Result} & \textbf{Main assumptions (in addition to the stated setting)} & \textbf{Consequence or limitation} \\ \hline
Intrinsic linearity (Thms.~\ref{thm:ownlinear}, \ref{thm:ray}) & Independence from a history's own amplitude down to zero; (Diff); phase conditions & Linear with the other histories held fixed \\
Influence of $A$ on $B$ (Prop.~\ref{prop:source}, Cor.~\ref{cor:ampsource}) & Continuity as $p_A\to0$; amplitude of $B$ bounded away from zero; (Amp-S) for the corollary & Influence vanishes as $p_A\to0$; (Amp-S) excludes it throughout the family \\
Autonomous linear evolution (Thm.~\ref{thm:twoendpoint}) & Full (Amp), (Diff), (Cont), global or sector phase covariance & Autonomous linear evolution (up to phase in the density-matrix formulation) \\
Finite-time result (Thm.~\ref{thm:finitequantum}, Cor.~\ref{cor:finiteray}) & Amplitude independence, differentiability and phase conditions on the evolution map; continuity and group assumptions for unitary dynamics & Unitary evolution for a continuous reversible group; unbounded Hamiltonians allowed \\
Spectator independence (Prop.~\ref{prop:spectator}) & Unbranched purity; spectator independence; common own-state and weight law & Amplitude independence for those copies \\
Suppression and feedback (Thm.~\ref{thm:suppression}, Props.~\ref{prop:sourcebound}, \ref{prop:feedback}) & Phase symmetry and derivative bounds; stability for feedback & Intrinsic $O(p_B)$, influence $O(p_A)$; uniform at small $p_B$ with a mixed derivative bound \\
Approximate (Amp) (Prop.~\ref{prop:stability}) & $\delta$ comparison with $f$ near the respective endpoints; regularity and phase symmetry & For $f$: distance to $L(u)v$ at most $\delta$; variation with $u$ at most $2\delta$ \\
Well-posed evolution (Prop.~\ref{prop:lipschitzphone}, Appendix~\ref{sec:wpham}) & Preserved sectors; continuity or uniform Lipschitz bounds & Vanishing influence on a history of fixed nonzero amplitude; sharp $O(\sqrt p)$ Lipschitz bound; intrinsic nonlinearity can persist \\
Linearity from no-signaling (Thm.~\ref{thm:wpnosignal}) & Independent histories, spectator independence, standard ensemble preparation and no-signaling & Affine density-matrix evolution; unitary for a continuous reversible pure-state group \\
Massless sectors (Sec.~\ref{sec:blocks}, Prop.~\ref{prop:blocks}) & Uncancelled packet impulse with usual charges, or spin-2 pole with soft identity & Identical couplings or no massless spin-2 exchange. Each group separately conserves four-momentum under the usual charge assumptions. \\
Massive relative modes (Sec.~\ref{sec:massive}) & Specified collective and relative response; unscreened long-range limit for light deflection & Common sources do not probe relative modes; source-dependent relativistic tests \\
Local and scattering results (Thms.~\ref{thm:local}, \ref{thm:scatter}) & Independent translations and locality or clustering; for scattering, (Sc) & Separation of semiclassical dynamics at fixed weights or factorization of scattering data \\
Causal cones (Prop.~\ref{prop:cones}) & Reciprocal controllable local transfer with arbitrarily small delays and displacements; causality in each metric & Coincident causal cones \\
Continuous signal coupling (Prop.~\ref{prop:continuity}) & Assumptions of Prop.~\ref{prop:cones}; continuity; arbitrarily small changes breaking local cone agreement & Vanishing local transfer coefficient under these assumptions \\ \hline
\end{tabular}
\end{table}

\clearpage
\appendix
\section{Proofs of the quantum evolution results}\label{app:quantumproofs}
\subsection*{Physical-state counterparts of the endpoint and suppression results}
The following results have counterparts for pure-state density matrices: Proposition~\ref{prop:source}, Corollaries~\ref{cor:ampsource}, \ref{cor:ampreceive} and \ref{cor:endpoint}, Theorem~\ref{thm:twoendpoint}, and Propositions~\ref{prop:sourcebound} and \ref{prop:stability}. For the endpoint results, replace each normalized vector derivative by the derivative of its pure-state projector. This derivative is continuous in the normalized state and its vector derivative. Thus Proposition~\ref{prop:source} and Corollary~\ref{cor:ampsource} hold for the projector derivatives, with (Amp-S) imposed on their difference. 

For Corollary~\ref{cor:ampreceive}, impose (Amp-R) and (Ph-$\rho$) on the projector derivative and apply Theorem~\ref{thm:ray}. The same endpoint limit proves Corollary~\ref{cor:endpoint} with (Amp) imposed on the projector derivative, and combining this with Theorem~\ref{thm:ray} gives Theorem~\ref{thm:twoendpoint} in the form $\dot\rho_v=-i[H_B,\rho_v]/\hbar$, with $H_B$ bounded, self-adjoint and independent of $u,p$. For finite-time endpoint results replace derivatives by final states or final projectors; the map from a unit vector to its projector is continuous.

To establish autonomous evolution, it suffices to assume that changing the overall phase of the full wave function leaves its physical evolution unchanged. At $0\oplus v$, rephasing $v$ leaves the ray representing the full state unchanged. The conditional projector derivative there is therefore independent of this phase. Full amplitude independence and continuity carry that property to every positive weight. The same argument with final projectors applies to parts 2 and 3 of Corollary~\ref{cor:finiteray}.

In Proposition~\ref{prop:sourcebound} one can impose the second derivative bound and invariance under rephasing the component in $A$ directly on the projector derivative and use the same Taylor estimate in its chosen operator norm. In Proposition~\ref{prop:stability}, impose the $\delta$ amplitude-independence bound and phase invariance on the projector derivative. Applying the phase-averaging construction in the proof of Theorem~\ref{thm:ray} to the limiting derivative gives the $\delta$ bound to linear density-matrix evolution, and the opposite endpoint gives the $2\delta$ bound on dependence on the state of $A$, in the same norm. These replacements do not assert bounds on unobservable vector phases or on vector feedback from regularity of projectors alone.

\subsection*{Proof of Theorem~\ref{thm:ray}}
\begin{proof}
Amplitude independence of the density-matrix derivative does not constrain changes of the overall phase of the state vector. As in the proof of Theorem~\ref{thm:ownlinear}, separate norm conservation and continuity at $u\oplus0$ give $\Pi_B F(u\oplus0)=0$. By differentiability the limit of $\mathcal V_B(p;u,v)$ is $Lv=\Pi_B DF_{u\oplus0}(0\oplus v)$, a real-linear map. Let $\Pi_{v^\perp}=I-|v\rangle\langle v|$. The time derivative of the density matrix is
\[
 \dot\rho_v=|\mathcal V_B(p;u,v)\rangle\langle v|+|v\rangle\langle \mathcal V_B(p;u,v)|.
\]
Applying this operator to $v$ gives $\dot\rho_v v=\mathcal V_B+v\langle\mathcal V_B,v\rangle$. Norm conservation implies $\operatorname{Re}\langle v,\mathcal V_B\rangle=0$, so
\[
 \dot\rho_v v=(I-\rho_v)\mathcal V_B=\Pi_{v^\perp}\mathcal V_B.
\]
The parallel component changes only the overall phase and cancels from the density-matrix derivative. Amplitude independence lets us replace $\mathcal V_B(p;u,v)$ by $Lv$ in this perpendicular component at any $p$ in the specified interval.

Changing the phase of $v$ leaves its density matrix unchanged. By (Ph-$\rho$), its time derivative must also be unchanged. Acting on $v$ in the original phase convention therefore gives $\Pi_{v^\perp}e^{-i\theta}L(e^{i\theta}v)=\Pi_{v^\perp}Lv$. To extract a complex-linear generator without changing this perpendicular component, average over $\theta$ and define
\[
 L_{\mathbb C}v=\frac{1}{2\pi}\int_0^{2\pi} e^{-i\theta}L(e^{i\theta}v)\,\dd\theta.
\]
To see why, decompose $L=L_++L_-$ into complex-linear and conjugate-linear parts. Then $e^{-i\theta}L(e^{i\theta}v)=L_+v+e^{-2i\theta}L_-v$. The second term averages to zero, leaving $L_{\mathbb C}=L_+$. Each term in the average has zero real inner product with $v$, by separate norm conservation in the limit. Thus $L_{\mathbb C}^\dagger=-L_{\mathbb C}$. It has the same perpendicular component as $L$ and hence generates the same density-matrix evolution. In fact, the phase identity above also gives $\Pi_{v^\perp}L_-v=0$, so $L_-v=c(v)v$ for a complex scalar $c(v)$. Norm conservation for $e^{i\theta}v$ implies
\[
 \operatorname{Re}\big[\langle v,L_+v\rangle+e^{-2i\theta}c(v)\big]=0
\]
for every $\theta$. Hence $c(v)=0$ for every unit $v$, and $L_-=0$. The limiting generator is itself complex linear: $L=L_{\mathbb C}$. Set $H_B(u)=i\hbar L(u)$. By differentiability, $i\hbar\mathcal V_B(p;u,v)=H_B(u)v+o(1)$ uniformly over unit $v$ at fixed $u$. At finite $p$ the difference from $H_B(u)v$ is a real multiple of $v$, by equality of the projector derivatives and norm conservation. Its coefficient must therefore tend to zero as $p\to0$.
\end{proof}

\subsection*{Proof of Theorem~\ref{thm:finitequantum}}
\begin{proof}
To determine the normalized final state, apply the same expansion about the state in which history $B$ is absent as before. The empty component is preserved, so the first-order expansion in $\sqrt p$, together with amplitude independence on the interval in part 1, gives
\[
 V_t(u,v)=\Pi_B D(\Phi_t)_{u\oplus0}(0\oplus v).
\]
The right-hand side defines a real-linear operator on the sector, and the phase condition makes it complex linear. Denote this operator by $U_B(t;u)$. Preservation of the sector norm gives $\|U_B(t;u)v\|=1$ for unit $v$, hence it is an isometry. Under the assumptions of part 2, amplitude independence and continuity at $0\oplus v$ give $V_t(u,v)=\Pi_B\Phi_t(0\oplus v)$ for all $u$, by taking $p\to1$. Applying the derivative argument only at $u_0\oplus0$ now suffices to identify the common map with a complex-linear isometry. Under the group assumptions of part 3 the maps on this invariant unit sphere inherit the group law and inverse from $\Phi_t$. Their linear extensions $U_B(t)$ preserve norms. Reversibility supplies their inverses, so the isometries are surjective and hence unitary. Strong continuity means continuity in norm on each initial vector; it follows from the continuity in time of the evolution of the full state for initial data $0\oplus v$. Stone's theorem \cite{Stone} states that a strongly continuous one-parameter unitary group has a self-adjoint generator, possibly unbounded.
\end{proof}

\subsection*{Proof of Corollary~\ref{cor:finiteray}}
\begin{proof}
For fixed $t,u$, the real derivative supplies a real-linear isometry $D_t$ on $\mathcal H_B$, since the norm of the normalized final vector is one for every $p>0$. Taking $p\to0$ identifies the limiting rank-one projector with that of $D_tv$. Amplitude independence then extends this identification to every amplitude in the interval $0<p<p_0$, with the hypotheses imposed on projectors instead of vectors. Phase invariance means $D_t(iv)$ lies on the ray of $D_tv$. Since the real-linear isometry preserves the real inner product, the two vectors on that ray are real-orthogonal. Hence $D_t(iv)=\pm iD_tv$. The continuous function $v\mapsto\langle D_tv,D_t(iv)\rangle$ takes only the values $\pm i$ on the unit sphere, which is connected. The sign is therefore constant, so $D_t$ is complex linear or conjugate linear. Under the assumptions of part 2, the limit $p\to1$ again removes dependence on $u$ at the level of pure-state density matrices. The derivative and phase-invariance argument at just one $u_0$ therefore supplies an isometry representing the common ray map. For a reversible autonomous group, the inverse map on physical states exists on the invariant sector; this gives surjectivity on rays and therefore on vectors for either kind of isometry.

The group law excludes conjugate-linear time evolution: each map at time $t$ is the square of the map at $t/2$, and the square of a unitary or antiunitary is unitary. The operators representing the maps on physical states may initially obey the group law only up to phases. Strong continuity of the evolution group for the full state gives norm continuity of $w_t=\Pi_B\Phi_t(0\oplus v)$ for every unit $v$. Since $\||w_t\rangle\langle w_t|-|w_s\rangle\langle w_s|\|_1\le 2\|w_t-w_s\|$, the induced projective unitary representation is continuous on rays. For the time-translation group $\mathbb R$ on the separable Hilbert space assumed here, Bargmann's theorem \cite{Bargmann} allows these phases to be chosen so that the operators form a strongly continuous unitary group. Stone's theorem then gives a self-adjoint generator of the evolution of the physical state. The choice of overall phase is immaterial.
\end{proof}

\section{Causal constraints on nonlinear quantum mechanics}\label{app:causal}
\subsection{Two notions of causality}
Interhistory communication need not violate relativistic causality on a fixed spacetime. But different histories generally have different spacetime geometries and hence can have different causal structures. Kaplan and Rajendran described how a signal emitted in one history can propagate through a second geometry and return outside the causal future of its emission in the first \cite[Sec.~III~C~2]{KR}. We calculate the retarded response for such a relay and ask what reciprocal transfer implies if each metric sets an exact causal limit for observers in its own history. The models below illustrate conditional obstructions, not proposed completions of nonlinear quantum gravity. Suppose each history has a time-oriented Lorentzian metric $g_\alpha$. To compare their causal structures, we need to say which events in the two spacetimes correspond to one another. For example, physical clocks and rulers could provide such a correspondence. We use it to express the metrics on a common manifold of events. The correspondence is a physical assumption when interactions occur between histories, not merely a choice of coordinates.

We distinguish:
\begin{itemize}
\item \emph{Stable causality of the coupled system}: the combined signal paths have a consistent causal ordering, stable under small widening of their allowed cones.
\item \emph{Causality with respect to each history's own metric}: a controllable disturbance emitted at event $A$ in history $\alpha$ cannot influence a detector at $B$ in the same history when $B\notin J_\alpha^+(A)$, where $J_\alpha^+$ is the causal future defined by $g_\alpha$.
\end{itemize}
A common time function can ensure stable causality of the coupled system without ensuring causality with respect to each history's own metric. We assume ordinary semiclassical signal propagation within each history, without requiring strictly local gauge-invariant observables in gravity.

\subsection{Causality in coupled geometries}
To investigate whether a coupled signal has a well-defined initial-value problem, consider two scalar fields describing signal propagation on the common manifold of identified events, coupled by
\begin{align}\label{eq:coupled}
 (\Box_{g_1}+m_1^2)\phi_1&=j_1+\lambda p_2 \phi_2,\\
 (\Box_{g_2}+m_2^2)\phi_2&=j_2+\lambda p_1 \phi_1.
\end{align}
Here $\Box_g=-g^{\mu\nu}\nabla_\mu\nabla_\nu$ for metric signature $(-,+,+,+)$, and $j_\alpha$ is an external source. These are effective equations for a signal that can pass between histories, not a fundamental theory of gravity. The common initial-value surfaces are controlled by the highest-derivative terms, not by the derivative-free coupling. The principal symbol, obtained by keeping the highest derivatives and replacing $\partial_\mu$ by a covector $k_\mu$ up to factors of $i$, is block diagonal. Its determinant is proportional to
\begin{equation}
 (g_1^{\mu\nu}k_\mu k_\nu)(g_2^{\rho\sigma}k_\rho k_\sigma).
\end{equation}
For the two wave equations to have a common spacelike initial-value surface, the normal covector $n$ must be timelike for both metrics. The coupling between the fields contains no derivatives, so it does not change the characteristic cones or this requirement.

For an explicit example, suppress the two transverse spatial coordinates and take
\begin{equation}
 \dd s_1^2=-\dd t^2+\dd x^2,\qquad
 \dd s_2^2=-(\dd t-b\dd x)^2+\dd x^2.
\end{equation}
Both metrics are flat and individually globally hyperbolic. With $t'=t-bx$, the second becomes Minkowski. A normal $n=a\dd t+d\dd x$ is timelike for both precisely when $|d/a|<1$ and $|d/a+b|<1$, which is possible only for $|b|<2$. Choose $t$ and $t'=t-bx$ to increase toward the respective futures. For $b=4$, the events $A=(0,0)$ and $B=(1,1/2)$ satisfy $A\ll_1 B$ and $B\ll_2 A$ (strict timelike precedence). Indeed, from $A$ to $B$ the time difference in the second metric is $\Delta t' = 1-4(1/2)=-1$, while $\Delta t=1$ in the first metric. The displacement is timelike in both. If controllable transfer is possible at both events, it closes a causal loop that persists for sufficiently small transfer delays. For $b>2$, the displacement $(\Delta t,\Delta x)=(-b/2,-1)$ is past timelike in metric 1 but future timelike in metric 2. Even reversing the time orientation of metric 2 does not help: the displacement $(-3b/2,-1)$ is past timelike in metric 1 and has $\Delta t'=-b/2<-1$, so it is future timelike in the reversed metric 2. The case $b<-2$ follows by reflecting $x$. Thus neither orientation avoids loops under unrestricted reciprocal transfers. This conclusion requires a physical alignment of events, not merely a different coordinate description of a single metric.

Consider unrestricted local switching among a finite set of metrics. Stable causality of the combined paths is guaranteed if there is a smooth function $T$ whose gradient is timelike for every metric:
\begin{equation}\label{eq:time}
 g_\alpha^{\mu\nu}\partial_\mu T\partial_\nu T<0
 \quad\text{for every }\alpha,
\end{equation}
with $T$ increasing in all the future directions. More generally, alternating propagation can explore directions in the closed convex hull of the individual future cones; when this defines a proper regular cone structure, the usual stable-causality results apply \cite{Minguzzi}. Related issues occur in theories with two dynamical metrics (bimetric gravity) \cite{HassanKocic}. Even a common temporal function does not guarantee global hyperbolicity or a well-posed initial-value problem for arbitrary nonlinear interactions.

\subsection{Faster-than-light response without causal loops}
Causal loops are not necessary to produce an unusual signal. Two geometries may share a time function, but have different light cones. Consider the following model in one spatial dimension:
\begin{align}
 (\partial_t^2-c_1^2\partial_x^2)\phi_1&=j_1+\lambda p_2\phi_2,\\
 (\partial_t^2-c_2^2\partial_x^2)\phi_2&=\lambda p_1\phi_1,
\end{align}
with $c_2>c_1>0$. The speeds $c_\alpha$ are coordinate speeds relative to the physical identification of events, not different values of the locally measured vacuum speed of light. Take the fields to vanish before the source is activated, with an impulse $j_1=\delta(t)\delta(x)$. The retarded Green functions for the uncoupled wave equations are
\begin{equation}
 G^{\rm ret}_\alpha(t,x)=\frac{\theta(t)\theta(c_\alpha t-|x|)}{2c_\alpha}.
\end{equation}
Here $\theta$ is the Heaviside step function; the two $\delta$ factors in the impulse are Dirac delta distributions. A signal emitted and received in history 1 can take a detour through history 2. Iterating the coupled equations once in each direction gives the first such contribution to the retarded response:
\begin{equation}
 \phi_1=G^{\rm ret}_1+\lambda^2p_1p_2\,G^{\rm ret}_1*G^{\rm ret}_2*G^{\rm ret}_1+O(\lambda^4),
\end{equation}
where $*$ denotes spacetime convolution. Each convolution integrates over the possible spacetime events at which the signal passes between histories. At a detector at $x=L>0$, the direct signal in history 1 is zero throughout the interval $L/c_2<t<L/c_1$. But the convolution is strictly positive there. To see this, set $s=c_2t-L$ and let $\tau_i,\xi_i$ be the durations and displacements of the two segments in the slower geometry ($i=1,2$). The support conditions are
\[
 \begin{gathered}
 \tau_i\ge0,\quad |\xi_i|\le c_1\tau_i,\quad \tau_1+\tau_2\le t,\\
 |L-\xi_1-\xi_2|\le c_2(t-\tau_1-\tau_2).
 \end{gathered}
\]
Since $L>c_1t$, the displacement in the faster geometry is positive. Define the displacement deficits $d_i=c_2\tau_i-\xi_i$, which measure the distance lost relative to propagation at speed $c_2$. The change of variables has unit absolute Jacobian and gives
\[
 d_i\ge0,\quad d_1+d_2\le s,\qquad
 \frac{d_i}{c_2+c_1}\le\tau_i\le\frac{d_i}{c_2-c_1}.
\]
The sum of durations is automatically less than $t$ because $s<(c_2-c_1)t$. Each duration integral and the remaining triangular integral are
\[
 \int_{d_i/(c_2+c_1)}^{d_i/(c_2-c_1)}\dd\tau_i
 =\frac{2c_1d_i}{c_2^2-c_1^2},\qquad
 \int_0^s\dd d_1\int_0^{s-d_1}\dd d_2\,d_1d_2=\frac{s^4}{24}.
\]
The product of the three Green function normalizations is $1/(8c_1^2c_2)$.
Hence the leading response outside the slower light cone is
\begin{equation}\boxed{
 \phi_1(t,L)=\frac{\lambda^2p_1p_2(c_2t-L)^4}{48c_2(c_2^2-c_1^2)^2}+O(\lambda^4),
 \qquad \frac{L}{c_2}<t<\frac{L}{c_1}.}
\end{equation}
In the massless model the higher response terms are nonnegative, and the response series converges on bounded time intervals. The all-orders estimate below also controls convergence near the onset of the relay. Both source and detector are in history 1, but the relay through history 2 arrives before a direct signal can. Smooth localized sources and detectors supported in the open region accessible to the relayed signal before a direct signal can arrive give the same effect. Reducing the coupling reduces the leading signal amplitude without changing the early-arrival interval; reducing the cone difference shrinks that interval.

The massless coupled model has a tachyonic mode for nonzero coupling, with mass-squared eigenvalues $\pm|\lambda|\sqrt{p_1p_2}$. Adding positive diagonal mass terms $m_1^2,m_2^2$ with $m_1^2m_2^2>\lambda^2p_1p_2$ stabilizes the model without changing its characteristic cones. Inside their retarded support, the massive Green functions differ from the massless ones by factors $J_0(m_\alpha\sqrt{t^2-x^2/c_\alpha^2})$, where $J_0$ is the Bessel function of the first kind of order zero. As $s=c_2t-L\to0^+$ at fixed $L$, the two slower segments have durations $O(s)$ and the faster segment approaches a null trajectory, uniformly over the convolution domain. All three Bessel factors approach unity uniformly. For the faster segment (duration $\tau_f$, displacement $\xi_f$, deficit $d_f=c_2\tau_f-\xi_f$), $\tau_f^2-\xi_f^2/c_2^2=2\tau_f d_f/c_2-d_f^2/c_2^2$ with $0\le d_f\le s$ and $\tau_f\le t$. Thus $J_0-1$ is bounded in magnitude by $m_2^2Ls/(2c_2^2)+O(s^2)$ as $s\to0^+$; in the slower segments the corrections are $O(s^2)$. The leading $s^4$ coefficient at order $\lambda^2$ is unchanged.

The conclusion does not require weak coupling. For fixed coupling, the higher relay terms together are $O(s^7)$ near onset.\footnote{At order $\lambda^{2n}$ ($n\ge1$), the relay contains $n+1$ slower segments and $n$ faster segments. For each segment define its deficit $d=c_2\tau-\xi$. All deficits are nonnegative and sum to $s$. In the convolution, eliminate the duration and displacement of the last faster segment using the fixed total time and distance. Each of the $n+1$ slower segments contributes a duration interval of length $2c_1d/(c_2^2-c_1^2)$. The remaining $n-1$ faster durations lie in a simplex of volume at most $t^{n-1}/(n-1)!$. The $2n$ independent deficits lie in a simplex with sum at most $s$. Their integral, weighted by one factor of $d$ for each slower segment, is $s^{3n+1}/(3n+1)!$. Using $|J_0|\le1$, the absolute value of the contribution, including its coupling, is bounded by
\[
 (\lambda^2p_1p_2)^n
 \frac{1}{(c_2^2-c_1^2)^{n+1}(2c_2)^n}
 \frac{t^{n-1}}{(n-1)!}\frac{s^{3n+1}}{(3n+1)!}.
\]
The factorials ensure summability at fixed coupling and bounded time; the terms with $n\ge2$ together are $O(s^7)$ near onset.} Writing $\phi_{1,m}$ for the response with positive diagonal mass terms, we obtain
\[
 \phi_{1,m}(t,L)=\frac{\lambda^2p_1p_2s^4}{48c_2(c_2^2-c_1^2)^2}+O(s^5).
\]
For positive history weights and any fixed nonzero coupling, the response is nonzero for sufficiently small positive $s$. In particular, choosing masses that satisfy the stability condition gives the same effect without a tachyonic instability.

\subsection{Causal constraints on interhistory interactions}
The relay example suggests a more general obstruction: if signals can pass both ways between histories, any difference in their light cones may allow a signal to leave and return to its original history outside that history's causal future. The following proposition makes this statement precise.
\begin{proposition}[Coincidence of light cones under reciprocal signal transfer]\label{prop:cones}
Suppose two smooth, strongly causal semiclassical geometries are physically identified on an open region. Assume reciprocal local signal transfer is possible throughout that region with arbitrarily small transfer displacements and delays, that disturbances can propagate along the interiors of the respective metric cones, and that concatenations of the transfers and propagation can be realized by controllable signals. If exact causality with respect to each history's own metric holds in both histories, their future causal cones coincide throughout the region.
\end{proposition}
\begin{proof}
If the cones differ at a point, one contains a timelike direction strictly outside the other's closed future cone (interchanging the labels if necessary). By smoothness there are nearby events $A,B$ such that $B$ lies strictly inside the chronological future of $A$ in the geometry in which the faster propagation is possible, but outside the causal future in the other geometry. Work in a sufficiently small causally convex neighborhood of the latter geometry. A transfer at $A$, propagation in the former geometry, and transfer back near $B$ give a signal received in its original history outside the causal future of its emission event. The strict inequalities permit sufficiently small transfer delays. This contradicts causality with respect to each history's own metric. Both inclusions of cones must therefore hold.
\end{proof}

Two Lorentzian metrics with the same signature convention and identical future causal cones are conformally related in spacetime dimension two or higher: $g_2=\Omega^2g_1$, with $\Omega>0$. The positive function $\Omega$ is the conformal scale factor. Generic changes of matter distributions or gravitational waves change the cones themselves, for a fixed physical identification of events.

\begin{proposition}[Vanishing of continuous couplings restricted to coincident light cones]\label{prop:continuity}
At a physically identified event $x$, let $k_{\rm tr}(x;g_1,g_2)$ be a local transfer coefficient, continuous in the admissible configurations. Assume the hypotheses of Proposition~\ref{prop:cones} hold near $x$ whenever $k_{\rm tr}\ne0$. Suppose every neighborhood of a configuration with coincident future causal cones at $x$ contains admissible configurations with different cones at $x$. Then $k_{\rm tr}=0$ throughout the admissible domain at $x$.
\end{proposition}
\begin{proof}
By Proposition~\ref{prop:cones}, nonzero $k_{\rm tr}$ requires coincident cones at $x$. Continuity would keep the coefficient nonzero in an open neighborhood of that configuration. By assumption, this neighborhood contains a configuration with different cones at $x$, a contradiction. The same argument applies at each event where the hypotheses hold.
\end{proof}

This argument requires neither a large coupling nor analyticity. The variability assumption concerns local cone agreement, not global conformal equivalence. It does not imply that continuity in Hilbert-space norm alone is sufficient. Nor does it apply to interactions incapable of transmitting signals into and out of the propagating modes assumed in Proposition~\ref{prop:cones}.

For a smooth Hamiltonian interaction between semiclassical histories, reciprocal responses are natural: the matrices describing the response of each history to changes in the other are proportional to $\mathbb J_1\partial_1\partial_2 W/p_1$ and $\mathbb J_2\partial_2\partial_1 W/p_2$, where $W$ is the interaction energy, $\mathbb J_\alpha$ the canonical Poisson matrix in history $\alpha$, and $\partial_\alpha$ denotes differentiation with respect to its phase-space coordinates. The mixed Hessians are the matrices of second derivatives of $W$ with respect to the two sets of phase-space coordinates. They are transposes of each other. This does not prove that every Hamiltonian interaction transmits the requisite propagating signals, but explains why arbitrary one-way coupling is not a generic way to evade the restriction in a Hamiltonian theory.

\subsection{Causal shortcuts between locally identical geometries}
A discontinuous rule might turn on interactions only at points where the two metrics have identical cones. But a signal can enter the second history where the metrics agree, propagate through a region where they differ, and exit where they agree again. Testing all local derivatives of the metrics at the entry and exit points need not detect this shortcut.

A physical illustration uses two static spherical shells with equal ADM mass $M$ (the gravitational mass defined at spatial infinity) but different radii $R_1<R_2$. Set $c=1$ and $m=GM$, and assume $2m\ll R_1$. By Birkhoff's theorem the vacuum exterior of a spherical body is Schwarzschild, with its mass as the only parameter. Thus the exterior geometries of the two shells are identical. The interiors are flat with a radius-dependent redshift, so for a shell of radius $R$,
\begin{equation}
 \dd s^2_{\rm in}=-\left(1-\frac{2m}{R}\right)\dd t^2+\dd r^2+r^2\dd\Omega^2.
\end{equation}
Assume appropriate supporting stresses, transparent shells and test laboratories on opposite sides at areal radius $L>R_2$, aligned by physical reference data. In common asymptotically normalized Schwarzschild time, the radial null travel time through the center is
\begin{equation}
 T(R)=2\left[\frac{R}{\sqrt{1-2m/R}}+\int_R^L\frac{\dd r}{1-2m/r}\right]
 =2L+2m+4m\ln\frac{L}{R}+O(m^2/R).
\end{equation}
Take the weak-field limit at fixed $L/R_1$ and $R_2/R_1$, so $2mL\ll R_1^2$. In particular, the weak-field lensing scale $\sqrt{2mL}$ is much smaller than $R_1$; an exterior lensed ray does not compete with the central path in this regime. By Fermat's principle the leading correction to the minimum travel time is the first-order optical-length correction evaluated on the unique flat-space straight path. Hence
\begin{equation}\boxed{T(R_1)-T(R_2)=4GM\ln\frac{R_2}{R_1}+O(m^2/R_1).}
\end{equation}
In conventional units the leading term is $4GM\ln(R_2/R_1)/c^3$. For a solar mass and $R_2/R_1=e$, this is about $19.7\,\mu\mathrm{s}$, even for shells of small compactness. Scaling $M,R_1,R_2,L$ together at fixed, arbitrarily small compactness makes this delay difference arbitrarily large. Smooth shells of fixed fractional thickness have curvature decreasing as $R_1^{-2}$. Thus a bounded delay in transferring a signal between histories need not prevent it from arriving earlier through the history containing the larger shell, even though entry and exit occur in identical exterior neighborhoods. This assumes transparent propagation and negligible apparatus and signal back-reaction; it does not establish that a nonlinear theory permits the transfers.

More generally, let $S_{12}$ be the region permitting reciprocal switching. Suppose transfers are instantaneous and every causal connection used between switching events can carry a controllable signal, including connections along null curves. Then exact causality with respect to each history's own metric requires equality of the restricted causal relations,
\begin{equation}\label{eq:restricted}
 J_1^+(A)\cap S_{12}=J_2^+(A)\cap S_{12},\qquad A\in S_{12}.
\end{equation}
If only timelike propagation is controllable, an isolated pair of switching events joined solely by a null curve need not yield a signal. Extending the necessity statement to such boundary pairs requires a limiting argument with accessible switching events. With finite delays the direct obstruction concerns strict shortcuts that survive the delays. For two histories, (\ref{eq:restricted}) also suffices to rule out shortcuts built from instantaneous transfers between histories and ordinary causal paths. Every excursion into the second history can be replaced by a causal segment in the first. With more histories, paths traversing several different switching regions must also be checked. The required compatibility is generally nonlocal and can depend on future evolution.

Avoiding closed causal curves in the coupled system is insufficient: the causal relations of the individual histories must also be compatible with the allowed interhistory transfers if causality with respect to each history's own metric is required.

\section{Consistency of interacting massless gravitons}\label{sec:spin2}
A related result was obtained by Boulanger, Damour, Gualtieri and Henneaux (BDGH) \cite{BDGH}. They start with a finite collection of free massless spin-2 fields, each described by the Pauli--Fierz action, and with a positive-definite matrix of kinetic coefficients. They ask which interactions can be added while maintaining locality, Poincar\'e invariance and the massless gauge symmetries. The gauge transformations are allowed to change with the interaction. Under their assumptions, including at most two derivatives in the interactions and a perturbative deformation of the free theory, there are no genuine cross-couplings between the gravitons. After a change of field variables, the interacting sectors are independent Einstein theories (free sectors and cosmological terms are also possible). Their paper also considers coupling these gravitons to scalar matter.

The algebra behind the theorem also explains why positive kinetic energy is important. The coefficients of the candidate gravitational interactions define a multiplication on a vector space whose basis labels the gravitons. Gauge consistency requires the multiplication to be commutative and associative, and compatible with the positive kinetic inner product. Multiplication by any fixed vector is therefore represented by a self-adjoint matrix. All these matrices commute and can be diagonalized simultaneously. In the diagonal basis the product of two distinct basis vectors is zero. Each graviton can interact with itself, but there are no interactions between different gravitons. Positivity of the kinetic inner product is essential to this argument.

In our semiclassical description, independent gravity has action $\sum_\alpha p_\alpha S_{\rm EH}[g_\alpha]$. Here $S_{\rm EH}$ is the Einstein--Hilbert action. Expanding each metric about the Minkowski metric $\eta$ as $g_\alpha=\eta+\kappa h_\alpha$ gives the quadratic action $\sum_\alpha p_\alpha S_{\rm PF}[h_\alpha]$, where $S_{\rm PF}$ denotes the free Pauli--Fierz action. The change of variables $h_{\alpha,c}=\sqrt{p_\alpha}h_\alpha$ makes the kinetic matrix the identity. Thus the positive squared amplitudes provide the positive inner product required by BDGH. If the nonlinear theory has a local covariant action satisfying their other hypotheses, their theorem forbids genuine interactions between different gravitational fields with two or fewer derivatives. The variational reduction alone does not establish these hypotheses. The change of normalization does not mean that observers in histories of small amplitude measure a larger Newton constant.

BDGH study local deformations of the action. Proposition~\ref{prop:blocks} instead tests a scattering amplitude, and Theorem~\ref{thm:local} tests a Hamiltonian with independent translations. Neither test requires the BDGH bound of two derivatives. Adding derivatives can change the momentum dependence of a connected scattering amplitude, but does not allow a conventional analytic amplitude to be nonzero only at zero momentum transfer. If independent gravitational charges forbid generic momentum transfer, such an amplitude must vanish on the corresponding open kinematic region. Nor does invariance under free linearized gauge transformations establish the full interacting gauge symmetry.

\section{Well-posedness, dynamical independence, and no-signaling}\label{app:wellposed}
Differentiability at an empty record sector is stronger than the regularity needed for existence, uniqueness and continuous dependence on initial data. We first examine what remains of the results of Secs.~\ref{sec:smooth}--\ref{sec:physical} under the weaker requirement of well-posedness. We then show how dynamical independence of histories, together with ordinary no-signaling and standard assumptions about quantum subsystems, provides another route to linearity. Neither argument in this appendix requires differentiability at an empty sector.

\subsection{Constraints from continuous evolution}
Proposition~\ref{prop:source} already applies to finite-time maps preserving the sector norms. Here we strengthen that result using well-posedness of the evolution. In the three-sector family of Eq.~\eqref{eq:threehist}, compare two initial states $\Psi_i$ with the same $p_A,p_B,v,z$, differing only in the unit state $u_i$ of $A$. Their distance is $\sqrt{p_A}\|u_1-u_2\|$. At fixed $0<p_B<1$, both approach the same state as $p_A\to0$. Continuity of the evolution map $\Phi_t$ at that state gives convergence of the normalized final components in $B$, without requiring continuity of an instantaneous generator. More generally, the same conclusion holds when the initial states approach a common limit and $p_B$ stays bounded away from zero. If the evolution is jointly continuous in time and initial state, convergence is uniform on compact time intervals and over all unit states of $A$, with $p_B,v,z$ fixed. All the initial states approach the same limit uniformly in $u$; joint continuity along the compact set of times paired with that limiting initial state then gives the uniform convergence.

In the two-sector family, continuity at $0\oplus v$ and amplitude independence of the normalized final state over $0<p<1$ imply full autonomy by the argument of Corollary~\ref{cor:endpoint}. The physical-state version uses continuity of the final density matrix. Without differentiability, the autonomous map need not be linear.

\begin{proposition}[Lipschitz bound on interhistory influence]\label{prop:lipschitzphone}
If the sector-norm-preserving map $\Phi_t$ is Lipschitz with constant $\Lambda_t$ on a neighborhood containing the family of initial states under consideration and its zero-amplitude limit, the normalized final states in sector $B$ satisfy
\begin{equation}\label{eq:lipschitzphone}
 \|v_{B,1}(t)-v_{B,2}(t)\|
 \le \Lambda_t\sqrt{\frac{p_A}{p_B}}\,\|u_1-u_2\|,
\end{equation}
when the initial states differ only in the normalized component of $A$ and $p_B>0$. For any bounded observable $O_B$, the absolute difference of its final conditional expectation values is at most $2\|O_B\|$ times the right-hand side of Eq.~\eqref{eq:lipschitzphone}.
\end{proposition}
\begin{proof}
Orthogonal projection is a contraction. The final norm of the component in $B$ is $\sqrt{p_B}$ in both evolutions, so dividing the projected Lipschitz estimate by this factor gives Eq.~\eqref{eq:lipschitzphone}. For unit vectors $x,y$, expanding $\langle x,O_Bx\rangle-\langle y,O_By\rangle$ gives the bound $2\|O_B\|\|x-y\|$.
\end{proof}
If the instantaneous vector field is Lipschitz with constant $\Lambda$ on a region containing the trajectories, the usual Gr\"onwall inequality gives $\Lambda_t\le e^{\Lambda|t|}$ for times for which both evolutions are defined (in both time directions if reversible). If the Lipschitz constant is uniform as $p_A\to0$ and $p_B$ stays bounded away from zero, the influence is $O(\sqrt{p_A})$ at fixed time. Mere continuity supplies no universal rate. The bound is not generally uniform for arbitrarily long times and does not constrain the intrinsic dynamics of the small history.

\subsection{Well-posed Hamiltonian nonlinearities}\label{sec:wpham}
One might hope that Hamiltonian structure and independent phase symmetry restore the stronger results of Sec.~\ref{sec:suppression_intro_anchor} without requiring differentiability of the vector field. The following two examples show why they do not. Both use real energy functionals and the usual Hilbert-space Hamiltonian equation $i\hbar\dot w_\alpha=\delta\E/\delta w_\alpha^*$, with the derivative taken in unnormalized variables.

\paragraph{Amplitude-independent intrinsic nonlinearity.} For a bounded Hermitian $O$ and real $\lambda$, take the energy of one sector to be
\begin{equation}\label{eq:wpenergy}
 \E(w)=\frac{\lambda}{2}\frac{\langle w,Ow\rangle^2}{\|w\|^2},\qquad \E(0)=0.
\end{equation}
For $w\ne0$, set $o(w)=\langle w,Ow\rangle/\|w\|^2$. Differentiation gives
\begin{equation}\label{eq:wpgradient}
 i\hbar\dot w=\lambda\left[o(w)O-\tfrac12 o(w)^2 I\right]w.
\end{equation}
This is the amplitude-independent self-interaction of Sec.~\ref{sec:models} with an additional phase term required by the energy functional. In particular, the normalized physical evolution is independent of $p=\|w\|^2$. For $O=Z$ (the Pauli matrix) it is genuinely nonlinear: the relative phase of the two basis components advances at a rate determined by their population difference.

The energy is $O(\|w\|^2)$ at zero, so its real Fr\'echet derivative there is zero. The right-hand side of Eq.~\eqref{eq:wpgradient} is $O(\|w\|)$ and extends continuously to zero. Away from zero, $|o|\le\|O\|$ and $\|Do_w\|\le2\|O\|/\|w\|$. For example, the product rule bounds the real derivative of the right-hand side by $(11/2)|\lambda|\|O\|^2$: the three contributions are bounded by $(3/2)|\lambda|\|O\|^2$, $2|\lambda|\|O\|^2$ and $2|\lambda|\|O\|^2$. Integrating along line segments, splitting at zero if necessary, proves global Lipschitz continuity. Thus the energy is continuously differentiable with Lipschitz gradient, and the Hamiltonian flow is globally well posed. For the qubit example the gradient is positively homogeneous but nonlinear, so cannot be Fr\'echet differentiable at zero. The energy is then not twice Fr\'echet differentiable there.

Summing such energies over a finite set of sectors gives an autonomous Hamiltonian theory with independent phase symmetry, separate norm conservation, conservation of total energy and amplitude-independent nonlinear physical dynamics. The norm conservation also follows immediately from the Hermitian operator in Eq.~\eqref{eq:wpgradient}. Hamiltonian structure does not replace the differentiability hypothesis of Theorem~\ref{thm:ownlinear}.

\paragraph{Sharpness of the Lipschitz bound for reciprocal interactions.} Consider two qubit sectors. Write $r=\|w_A\|$, $Q_\alpha=\langle w_\alpha,Zw_\alpha\rangle$ and choose a real smooth compactly supported function $f$ with $f(0)=0$, $f'(0)=1$. Define an interaction energy
\begin{equation}\label{eq:wpinteraction}
 W=\lambda Q_A f(Q_B/r)\quad(r>0),\qquad W=0\quad(r=0).
\end{equation}
The expression uses dimensionless amplitudes and Pauli matrices. It is invariant under independent phase rotations. It is deliberately constructed to have a Lipschitz gradient but a nondifferentiable evolution law at an empty sector.

To verify regularity, work on a bounded ball in the real vector space of pairs $(w_A,w_B)$ containing the unit sphere. Put $s=Q_B/r$. Wherever $f$ or its derivatives are nonzero, $|s|$ is bounded by a constant depending only on its support. For $r>0$, $|Q_A|\le r^2$, $\|DQ_A\|\le2r$, $\|D^2Q_A\|\le2$, while $\|Dr\|\le1$, $\|D^2r\|\le1/r$. The first and second derivatives of $Q_B$ are bounded on the ball. The identities
\[
 Ds=r^{-1}(DQ_B-sDr),\qquad
 D^2s=r^{-1}(D^2Q_B-sD^2r)-r^{-1}(Ds\otimes Dr+Dr\otimes Ds)
\]
therefore give $\|Ds\|=O(r^{-1})$ and $\|D^2s\|=O(r^{-2})$ on the relevant support as $r\to0$. The product rule for $Q_A f(s)$ gives $DW=O(r)$ and bounded $D^2W$; outside the support all terms vanish. Also $W=O(r^2)$ uniformly in $w_B$. At every point with $w_A=0$ its first derivative is zero, and the gradient extends continuously there. Integrating the uniform Hessian bound along line segments, splitting at the subspace $w_A=0$ (where the gradient vanishes), gives a Lipschitz gradient on the ball. This proves well-posedness on the unit sphere. Independent phase symmetry conserves both norms, and the autonomous Hamiltonian conserves $W$.

Both Hamiltonians obtained by differentiating Eq.~\eqref{eq:wpinteraction} are combinations of $Z$ and $I$ in their respective sectors. Consequently $Q_A,Q_B$ are conserved. Prepare $A$ in a $Z$ eigenstate with eigenvalue $a=\pm1$ and $B$ in $(|0\rangle+|1\rangle)/\sqrt2$. Then $Q_B=0$ throughout the motion. The normalized equation in $B$ is
\[
 i\hbar\dot v_B=\lambda a\sqrt{p_A}\,Zv_B.
\]
The two choices of $a$ produce the difference
\begin{equation}\label{eq:wpsharp}
 \Delta\langle Y_B(t)\rangle=2\sin(2\lambda\sqrt{p_A}\,t/\hbar)
 =\frac{4\lambda t}{\hbar}\sqrt{p_A}+O(p_A^{3/2})
\end{equation}
at fixed $t$. For nonzero $\lambda t$, this attains the order of the Lipschitz bound when $p_B=1-p_A\to1$. Thus even a reciprocal, phase-invariant Hamiltonian interaction with a Lipschitz vector field need not suppress interhistory influence by the squared amplitude. To see why Proposition~\ref{prop:sourcebound} does not apply, one may add an uncoupled auxiliary sector as in Eq.~\eqref{eq:threehist} and hold $w_B$ fixed with $Q_B=0$. The dependence of $\mathcal V_B$ on $w_A$ is proportional to $Q_A/r$, a nonzero, even, positively homogeneous function of degree one. If differentiable at zero it would have to equal its real-linear derivative, which is incompatible with evenness (Sec.~\ref{sec:smooth}). Thus $\mathcal V_B$ is not even once differentiable at zero, despite the Lipschitz gradient of $W$ and independent phase symmetry. In contrast, the bounded second and third derivatives of the vector field in Sec.~\ref{sec:suppression_intro_anchor}, together with the appropriate phase symmetry, yield the stronger instantaneous $O(p)$ estimates. Without such symmetry the first-order limiting generator need only be real linear. The regularity requirements on a finite-time map and on its instantaneous generator should not be conflated.

\subsection{Linearity from dynamical independence and no-signaling}\label{sec:wpnosignal}
There is another way to constrain intrinsic nonlinear evolution without differentiability. Although the projection-based argument discussed in the Introduction need not apply to the complete entangled state, it can be recovered without collapse if the conditional states associated with different records evolve independently. Here we make the independence assumption precise and show why a separate assumption of amplitude independence is unnecessary.

Consider two spatially separated laboratories, with a finite-dimensional subsystem in laboratory 2. A measurement in laboratory 1 creates orthonormal records $R_j$ (including relevant environmental degrees of freedom) and a state
\begin{equation}\label{eq:wprecords}
 \Psi=\sum_j\sqrt{p_j}\,R_j\otimes v_j,
 \qquad \rho_2=\sum_jp_jP_j,\qquad P_j=|v_j\rangle\langle v_j|,
\end{equation}
where the positive $p_j$ sum to one. All outcomes remain in the full state. Assume the records and their weights are preserved during the subsequent interval. Denote the final reduced state of laboratory 2 conditional on record $j$ by $\sigma_j$; it may initially be allowed to become mixed. Orthogonality of the preserved records and the usual trace rule give $\rho_2(t)=\sum_jp_j\sigma_j(t)$.

Two comparisons enter the argument. First hold the records and weights fixed and replace all other conditional vectors by copies of $v_j$. The initial reduced density matrix of laboratory 2 can change in this comparison; independence of history $j$ and purity in the product preparation determine its conditional evolution. The subsequent no-signaling comparison uses two measurement protocols preparing different ensembles of the \emph{same} initial reduced density matrix.

\begin{theorem}[Dynamical independence and no-signaling]\label{thm:wpnosignal}
At a fixed elapsed time $t$, assume the following:
\begin{enumerate}
\item Standard quantum states, Born probabilities and quantum observables for laboratory 2, and the usual remote preparation of arbitrary finite pure-state ensembles of a given density matrix by local measurements on a common purification. The alternative measurement protocols complete their records at a common time $t_0$, at which laboratory 2 has the same reduced density matrix $\rho$. The elapsed time $t$ is measured from $t_0$. The preparation and observation events must be arranged so that no signal from the measurement choice in laboratory 1 can reach laboratory 2 before the observation.
\item For every record family and weight distribution used in the protocol, the states in Eq.~\eqref{eq:wprecords} are admissible with independently variable unit $v_j$. At fixed weights and records, changing the normalized conditional states in the other histories leaves $\sigma_j(t)$ unchanged.
\item The isolated evolution of laboratory 2 defines a map $\mathcal T_t$ on pure-state density matrices with pure output. Spectator independence holds for the product preparations in Eq.~\eqref{eq:wprecords} with all $v_j=v$: the reduced state of laboratory 2 agrees with its isolated evolution $\mathcal T_t(P)$, independently of the spectator preparation in laboratory 1.
\item Ordinary no-signaling holds: different local measurement choices in laboratory 1 on the same purification give identical final reduced states of laboratory 2.
\end{enumerate}
Then $\sigma_j(t)=\mathcal T_t(P_j)$ for every such conditional state, and $\mathcal T_t$ has an affine, positive, trace-preserving extension to all density matrices. If the assumptions apply for all sufficiently small positive elapsed times and the isolated pure-state maps form a continuous reversible one-parameter group, that group is induced by $U_t=\exp(-iHt/\hbar)$ for a fixed self-adjoint $H$. No differentiability or amplitude independence is assumed.
\end{theorem}
\begin{proof}
Independence in assumption 2 permits the notation $\sigma_j(t;\mathbf p,\mathbf R,v_j)$, but does not preclude dependence on all the weights, remote records or the phase of $v_j$. First replace all the conditional states by the same pure state $P$. The full state factorizes into a spectator state in laboratory 1 and a pure state in laboratory 2. Assumption 3 gives
\[
 \sum_jp_j\sigma_j(t;\mathbf p,\mathbf R,v)=\mathcal T_t(P).
\]
Since the right side is pure and all terms on the left are positive density matrices with positive weights, every term equals $\mathcal T_t(P)$ (the purity argument of Proposition~\ref{prop:spectator}). For any given $j$, set $v=v_j$ and restore the other conditional states of the original preparation. Assumption 2 ensures this does not change $\sigma_j$. Therefore
\begin{equation}\label{eq:wpcommon}
 \sigma_j(t;\mathbf p,\mathbf R,v_j)=\mathcal T_t(P_j).
\end{equation}
This proves a common conditional physical evolution independent of weights and records, without assuming it at the outset. If conditional states carry phases, these may be included in the independently variable normalized vectors in assumption 2; the product-state comparison is made with the same vector in the sector under consideration. The result concerns density matrices, not relative phases of histories.

The ensemble theorem of Hughston, Jozsa and Wootters \cite{HJW} allows two finite pure-state decompositions $\rho=\sum_jp_jP_j=\sum_kq_kS_k$ to be prepared by different measurements in laboratory 1 on a purification of $\rho$. With the usual measurement dynamics these are two orthogonal-record descriptions, not collapsed states. By assumption 4 and Eq.~\eqref{eq:wpcommon},
\begin{equation}\label{eq:wpaffine}
 \sum_jp_j\mathcal T_t(P_j)=\sum_kq_k\mathcal T_t(S_k).
\end{equation}
Thus defining $\mathcal T_t(\rho)$ by either sum gives a well-defined map. Taking a convex combination of two pure-state decompositions proves affinity. The map extends uniquely to a positive trace-preserving real-linear map on Hermitian matrices, and by complexification to all matrices.

For the group assertion, each short positive-time map is bijective on pure states by reversibility. Its affine extension maps the density matrices onto themselves: every pure state has a preimage, and convex combinations of these preimages give preimages of all density matrices. In finite dimension its linear extension is therefore invertible, with a positive trace-preserving inverse. The group law on pure states extends to density matrices by affinity. A positive trace-preserving map contracts the trace norm of a Hermitian matrix, as follows by writing it as the difference of its positive and negative parts and applying the triangle inequality. Applying the contraction also to the inverse proves equality. For pure states, $\|P_v-P_w\|_1=2\sqrt{1-|\langle v,w\rangle|^2}$, so transition probabilities are preserved. Wigner's theorem and bijectivity give a unitary or antiunitary implementation. The continuous group starting at the identity is unitary (alternatively, the map at $t$ is the square of the map at $t/2$). The group law extends the short-time conclusion to all times. The continuous projective unitary representation of $\mathbb R$ has a continuous unitary lift \cite{Bargmann}; Stone's theorem \cite{Stone} then gives the asserted Hamiltonian.
\end{proof}
The affinity step is the familiar no-signaling argument of Refs.~\cite{Gisin,polchinski,SimonBuzekGisin}. The point of the present formulation is to identify a sufficient condition on the dynamics of the uncollapsed record components and to derive their common amplitude-independent evolution by the purity argument. Standard ensemble preparation is a physical assumption: it need not hold for arbitrary nonlinear measurement dynamics. Spectator independence here is the operational statement about uncorrelated preparations, not the postulate that their individual conditional states already follow an autonomous law. If the relevant spacelike experiments are only available at a single time, the affine conclusion holds at that time, not automatically for a continuous group. No assertion about a global vector-state evolution, relative phases or dynamics of recohering records follows from this subsystem result.

\subsection{Approximate dynamical independence}
The preceding argument also suggests a useful quantitative constraint. Consider two ensembles $\mathcal E=\{p_j,P_j\}$ and $\mathcal F=\{q_k,S_k\}$ of the same initial reduced state, prepared by the protocol above. For each ensemble, compare actual final conditional density matrices ($\sigma_j$ for $\mathcal E$ and $\sigma'_k$ for $\mathcal F$) with the isolated evolution $\mathcal T_t$ of their initial pure states. Define
\begin{align*}
 D_{\mathcal E}(t)&=\sum_jp_j\|\sigma_j(t)-\mathcal T_t(P_j)\|_1,\\
 D_{\mathcal F}(t)&=\sum_kq_k\|\sigma'_k(t)-\mathcal T_t(S_k)\|_1,\\
 \Delta_{\mathcal E,\mathcal F}(t)&=\left\|\sum_jp_j\mathcal T_t(P_j)-\sum_kq_k\mathcal T_t(S_k)\right\|_1.
\end{align*}
The quantities $D_{\mathcal E}$ and $D_{\mathcal F}$ measure the average departure from isolated conditional evolution for the two preparations. The quantity $\Delta_{\mathcal E,\mathcal F}$ measures how far apart the two ensemble averages would be under isolated evolution. All three use the trace norm without a factor of $1/2$.
\begin{proposition}[Ensemble dependence and conditional dynamics]\label{prop:wpapprox}
If the trace-norm difference of the actual final reduced states is at most $\epsilon_{\rm sig}$, then
\begin{equation}\label{eq:wpapprox}
 \Delta_{\mathcal E,\mathcal F}\le D_{\mathcal E}+D_{\mathcal F}+\epsilon_{\rm sig}.
\end{equation}
In particular, exact no-signaling requires $\max(D_{\mathcal E},D_{\mathcal F})\ge\Delta_{\mathcal E,\mathcal F}/2$.
\end{proposition}
\begin{proof}
Insert the actual final reduced states $\sum_jp_j\sigma_j$ and $\sum_kq_k\sigma'_k$ between the two isolated ensemble averages. The triangle inequality, followed by convexity of the trace norm, gives Eq.~\eqref{eq:wpapprox}.
\end{proof}
This estimate needs neither differentiability nor reversibility. It does require the ordinary mixture formula for preserved records. It bounds the departure from isolated conditional evolution, not the distance from the nearest unitary map. Small interhistory influence alone need not imply a small $D_{\mathcal E}$ without further control of spectator independence and the admissible conditional-state replacements.

For an illustration, use the qubit evolution $i\hbar\dot v=\lambda\langle Z\rangle_v Zv$ from Sec.~\ref{sec:models} (equivalently Eq.~\eqref{eq:wpgradient} up to a phase). Take equal-weight antipodal Bloch vectors $\pm(0,0,1)$ in ensemble $\mathcal E$ and $\pm(\sqrt{1-a^2},0,a)$ in ensemble $\mathcal F$, with $0<a<1$. Both represent $I/2$. The poles are stationary as physical states. In the tilted ensemble the two Bloch vectors rotate about $z$ with opposite angular velocities $\pm2\lambda a/\hbar$, giving a mean $y$ component $\sqrt{1-a^2}\sin(2\lambda at/\hbar)$ and zero mean $x,z$ components. Since a traceless qubit matrix $\mathbf n\cdot\boldsymbol\sigma/2$ has trace norm $|\mathbf n|$, the ensemble dependence is
\[
 \Delta_{\mathcal E,\mathcal F}(t)=\sqrt{1-a^2}\,|\sin(2\lambda at/\hbar)|.
\]
Choosing $a=1/\sqrt2$ maximizes its leading short-time coefficient. In this case $\Delta=|\lambda t|/\hbar+O(|\lambda t/\hbar|^3)$, so exact no-signaling requires $\max(D_{\mathcal E},D_{\mathcal F})\ge |\lambda t|/(2\hbar)-O(|\lambda t/\hbar|^3)$. An intrinsic nonlinearity that produces observable ensemble dependence must therefore be accompanied by a compensating departure from isolated conditional dynamics if ordinary no-signaling is to hold.

\subsection{Connection to gravity}
Imagine recording each outcome of a remote measurement by moving a large mass to a different position. To apply Theorem~\ref{thm:wpnosignal} through gravity, we must first ask whether the different positions correspond to independently gravitating groups. A difference in the local gravitational fields leaves this question open. Massive relative modes can produce such a difference even when the massless field is sourced by the Born-weighted sum of their stress tensors (Sec.~\ref{sec:massive}).

Even if the records belong to separate groups, can the conditional state of laboratory 2 depend on the quantum states in the other groups during the experiment? The semiclassical arguments constrain forces and scattering data. Theorem~\ref{thm:wpnosignal} requires independence of the conditional density matrix, including its observable coherences. The internal states in Sec.~\ref{sec:globalspin} illustrate the distinction.

The theorem requires the quantum state associated with each macroscopic outcome to evolve independently of the states associated with other outcomes. Fine-grained histories corresponding to the same outcome may still interact, subject to the assumptions about conditional states, spectator independence and purity.

\section*{Acknowledgement}
The author used GPT Astra and Claude in the preparation of this manuscript.

\end{document}